\documentclass[11pt,a4paper]{article}
\usepackage[margin=2.4cm]{geometry}
\usepackage{amsmath,amssymb,amsthm,graphicx,booktabs,authblk,siunitx}
\usepackage[numbers,super,sort&compress]{natbib}
\usepackage{xr}
\usepackage[hidelinks]{hyperref}
\usepackage{cleveref}
\DeclareSIUnit{\photon}{photons}

\graphicspath{{figures/}}
\newtheorem{theorem}{Theorem}
\crefname{equation}{equation}{equations}
\Crefname{equation}{Equation}{Equations}
\newcommand{\He}{\operatorname{Herm}}
\newcommand{\tr}{\operatorname{tr}}
\newcommand{\Fe}{F_{\mathrm{eff}}}

\title{Labelled coherent coupling overcomes a topological precision limit in passive spectral sensing}
\author[1]{Carolle Tchodimou\thanks{Correspondence: carolle.tchodimou@facsciences-uy1.cm}}
\author[1]{Jean-Pierre Tchapet Njafa}
\author[1]{Serge Guy Nana Engo}
\affil[1]{Department of Physics, Faculty of Science, University of Yaound\'e I, P.O. Box 812, Yaound\'e, Cameroon}
\date{}
\begin{document}
\maketitle

\begin{abstract}
Overlapping cavity resonances can conceal distinct local frequency shifts. A coherent excursion into an uncollected auxiliary mode supplies an independent spatial signature when its coupling setting is recorded. For one stationary collection port, equal linewidths and occupations, and bounded weak Hamiltonians, independent spectral moments impose a sharp topological exposure limit: resolving differential shifts at $d$ sites requires reference exposure $\Theta(h^{-2}\varepsilon^{-2(d-1)})$ on balls of radius $h\le a\varepsilon$, where $\varepsilon$ is dimensionless splitting. For four sites, two labelled settings attain $\Theta(h^{-2}\varepsilon^{-4})$, optimal within the specified adaptive stationary amplitude controls; erasure restores the static law. At fixed fractional resolution, the exposure exponent falls from eight to six. These laws persist for independent bounded-brightness thermal modes and bounded unknown gains and flat backgrounds. A distinct calibrated auxiliary pole can outperform labels in local precision, while an unknown auxiliary shift restores the static exponent for this witness.
\end{abstract}

\section{Introduction}
Spectroscopy translates the response of a physical network into information about its energy levels, couplings and environment. The same physical principle underlies molecular cavity optomechanics, in which a vibrational resonance modulates the light scattered by a nanocavity, and infrared-to-visible frequency conversion \cite{Roelli2016,Roelli2024Nanocavities,Chen2021,Xomalis2021,Jakob2025Verified}. In contrast to a common shift of a whole spectrum, a perturbation local to one site can redistribute several overlapping resonances. A common displacement of the target frequencies is then a nuisance. The spectrometer frequency axis and auxiliary reference are calibrated unless explicitly treated as unknown. If linewidths are much larger than coherent splittings, the resulting line shapes can be almost identical across different local perturbations.

The difficulty is related to the loss of information in sub-Rayleigh imaging. Spatial-mode measurements can overcome the vanishing direct-imaging information of two incoherent point sources \cite{TsangNairLu2016,Tsang2017Minimax}; optical-domain spectral measurements and coherent sensing protocols address corresponding resolution problems in frequency \cite{Torok2019,Mazelanik2022,Gefen2019Resolution,VivasViana2026}. Quantum spectrum analysis and noise spectroscopy also distinguish optimal measurements from the physical encoding of a stochastic signal \cite{Ng2016,Tsang2023,Shi2025,Gardner2025}. These precedents matter because apparent spectral enhancement can conflate changes of eigenvalues, signal amplitude, measurement and available resources, as emphasized in work on noise and the causal visibility of non-Hermitian phenomena in passive sensing \cite{Lau2018,Schomerus2022Passive,Loughlin2024}. Here we ask a different question: can recording a simple passive control setting alter the exposure exponent required to estimate multiple local shifts, even when the stationary detected quantum state is already diagonal in frequency?

System identification characterizes the Hamiltonian or transfer function consistent with accessible dynamics. Identifiability of closed and open systems, passive linear realisation, power-spectrum identification and identification from time traces have been studied extensively \cite{BurgarthYuasa2012,BurgarthYuasa2014,GutaYamamoto2016,Levitt2017Identification,LevittGutaNurdin2018,ZhangSarovar2014,ZhangSarovar2015,Bairey2020}. But identifiability is not the same as conditioning: distinct parameter directions can enter the response at different powers of a small coupling. In particular, nearly degenerate nodes produce ill-conditioned moment systems \cite{Batenkov2021}. Multiparameter quantum estimation recognizes the related problems of nuisance parameters, singular statistical models and metrological symmetries \cite{SuzukiYangHayashi2020,Mihailescu2024Critical,Mihailescu2026Symmetries,Kwon2026Criteria}. Finite-sample quantum metrology further demonstrates why local Fisher information alone cannot describe the probability of obtaining an accurate estimate \cite{Meyer2025Finite}. Classical minimax rates for mixtures with coalescing components likewise depend on the order of parameter identifiability \cite{HeinrichKahn2018Minimax}. The moment sequences considered here are not freely adjustable mixtures: they arise from a calibrated Hamiltonian, a spatially selective perturbation, and a physically constrained control.

Control is routinely employed to optimize probe, measurement or experimental setting \cite{Young2009Design,Proctor2018,Cimini2024Photonic,Bolzonello2024Sampling}. Adaptive spectral design can also manipulate the energy spectrum of an imprinting Hamiltonian \cite{Aigner2025Design}. The value of retained classical records in quantum estimation also appears in extended QFI convexity and monitored open-system metrology \cite{AlipourRezakhani2015,Albarelli2018Monitoring}. We instead resolve the physical order at which the record restores a missing statistical direction in a stationary commuting state. When two settings imprint different spatial signatures on the same frequency-dependent function, their labelled records can distinguish directions which a single spectrum, or their unlabelled average, cannot distinguish to the same order. No nonclassical probe, entanglement or squeezing advantage is claimed: the quantum statistical question is the loss of information under a partial trace over an accessible orthogonal control register. To isolate this effect, we fix a weak spectral budget and use a scalar stationary output, for which ideal frequency-resolved photon counting already exhausts the information in the one-photon state.

\begin{figure}[htb]
\centering
\includegraphics[width=\linewidth]{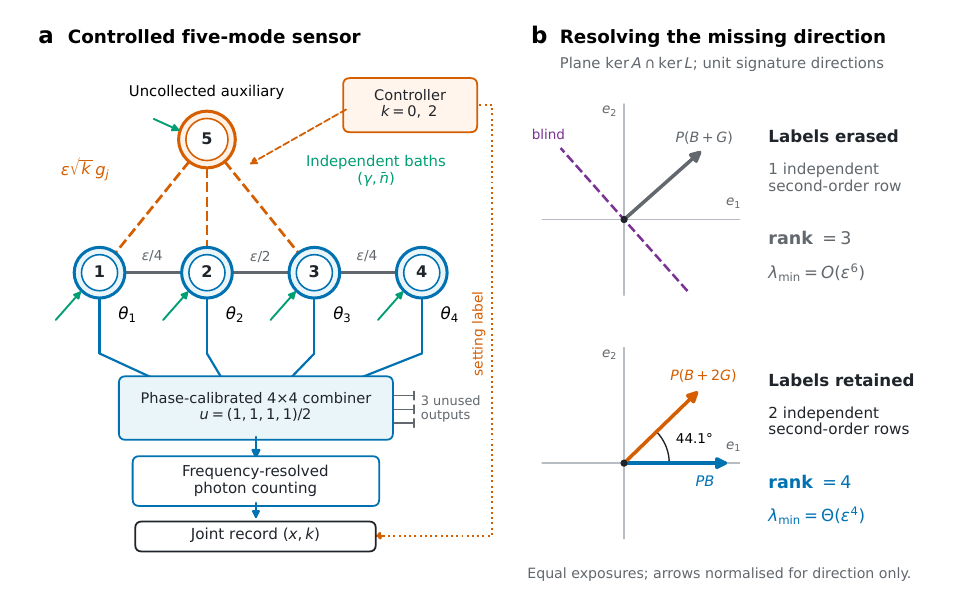}
\caption{\textbf{Retaining the control setting reveals a hidden second-order signature.} \textbf{a}, Proposed coupled-cavity implementation (idealized schematic, not a fabricated device). Four target cavities with local shifts $\theta_j$ and coherent couplings $\varepsilon K_{ij}$ collect into a single calibrated supermode $u=(1,1,1,1)^T/2$; three orthogonal outputs are unused. Independent equal-linewidth and equal-occupation broadband baths feed all five modes. The fifth, uncollected cavity couples to sites 1--3 in the rational witness shown, with amplitude $\varepsilon\sqrt{k}g_j$ (the optimised profile can also couple site 4). A controller alternates $k=0,2$ at equal reference exposures and records the setting together with the detected frequency $x$. The dashed orange links are tunable coherent couplings; dotted orange denotes classical metadata. \textbf{b}, Calculated geometry of the second-order spatial score rows for the rational witness. $P$ projects orthogonally onto the two-dimensional plane annihilated by the zeroth- and first-order rows $A,L$. The basis $e_1$ is parallel to $PB$, and $e_2$ is parallel to the component of $PG$ orthogonal to $e_1$. For equal calibrated gains, erasure leaves only the projected average $P(B+G)$ and an orthogonal blind direction (dashed purple). Retention gives $PB$ and $P(B+2G)$, separated by \ang{44.1}, spanning the plane. All arrows are normalised to show directions, not sensitivity magnitudes. The ranks are cumulative through second order; $\lambda_{\min}$ denotes the weakest differential Fisher eigenvalue. See the four-site construction for definitions of $B,G$ and the exact rank witness.}
\label{fig:setup}
\end{figure}

Here we distinguish three physical resources. First, retaining the coupling label of a five-mode sensor reveals an independent spatial signature of four local shifts. For a scalar stationary port with matched linewidths and occupations, this changes the optimal exposure from eighth to sixth order in inverse splitting at fixed fractional resolution, overcoming a topological limit valid for any static redesign within this class. Second, calibration of the auxiliary resonance is essential: an unknown auxiliary shift can absorb the restored signature. Third, a distinct calibrated auxiliary pole, through detuning or linewidth contrast, can supply a competing signature without labels. We quantify the resulting exposure trade-offs, extending the common-shift Raman study \cite{Tchodimou2026Prior} to differential multi-site sensing. Figure~\ref{fig:setup} illustrates the optical mechanism.

\section{Results}
\subsection{A hidden local shift}
Consider two molecular populations whose bare frequencies are $\omega_0+\mu+\delta/2$ and $\omega_0+\mu-\delta/2$, respectively. The differential shift $\delta$ is the target and the common shift $\mu$ is a nuisance. For an unresolved optical port and identical Lorentzian linewidths, the detected spectral density is $w L(x-\mu-\delta/2)+(1-w)L(x-\mu+\delta/2)$, where $x=\omega-\omega_0$ in this two-population illustration and $L$ is a normalised Lorentzian. At $\delta=0$, the target derivative equals $(2w-1)/2$ times the common-shift derivative. Hence no local signed differential information survives elimination of $\mu$, even with noiseless full-spectrum detection.

For a matrix of Fisher information $F$ on the target and nuisance vector $\boldsymbol{\nu}$, the information relevant to the target is
\begin{equation}
\Fe = F_{\delta\delta}-F_{\delta\nu}F_{\nu\nu}^{+}F_{\nu\delta}
=\min_{\boldsymbol{\alpha}}(1,-\boldsymbol{\alpha}^{T})F
(1,-\boldsymbol{\alpha}^{T})^{T},
\label{eq:eff}
\end{equation}
where the superscript $+$ denotes the Moore--Penrose inverse. This formulation remains meaningful when some nuisance directions are redundant. A positive $\Fe$ is a local identifiability condition in a regular model, not a finite-sample guarantee.

\subsection{Which local shifts are optically visible?}
A passive $n$-mode bosonic network has drift $A=\Gamma/2+iH$, with $\Gamma=\Gamma^\dagger>0$ and $H=H^\dagger$. For a calibrated optical collection matrix $C$, the weak spontaneous Stokes spectrum with equal reservoir occupations and a flat optical envelope is
\begin{align}
R(s)&=(sI+A)^{-1},\\
S(\omega)&=\frac{1}{\pi}\He[C R(-i\omega) C^\dagger],
\quad \int_{\mathbb R} S(\omega)d\omega=CC^\dagger.
\label{eq:state}
\end{align}
Here $\He X=(X+X^\dagger)/2$. This follows from $R\Gamma R^\dagger=R+R^\dagger$ on the frequency axis. The normalised one-photon state is block diagonal in frequency with matrix density $S/\tr(CC^\dagger)$. Its fixed optical support is the range of $C$. The description follows from passive input--output theory \cite{Gardiner1985} in the leading dilute stationary limit, with a separate finite-brightness thermal-frequency-mode extension below. The one-photon reduction by itself does not describe the additional state correlations of general Gaussian-state metrology \cite{Pinel2013,Safranek2019}.

For an infinitesimal Hamiltonian direction $V$, define the real signature vector $m(V)$ from the real and imaginary entries of
\begin{equation}
M_k(V)=C\left(\sum_{j=0}^{k}A^j V A^{k-j}\right)C^\dagger,
\quad k=0,\ldots,2n-2 .
\label{eq:mom}
\end{equation}

\begin{theorem}[Passive-network identifiability]
Let the target Hamiltonian direction be $V$, and let $W_1,\ldots,W_\ell$ describe unknown Hamiltonian shifts. Under \cref{eq:state}, with access to the full optical matrix density at every frequency, the effective quantum Fisher information is positive if and only if
\begin{equation}
m(V)\notin\operatorname{span}_{\mathbb R}\{m(W_1),\ldots,m(W_\ell)\}.
\label{eq:rank}
\end{equation}
\end{theorem}

The theorem does not require normality of $A$ or a nondegenerate eigenspectrum. To establish it, note that a direction $D$ gives $\partial_D S=\He[-iCRDRC^\dagger]/\pi$. If this derivative vanishes for all frequencies, the real part of every scalar quadratic form of the analytic transfer $-iCR(s)DR(s)C^\dagger$ vanishes on the imaginary axis. The transfer has no poles in the closed right half-plane and decays at infinity. Harmonic uniqueness and polarization imply that it vanishes identically. Its denominator has degree $2n$ and numerator degree at most $2n-2$. Expanding at infinity gives the coefficients $(-1)^k M_k(D)$ of $s^{-k-2}$. Thus precisely the finite set in \cref{eq:mom} suffices to test the null direction. The symmetric-logarithmic-derivative (SLD) metric \cite{BraunsteinCaves1994} is positive on nonzero variations within the fixed support. Applying \cref{eq:eff} proves the criterion.

A consequence is an exact symmetry obstruction. If $U$ is an exchange involution, $[A,U]=0$, $CU=C$ and $UVU^\dagger=-V$, each $M_k(V)$ vanishes. Changing the linewidth of a dark exchange mode alone cannot remove this obstruction. Additional optical access or a change of reservoir geometry is required. The criterion concerns local information geometry; joint attainment of a general multiparameter SLD bound is not claimed.

\subsection{Weak coupling reveals successive spatial signatures}
\label{sec:moment_score}
Consider a fixed finite set of stationary settings $s$, with Hermitian dimensionless Hamiltonian $\varepsilon K_s+\sum_\nu\theta_\nu V_\nu$ and uniform linewidth $\gamma$ (the auxiliary degrees of freedom are included). From here onward $x=(\omega-\omega_0)/\gamma$, and $\theta$, $h$ and $\varepsilon$ are dimensionless frequencies. The Fisher matrix in dimensionless coordinates is $\gamma^2$ times the matrix for physical angular-frequency shifts. For a normalised scalar collection row, the spectrum is a weighted sum of Lorentzians of unit linewidth centred on the eigenfrequencies of the dimensionless Hamiltonian. Each weight is the squared optical overlap with the associated eigenmode. As the splitting decreases, independent spatial perturbations can have the same leading effects on that unresolved sum. The next distinguishable response comes from a higher-order coherent propagation path and carries an additional power of $\varepsilon$; this is the physical origin of the hierarchy. Let $c_{sa}$ be the collected row of an analyser. With $z=1/2-ix$, the scalar spectral derivative at the reference $\theta=0$ expands as
\begin{equation}
 \partial_{\theta_\nu}S_{sa}=\pi^{-1}\sum_{j\ge0}\varepsilon^j
 \operatorname{Im}[(-i)^j z^{-j-2}]\,b_{saj,\nu},
 \quad b_{saj,\nu}=c_{sa}\left(\sum_{r=0}^j K_s^r V_\nu K_s^{j-r}\right)c_{sa}^\dagger.
\label{eq:moment_score}
\end{equation}
The row entries $b_{saj,\nu}$ are real. In site coordinates, the factors $K_s$ describe coherent propagation or onsite phase evolution, with $V_\nu$ marking the perturbed site. The zeroth-order row probes its optical weight; higher-order rows probe paths that visit that site before returning to the collected amplitude. Different paths may share one frequency line shape. This is why adding internal modes does not necessarily add observable directions. Define $r_j$ as the rank of all rows through order $j$, including all retained setting and analyser labels, and $r_{-1}=0$. Let $j_\ell$ be the first order for which $r_j\ge\ell$.

\begin{theorem}[Moment-rank exponent rule]
At the reference $\theta=0$, for fixed positive exposure fractions, nonzero collection, continuous frequency readout on an open band with a fixed positive count background, the nonzero Fisher eigenvalues in decreasing order obey
\begin{equation}
 \lambda_\ell(F_{\rm dimless})=\Theta(\varepsilon^{2j_\ell}).
\label{eq:moment_rank}
\end{equation}
The rule also holds after independent gain and flat-background profiling. For a direction annihilated by all moment rows, the directional score at $\theta=0$ vanishes identically for every $\varepsilon$ in the convergence domain. This is a local score null, not a statement of global indistinguishability. For each retained setting, the moments through $j=2n-2$ suffice in an enlarged $n$-mode network. With a finite erased pool, the cutoff instead uses the sum of the individual dimensions (see Supplementary Information). A retained setting label creates separate rows; erasure replaces these by their exposure-weighted means in an otherwise identical analyser. Here erasure means pooled unordered frequency records, including removal of timing information from which the setting could be inferred.
\end{theorem}
The distinct moment orders and the corresponding information hierarchy are illustrated in Supplementary Fig.~\ref{si-fig:Srank}. The proof (Supplementary Notes~\ref{si-sec:Srank} and~\ref{si-sec:Smoments}) uses the independent pole orders $j+2$ of the spectral functions, then a finite weighted row matrix and its rank increments (Supplementary Information). General rank tests such as \cref{eq:rank} tell whether a direction can be observed; \cref{eq:moment_rank} tells the order at which it becomes observable.

\subsection{A topological precision limit for any number of local shifts}
\label{sec:topological}
Consider $d\ge2$ unknown diagonal site shifts, with $P_d=I-\mathbf1\mathbf1^T/d$. Every static design in our comparison may choose any finite number $n\ge d$ of modes, a Hermitian reference Hamiltonian $\varepsilon M$ with $\|M\|_{\rm op}\le M_0$ for a fixed $M_0>0$, and a normalised scalar collection row $c$ with $\|c\|=1$. Linewidth and occupation are equal across all modes; the scalar collection row is calibrated and one stationary spectrum is measured, with no other spectral or control label. The local score hierarchy is evaluated at $\theta=0$; the minimax guarantee below instead holds on the finite ball, not only at that reference point. We also permit any shift-independent probability mixture of such static spectra when the design labels are erased. With $\|\theta\|\le h$ and target $P_d\theta$, define the exposure $N_*(\varepsilon,h)$ as the smallest integrated ideal bright-reference exposure for which some estimator has worst-case squared error at most $h^2/(4d)$. Observations are independent stationary Poisson photons. The normalisation counts the ideal collected intensity before band restriction, rather than renormalizing the detected photons after filtering.

\begin{theorem}[Static and erased minimax limit]
For each fixed $d\ge2$, $M_0>0$, sufficiently small $a>0$ and $\varepsilon$, uniformly in $0<h\le a\varepsilon$,
\begin{equation}
 N_{\rm static}^{(d)}(\varepsilon,h),\quad
 N_{\rm erased}^{(d)}(\varepsilon,h)
 =\Theta\!\left(h^{-2}\varepsilon^{-2(d-1)}\right).
 \label{eq:static_minimax}
\end{equation}
The lower bound is uniform in $n$, $M$, $c$ and any erased mixture under the stated cap, even when the designer changes them with $\varepsilon$ and $h$. The upper bound can be attained with a fixed $d$-site design on a fixed open frequency band, including bounded unknown positive gain and flat background.
\end{theorem}

The proof explains why merely increasing the number of hidden modes cannot restore precision. Put $\rho=h/\varepsilon$ and write $\mu_j(\xi)=c[M+D(\xi)]^jc^\dagger$, where $D(\xi)$ inserts the local shifts and $\xi=\theta/\varepsilon$. These are moments of the bounded Hamiltonian spectral measure, not raw frequency moments of the Lorentzian. For an erased mixture, use the average of these moments. Let $A_j=|c_j|^2$ (or its nonnegative mixture average). On the unit sphere in the $(d-1)$-dimensional space orthogonal to $A$, $\mu_1(\rho w)=\mu_1(-\rho w)$. When $A=0$, we choose the sphere in the differential subspace instead. The map of this sphere $S^{d-2}$ to $\mathbb R^{d-2}$,
\begin{equation}
 w\longmapsto \big(\mu_j(\rho w)-\mu_j(-\rho w)\big)_{j=2}^{d-1},
\end{equation}
is continuous and odd. The Borsuk--Ulam theorem \cite{Borsuk1933} gives a zero; for $d=2$ the remaining map is empty. Thus the first $d-1$ moments can be matched \emph{exactly} by two antipodal shifts $\theta_\pm=\pm h w$, for every static realisation. Because $A$ has nonnegative entries, $\|P_dw\|\ge 1/\sqrt d$ for $A\ne0$, and it equals one for the chosen differential sphere when $A=0$. The projected shifts are therefore separated by at least $2h/\sqrt d$.

For equal linewidths the moment expansion of the normalised spectrum is a convergent sequence of rational line shapes with progressively higher poles. Matching the first $d-1$ moments makes the residual tail $O(h\varepsilon^{d-1}|z|^{-d-1})$ uniformly under the spectral cap. The squared Hellinger distance of the ideal intensity measures is consequently $O(h^2\varepsilon^{2(d-1)})$. The affinity of Poisson laws \cite{Leskela2024} and a two-point minimax test \cite{Tsybakov2009} imply the stated exposure lower bound: an estimator that chooses the wrong projected shift incurs squared error at least $h^2/d$. Unlike a linearized sensitivity argument, the moment coincidence holds on the finite parameter ball and does not require a nonsingular Jacobian of the adverse hardware.

To attain the order, take a diagonal $M=\operatorname{diag}(a_1,\ldots,a_d)$ with distinct fixed $a_j\in[-M_0,M_0]$ and equal collection weights $1/d$. The Jacobian of $(\mu_1,\ldots,\mu_d)$ at zero shifts has entries $j a_\ell^{j-1}/d$ and nonzero determinant by the Vandermonde identity. Dual line-shape statistics provide an exact local spectral inverse with mean squared error of order $N^{-1}\varepsilon^{-2(d-1)}$ (Methods and Supplementary Note~\ref{si-sec:universal16}). A static design is a member of the erased class, so it supplies the matching upper bound for that class as well. At $h=a\varepsilon$, the exposure requirement grows as $\varepsilon^{-2d}$, quantifying the rapidly increasing cost of distinguishing additional local parameters through one unresolved spectrum. The constants can depend on the fixed dimension $d$; in particular, the inverse Vandermonde conditioning deteriorates for densely packed nodes. No uniform efficiency in $d$ is implied.

\subsection{A five-mode control that changes the precision order}
Take four sites and one uncollected auxiliary mode, with $K_k=\begin{pmatrix}K&\sqrt{k}g\\\sqrt{k}g^T&0\end{pmatrix}$,
\begin{equation}
 K=\frac14\begin{pmatrix}0&1&0&0\\1&1&2&0\\0&2&-1&1\\0&0&1&2\end{pmatrix},
 \quad u=\tfrac12(1,1,1,1)^T,\quad g=\tfrac13(1,2,2,0)^T .
\end{equation}
All linewidths are identical. Figure~\ref{fig:setup} illustrates the encoding and the spatial rows. The dimensionless splitting scale is $\varepsilon$ (in units of the linewidth $\gamma$). The scalar optical row is $c=(u^T,0)$, the four shifts act on the target sites, and the squared control strength is $k\varepsilon^2$. The first three moment rows are $A=u\odot u$, $L=2u\odot Ku$, and $B+kG$, where $B=2u\odot K^2u+(Ku)^{\odot2}$, $G=2(u^Tg)u\odot g$. The fourth row is $D(k)$. The control-dependent term $G$ represents an excursion from the collected target supermode into the uncollected auxiliary and back. This two-link path enters at second order in the weak Hamiltonian; its spatial weighting is set by $g$ rather than by the intratarget couplings $K$. For the specified network,
\begin{equation}
 \det[A,L,B,G]=-55/18432,\quad
 \det[A,L,B,D(0)]=1/32768 .
\label{eq:rank_witness}
\end{equation}
Here the rows are written as columns in the determinants. With two distinct strengths ($k=0,2$ at equal exposures) the cumulative ranks are $1,2,4$, whereas any static strength has at most three rows through order 2. The best static under the same mean budget ($0\le k\le1$) is sixth order since $k=0$ already reaches rank 4 at order 3. The labelled fourth-order information and the uniform static sixth-order upper bound apply also to the effective differential information: $A$ is proportional to the common-shift vector, so a unit direction annihilating the static first three rows is differential. In a single stationary optical port the photon states commute in frequency, making complete ideal spectral counting sufficient for arbitrary measurements on those states. Consequently the weakest information exponent changes from six to four without invoking mirror symmetry or a multiport quantum receiver. Neither setting alone has two independent second-order rows. Their difference is the distinctive control signature $2G$: the difference of the two stationary spectral responses to a weak shift isolates this auxiliary-mediated contribution at order $\varepsilon^2$. The collected port is unchanged. Discarding $k$ replaces the two rows by $B+\bar kG$ and destroys precisely this additional spatial direction. Figure~\ref{fig:setup} visualises the difference between varying the strength and recording which strength produced each detection. In the plane orthogonal to $A$ and $L$, the equal-exposure erased row $P(B+G)$ leaves one undetected direction through second order, whereas the two labelled projected rows form an angle of \ang{44.1} and span the plane. Their unequal norms also show why geometric independence alone does not ensure high absolute precision.

An isolated static strength $k_*\simeq0.006094$ further illustrates the distinction between spectral degeneracy and loss of a spatial signature: cancellation of the fourth-moment score along the remaining weak direction gives weakest information of order $\varepsilon^8$ instead of $\varepsilon^6$, although the mode spectrum remains simple and the drift normal. This local notch is neither an exceptional point nor a prerequisite for the controlled advantage (Supplementary Note~\ref{si-sec:Smoments} and Fig.~\ref{si-fig:Srank}).

\subsection{Quantum information lost by erasing the control record}
For normalised stationary scalar photon states, retaining $k$ gives the classical--quantum state $\sum_k p_k|k\rangle\langle k|\otimes\rho_k(\theta)$; erasure is the partial trace over the orthogonal control register. Joint counting of frequency and the retained control label, or frequency alone after erasure, simultaneously attains the respective QFI matrices of these commuting states. For the common parameter vector before nuisance profiling, with ideal full-frequency access, write $q_k=\nabla_\theta\log S_k$, $\bar S=\sum_k p_k S_k$, and $\pi(k|x)=p_k S_k(x)/\bar S(x)$. The exact information loss before nuisance profiling is
\begin{equation}
 F_{\rm retained}-F_{\rm erased}
 =\int\bar S(x)\operatorname{Cov}_{\pi(k|x)}[q_k(x)]\,dx .
 \label{eq:label_qfi}
\end{equation}
In the residual plane $P_\perp$ of Fig.~\ref{fig:setup}b, the leading loss for matched poles at $\theta=0$ is
\begin{equation}
 P_\perp(F_{\rm retained}-F_{\rm erased})P_\perp
 =12\varepsilon^4\operatorname{Var}(k)
 (P_\perp G)(P_\perp G)^T+o(\varepsilon^4).
 \label{eq:label_loss}
\end{equation}
The rational witness has $\|P_\perp G\|^2=5/24$: the unique leading lost-information eigenvalue is $(5/2)\operatorname{Var}(k)\varepsilon^4$. This quantifies the directional information discarded by the partial trace beyond the convexity inequality for QFI \cite{AlipourRezakhani2015}; the identity is exact for the stated commuting, normalised photon family. The equal-exposure endpoints $k=0,2$ maximize this coefficient since $\operatorname{Var}(k)\le1$ for $0\le k\le2$. This is a sharp leading-order record-information optimum, not a global finite-splitting design optimum.

A calibrated symmetric mislabelling probability $q$ reduces binary label contrast to $c=1-2q$, $0\le q\le1/2$. The same witness with equal endpoint exposures obeys
\begin{equation}
 \lambda_{\min}(F_{{\rm eff},c})=
 \Theta\!\left(\varepsilon^4[c^2+\varepsilon^2]\right)
 \label{eq:label_noise}
\end{equation}
uniformly in $c$ at the reference shift, with ideal gain and full-band spectra. Hence any fixed nonzero contrast preserves the fourth-order law, while contrast of order $\varepsilon$ or less recovers the erased sixth-order law. Supplementary Note~\ref{si-sec:Smoments} proves both results and Fig.~\ref{si-fig:Slabel} verifies them numerically. In the same rational witness, an unknown constant symmetric flip probability at fixed nonzero contrast can be locally calibrated without losing the fourth-order signature: the leading label-confusion score has even frequency parity, whereas the weak spatial scores have odd parity. This holds on a symmetric band with equal true gains and backgrounds, but not as a uniform guarantee at vanishing contrast or for temporally correlated label errors (Supplementary Note~\ref{si-sec:Smoments}). The operational QFI loss concerns the specified photon experiment, not nonclassical advantage or the loss of an arbitrary thermal block label.

\subsection{Sharp controlled minimax exposure for four shifts}
For the four-site amplitude-control family, the peak $0\le k\le2$ and fixed $K,g,u$ define the allowed stationary controls. The two-setting example meets the mean squared-coupling budget $\overline{k}=1$. The equal-linewidth comparison uses a common fixed Hamiltonian-norm cap $M_0\ge\max_{0\le k\le2}\|K_k\|_{\rm op}$; the general static lower bound itself holds for every fixed positive cap. The risk threshold $h^2/16$ is the $d=4$ case of the static theorem.

\begin{theorem}[Optimal labelled amplitude control]
For $0<h\le a\varepsilon$, for sufficiently small fixed $a$ and $\varepsilon$, the rational four-site witness attains the following sharp exposure orders:
\begin{align}
 N_{\rm labelled}&=\Theta(h^{-2}\varepsilon^{-4}),\\
 N_{\rm static},\ N_{\rm erased}&=\Theta(h^{-2}\varepsilon^{-6}).
 \label{eq:controlled_minimax}
\end{align}
The static and erased optima are over the more permissive redesigned class in \cref{eq:static_minimax}. The labelled order cannot be improved by adaptive stationary strength control in the specified bounded family. The upper bounds survive independent bounded positive gains and flat backgrounds in each retained setting, or one such nuisance pair after pooling.
\end{theorem}

The static converse follows from \cref{eq:static_minimax}. For clarity, at $d=4$ there is also an elementary proof which does not require the general topological theorem: the first two moments agree for antipodal shifts on $\ker A\cap\ker L$, a real subspace of dimension at least two. The third-moment difference is an odd continuous function on a unit circle therein, and therefore vanishes at some point. This argument is valid even at rank-deficient designs, and includes the analogous averaged moments for erased spectra.

In contrast, with amplitude control the first two shift-dependent moments are independent of $k$. A single pair of antipodal shifts with projected separation at least $h$ can match these moments at \emph{every} strength, instead of a single strength. The whole-frequency residual is then $O(h\varepsilon^2|z|^{-4})$ and its relative entropy per unit exposure is $O(h^2\varepsilon^4)$. For an adaptive stationary policy, conditional on its past detections, the next setting is the same function of that history under both hypotheses. The relative-entropy chain rule gives a bound $O(N h^2\varepsilon^4)$ over the full record whenever exposure is capped by $N$ on every trajectory. The two-point testing bound rules out a smaller order of exposure. This excludes a claim against coherent transient controls, changing the collected supermode, or alternative measurements on accessible multiport states.

\paragraph{Constructive upper bound.}
In the explicit five-mode network let $T=K+\operatorname{diag}\xi$, $v=Tu$, $b=u^Tg$. Then
\begin{equation}
 \mu_1=u^Tv,\quad \mu_2=v^Tv+kb^2,\quad
 \mu_3=v^TTv+2kb\,g^Tv .
\end{equation}
The third-moment difference between control settings is affine in the local shifts. The labelled map $(\mu_1(0,\xi),\mu_2(0,\xi),\mu_3(0,\xi),\mu_3(2,\xi))$ is invertible near the reference by \cref{eq:rank_witness}. The static $k=0$ map and the equal erased mixture need the fourth moment. Projection of the exact spectra onto dual rational line-shape functions gives uniform risk $O(N^{-1}\varepsilon^{-4})$ or $O(N^{-1}\varepsilon^{-6})$, respectively, by a Lipschitz inverse on the shift ball. Including a constant in the dual basis and using clipped ratios to the zeroth dual statistic removes the unknown background and gain without changing the risk order (Supplementary Information). This proves the exposure law without using a Cram\'er--Rao approximation. At $h=a\varepsilon$ the exposure exponents are six and eight. In this regime no change in total reference flux or postselection probability is needed; recording the setting changes the distinguishability of the joint frequency--setting distribution.

\begin{figure}[htb]
\centering
\includegraphics[width=\linewidth]{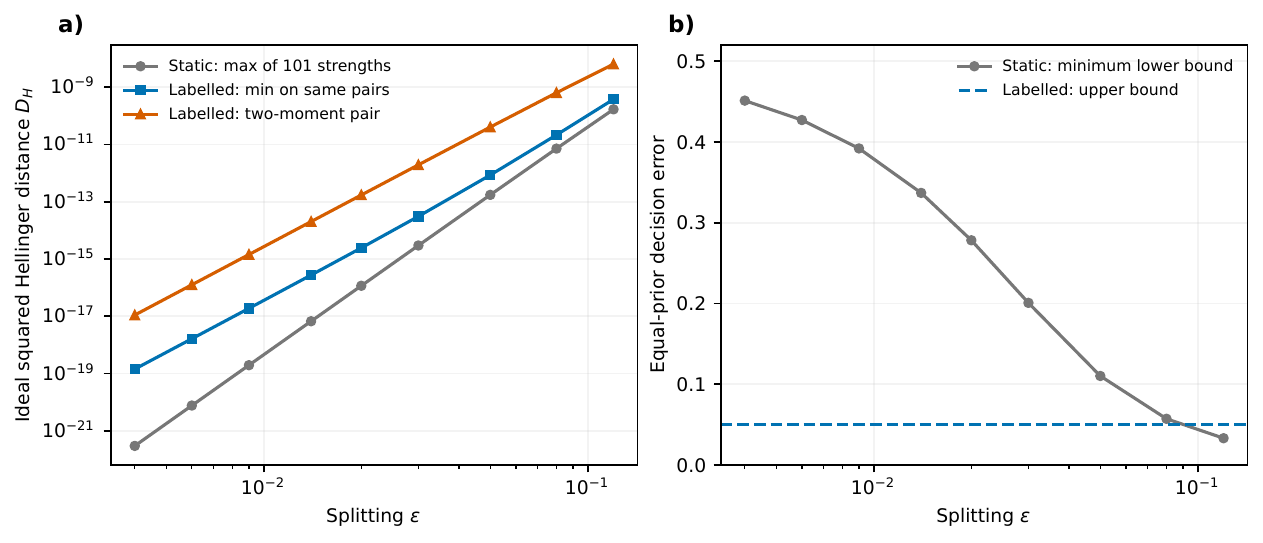}
\caption{\textbf{Exact-moment ambiguity in the rational five-mode witness.} At $h=0.05\varepsilon$, pairs of shifts on three-moment static fibres for 101 fixed strengths illustrate a) the unequal Hellinger exponents and b) the resulting discrimination bounds. The ideal full-band numerical curves complement the uniform analytical proof; they are not estimates of detector time.}
\label{fig:moment_ambiguity}
\end{figure}

\subsection{A distinct auxiliary pole supplies the missing signature}
\begin{figure}[htb]
\centering
\includegraphics[width=\linewidth]{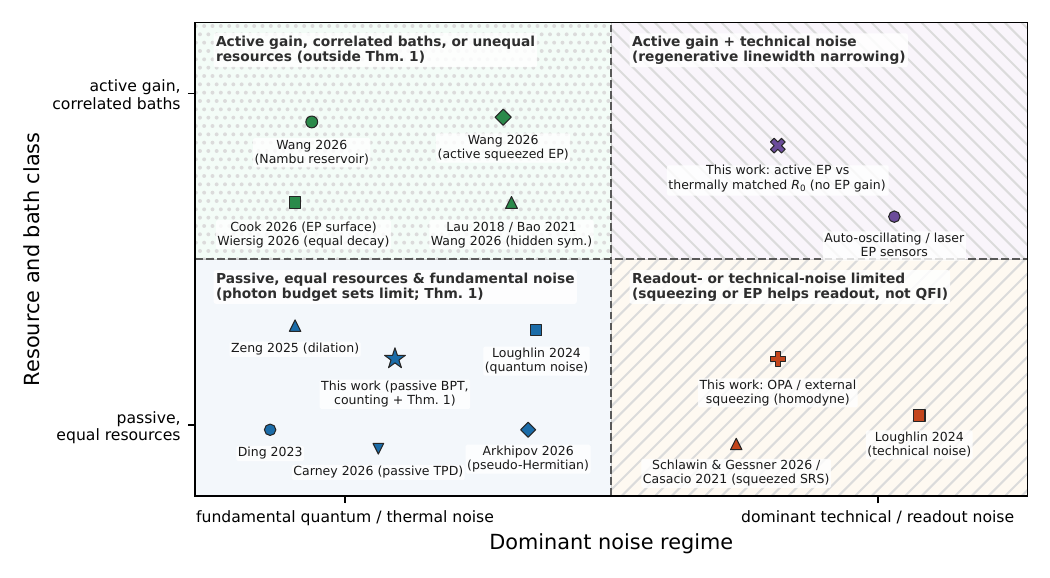}
\caption{\textbf{Analytical map of the calibrated auxiliary-pole crossover.} a) The threshold $|r|\asymp\varepsilon$ separates matched-order behavior from mismatch-dominated static information. b) For $|r|=C\varepsilon^\alpha$, the static information exponent is $4+2\min(\alpha,1)$ and the labelled exponent is four. The diagram represents asymptotic orders for the local information of the rational witness; neither the boundaries nor the colors represent measured data or finite-resource performance guarantees.}
\label{fig:regimes}
\end{figure}

\begin{figure}[htb]
\centering
\includegraphics[width=\linewidth]{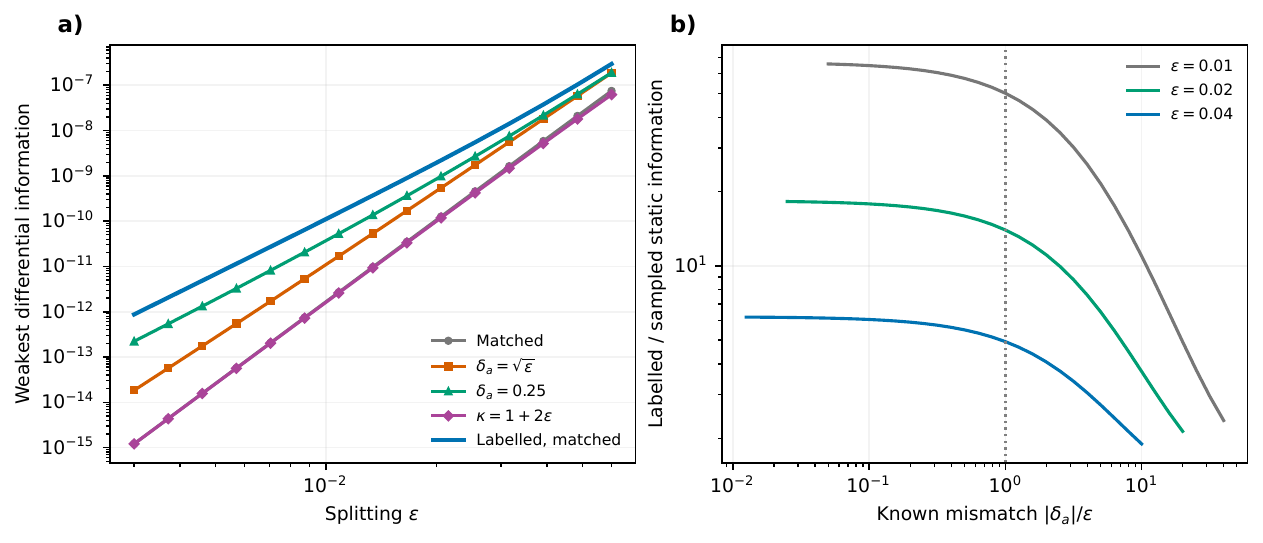}
\caption{\textbf{A distinct calibrated auxiliary pole can remove the static bottleneck.} a) Weakest differential Fisher information for the rational witness, best sampled static strength among 101 equally spaced strengths in $[0,1]$ with matched or deliberately mismatched auxiliary poles. The labelled matched design is included for comparison. b) Labelled-to-static sampled information ratio for known auxiliary detuning at three values of $\varepsilon$. Both experiments use the same detuning and independently profiled gains and backgrounds. Finite-grid ratios are illustrative; equation~\eqref{eq:crossover} establishes the asymptotic orders.}
\label{fig:crossover}
\end{figure}

Matched linewidth and centring make the auxiliary pole coincide with the target pole before splitting. Let its calibrated linewidth be $\kappa$ and detuning $\delta_a$ in target-linewidth units, and set $r=(\kappa-1)/2+i\delta_a$. Eliminating the auxiliary gives $[zI+i\varepsilon K+k\varepsilon^2gg^T/(z+r)]^{-1}$. The second-order control-dependent score contains a distinct rational factor $z^{-3}/(z+r)$ rather than $z^{-4}$. For the rational witness and $r\to0$, optimising the centred-family static strength over $0\le k\le1$ now yields
\begin{equation}
 \lambda_{\min}(F_{\rm static})=\Theta\big(\varepsilon^4(\varepsilon^2+|r|^2)\big),
 \qquad \lambda_{\min}(F_{\rm labelled})=\Theta(\varepsilon^4),
\label{eq:crossover}
\end{equation}
where the rates and parameters are dimensionless. These orders also hold for differential information after eliminating common displacement. A fixed nonzero calibrated mismatch separates the auxiliary susceptibility from the target susceptibility: the frequency dependence itself distinguishes the two spatial contributions, and both schemes have fourth-order information. The result concerns known mismatch and local information; it is not an unrestricted minimax claim for unequal-linewidth networks. In particular, stronger static spectral engineering can defeat the exponent advantage.
Figure~\ref{fig:regimes} summarizes the resulting scaling regions. Figure~\ref{fig:crossover} demonstrates the distinct asymptotic paths: fixed nonzero auxiliary detuning has a fourth-order static law, detuning proportional to $\sqrt{\varepsilon}$ has a fifth-order law, and detuning or linewidth mismatch proportional to $\varepsilon$ preserves the sixth-order static scaling. These paths are not equivalent to an uncontrolled random drift; the mismatch here is known. The continuous theory, not the finite strength grid, establishes the crossover. Along $|r|=C\varepsilon^\alpha$ with fixed $C>0$ and $\alpha>0$, the static exponent is $4+2\min(\alpha,1)$ while the labelled exponent is four. The statement extends to $\alpha=0$ for a fixed sufficiently small nonzero calibrated mismatch.

\subsection{An uncalibrated auxiliary restores the precision bottleneck}
\label{sec:auxiliary_nuisance}
The restoration of an independent second-order signature requires a calibrated auxiliary frequency. If its shift $\theta_a$ is an additional unknown constant during acquisition, the same rational five-mode witness has five unknown diagonal shifts, although the target remains the four-site differential vector. This also models an unknown common spectrometer frequency-axis offset: translating all five resonances by that offset is equivalent to a common target shift and an auxiliary shift, and does not change the differential target. An unknown common shift of the four target sites alone, already profiled throughout, is different.

At the matched reference $\theta=\theta_a=0$, put $b=u^Tg=5/6$. With the auxiliary shift appended as the fifth parameter, the first two score rows become $(A,0)$ and $(L,0)$; the next row becomes $(B+kG,kb^2)$. The two retained settings therefore give only four independent rows through order two. Their common null direction is proportional to $(-15,-25,5,35,22)^T$, with a nonzero differential target component. The fourth-moment row of the uncoupled setting completes rank five. Consequently profiling the unknown auxiliary frequency changes the weakest differential information from $\Theta(\varepsilon^4)$ to $\Theta(\varepsilon^6)$. The auxiliary displacement and the weakest differential target signature now share the same control-dependent line shape.

The effect persists beyond the local Fisher criterion. On the five-dimensional joint shift ball $\| (\theta,\theta_a)\|\le h\le a\varepsilon$, the optimal reference exposure for the same target risk $h^2/16$ in this amplitude-control family is
\begin{equation}
 N_{\rm labelled,\ unknown\ aux}=\Theta(h^{-2}\varepsilon^{-6}).
 \label{eq:unknown_aux_minimax}
\end{equation}
The first three moments can now be matched simultaneously at every strength by an antipodal pair with separated differential targets; the same conditional testing argument covers adaptive stationary strength control. An upper bound is obtained from the uncoupled setting, whose four target moments are independent of the unknown auxiliary (Supplementary Note~\ref{si-sec:Sauxnuisance}). This sharp conditional result distinguishes an additional calibrated pole, which can supply information, from an unknown pole displacement, which can consume the restored signature. It identifies a concrete calibration requirement rather than a universal prohibition on other controls or additional reference measurements.

 \subsection{Finite brightness and multiphoton thermal statistics}
The dilute-photon assumption can be relaxed for an explicit stationary Gaussian extension. Consider independent scalar frequency modes in a long-block (periodic Fourier) model, with frequency spacing $\Delta$, zero coherent amplitude and no anomalous covariance. In each mode the state is thermal with mean occupation $m_{s,\ell}=b\lambda_s(x_\ell;\theta)$, where $0<b\le b_{\max}$ is a bounded reference brightness. The reference exposure is $N=b/\Delta$ per block; the sum of ideal occupations approaches this exposure as $\Delta\to0$. Longer acquisition at fixed brightness increases the number of modes rather than the occupation of one mode. The state includes every photon-number sector and the per-mode statistics are geometric, not Poisson. Thermal states of different mean occupations commute, so complete mode-resolved number counting is quantum sufficient in this model \cite{Pinel2013,Safranek2019}.

\begin{theorem}[Finite-brightness extension]
Under the independent thermal-frequency-mode model, at bounded brightness and sufficiently fine frequency spacing, the moment-rank Fisher exponents and the optimal static $d$-site and four-site labelled minimax exposure exponents remain unchanged. The same result holds for an erased \emph{scalar thermal spectrum} whose covariance is the weighted sum of the static spectra. It also holds with bounded unknown positive gain and thermal flat background on a fixed open observation band. The constants may depend on the brightness bound but are uniform in the weak splitting and shift radius.
\end{theorem}

For a single thermal mode, the Fisher matrix of its occupation is $(\nabla m)(\nabla m)^T/[m(1+m)]$. Per unit reference exposure the sum over modes therefore tends to
\begin{equation}
 F_b=\sum_s p_s\int_{\mathcal I}
 \frac{(\nabla\lambda_s)(\nabla\lambda_s)^T}
 {\lambda_s(1+b\lambda_s)}\,dx .
 \label{eq:thermal_fisher}
\end{equation}
As $\lambda_s$ is bounded, this matrix lies between $(1+b_{\max}\lambda_{\max})^{-1}F$ and $F$ in positive-semidefinite order (including after profiling nuisances). Photon bunching reduces, but cannot change the power of, the information. The nonlinear minimax statement does not follow from this Fisher comparison alone. It uses the exact thermal relative entropy and the same moment-matched alternatives, together with a discrete dual estimator whose variance is controlled by $m(1+m)$. The argument also covers independent adaptive stationary blocks under a pathwise reference-exposure cap (Methods and Supplementary Note~\ref{si-sec:universal16}). A statistical mixture of entire thermal blocks with hidden setting may retain higher-order setting information: it is not generally thermal with the averaged occupation. Our erased thermal bound applies to actual Gaussian optical pooling, not to that different experiment. Finite-time mode coherences, arbitrary non-Gaussian probes and high-brightness scaling are also outside this extension.

\subsection{Fixed-confidence exposure}
The expected-risk criterion is distinct from a guarantee on individual estimation errors. The same exposure exponents hold when, for any fixed $0<\eta<1/2$, the requirement is instead $\sup_{\|\theta\|\le h}\Pr_\theta\{\|P_d(\widehat\theta-\theta)\|^2>h^2/(4d)\}\le\eta$ (including the bounded nuisance class for the upper bounds). Markov's inequality applied to the constructive uniform mean-square bound supplies an achievable exposure with a prefactor proportional to $1/\eta$. Conversely the separated antipodal alternatives give a test whose error is bounded by the exceedance probability; their distance bounds rule out an asymptotically lower exposure order for any fixed $\eta<1/2$. This applies to the static and erased classes and to the specified four-site stationary adaptive control class, also in the independent thermal-frequency model. It does not identify the finite prefactor of a numerical estimator or imply that the expected-risk threshold is met with probability $1-\eta$ at the same exposure.

\subsection{Directional precision and competing physical resources}
The added spatial signature redistributes information rather than simply amplifying the optical signal. On the optimised matched hardware at $\varepsilon=0.08$, retaining two settings increases the weakest differential Fisher eigenvalue by a factor of about 5491 relative to its best sampled centred static strength, while changing the trace by only $\qty{0.66}{\percent}$. The two smaller labelled eigenvalues differ by just $\qty{2.7}{\percent}$ (Supplementary Fig.~\ref{si-fig:Sbalance}). The balance of sensitivities, not the total information, is thus the relevant design objective.

\begin{figure}[htb]
\centering
\includegraphics[width=\linewidth]{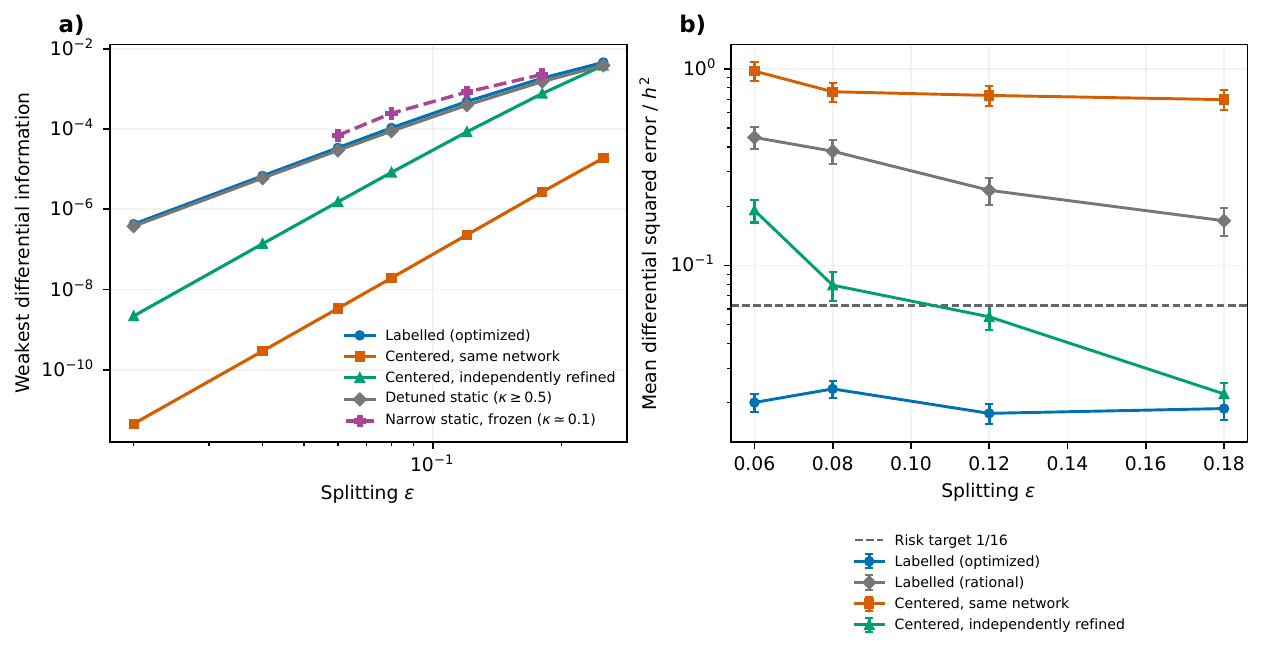}
\caption{\textbf{Absolute precision under common exposure.} a) Weakest differential information after nuisance profiling on a fixed band: two labelled strengths, the best sampled fixed centred strength on the same hardware, the independently refined centred static network, a detuned static search on the labelled-optimal hardware with $\kappa\ge0.5$, and an independently redesigned narrow auxiliary static device ($\kappa\simeq0.1$, all parameters fixed at the design point) at four splittings. This last device deliberately leaves the matched-linewidth class. b) Mean normalised differential squared error over 100 independently simulated data sets per design and scale, with common exposure at each scale and independently unknown gain and background. Error bars are one Monte Carlo standard error of the estimated mean, not confidence bounds on the worst-case risk. Dashed line: target relative risk $1/16$.}
\label{fig:absolute_precision}
\end{figure}

Absolute precision nevertheless depends on hardware. At the same splitting, the optimised labelled design has weakest information $\num{1.07e-4}$ per unit reference exposure; an independently optimised centred static design reaches $\num{8.30e-6}$. By contrast, a static design with a calibrated narrow auxiliary ($\kappa\simeq0.1$) reaches $\num{2.47e-4}$, over twice the labelled value, and remains better at the other sampled splittings (Fig.~\ref{fig:absolute_precision}a and Supplementary Table~\ref{si-tab:Sstrongstatic}). Reducing the auxiliary damping buys an independent spectral signature and concentrates its response. It is a different physical resource from retaining a label. All designs use the same scalar output, ideal reference exposure, target linewidth and mean squared-strength cap; the narrow resonance lies outside the matched-linewidth theorem. The values are results of finite searches, not global optima.

The two mechanisms have different implications for photon counting. At a common exposure and $\varepsilon=0.18$, the mean normalised differential errors of the optimised labelled and redesigned centred static sensors are 0.0187 and 0.0222; the difference grows at $\varepsilon=0.06$ to 0.0201 versus 0.1906 (Fig.~\ref{fig:absolute_precision}b). Hence a well-designed static sensor can compete at moderate splitting despite its steeper asymptotic exposure law. These simulations use unknown gains and backgrounds and illustrate typical error, not worst-case risk.

An operational comparison can be made without altering a single photon: fit the same frequency-tagged count arrays with and without their setting labels. At $\varepsilon=0.18$ and $\num{2.41e8}$ reference photons, the mean normalised differential error changes from 0.0367 to 0.4624 upon erasure. This isolates the contribution of the control record from redesign and shot-noise fluctuations (Supplementary Fig.~\ref{si-fig:Slabel}). The distribution of errors matters as well as the mean; Supplementary Tables~\ref{si-tab:Stails} and~\ref{si-tab:Scaltail} give finite-count exposure benchmarks under explicitly sampled shifts and calibration errors.

\subsection{Experimental implementation and calibration}

A photonic realisation can use independently tunable coupled microcavities, with a fifth cavity providing adjustable passive coupling and a phase-calibrated combiner collecting one supermode. Site control of coupled silicon cavities has been demonstrated \cite{Saxena2023}, as has programmable coupling in integrated lithium-niobate photonics \cite{Wei2025}. The switchable link and the independent frequency actuators should be separately calibrated. A silicon nitride three-ring photonic molecule demonstrates piezoelectric resonance tuning with reported dissipation of \qty{90}{\nano\watt} per actuator \cite{Wang2023PZT}; vacuum-sealed silicon MEMS rings demonstrate independent phase and coupling control \cite{Edinger2023MEMS,Lim2024MEMS}. An all-optical servo has reduced frequency noise of photonic-molecule comb lines by \qty{50}{\percent} over \qty{10}{\kilo\hertz}--\qty{1}{\mega\hertz} \cite{Skehan2023Servo}; this does not establish low-frequency drift suppression in our sensor. These component demonstrations and dynamic coupling control \cite{Tao2024Switch} motivate an actively stabilized architecture, but none implements the five-mode sensing protocol or tests its precision exponents. Independent weak broadband injection with diffusion proportional to damping realizes the equal-occupation model, while distinct collection channels suppress direct drive leakage.

A quality factor of $\num{7.1e4}$ at \qty{1550}{\nano\metre} corresponds to $\gamma/(2\pi)\simeq\qty{2.72}{\giga\hertz}$. At $\varepsilon=0.18$, a target scale $h=0.009$ represents a \qty{24.5}{\mega\hertz} shift and a peak auxiliary coupling of approximately \qty{0.69}{\giga\hertz}. With a hypothetical detected reference flux of \qty{1e6}{\photon\per\second}, the ideal-label finite-count benchmark takes about \qty{10}{\minute}; constant label confusion $q=0.1$ and a true gain imbalance of $\pm\qty{2}{\percent}$ raise the corresponding illustrative time to about \qty{16}{\minute} when these nuisances are jointly fitted. Both times refer to the sampled error distribution, exclude switching and calibration overhead and are not guarantees for a real sensor. At much weaker splitting the exposure rises steeply. Equation~\eqref{eq:thermal_fisher} also shows why raising the brightness per mode indefinitely cannot substitute for longer integration.

The auxiliary resonance and the frequency axis must be independently calibrated: an unknown auxiliary displacement reintroduces the weak spatial direction (Sec.~\ref{sec:auxiliary_nuisance}). Known linewidth and frequency mismatches on the scale of the coherent splitting lead to the crossover in Fig.~\ref{fig:regimes}; they do not have the same effect as an unknown displacement. The collection weights, signed couplings and bath occupations must also be characterised. In this example, the \qty{136}{\mega\hertz} numerical spectral bins exceed the \qty{24.5}{\mega\hertz} target scale; the estimate uses the shape of the entire spectrum rather than resolving a displaced peak.

Symmetric alternation of the two coupling settings should be faster than the slow drift, with each dwell long enough for optical relaxation and stationary acquisition. Separate transmission calibration distinguishes gain imbalance from label confusion. The cancellation of within-cycle drift, its limitations and the calibration model are developed in Supplementary Note~\ref{si-sec:Sbench}.

\section{Discussion}
The precision bottleneck of an unresolved scalar spectrum originates in the number of independent moments of its spectral measure, not in the number or symmetry of internal resonances. Borsuk--Ulam makes this a finite-radius ambiguity rather than merely a vanishing Fisher eigenvalue: for $d$ sites, distinct differential shifts can match the first $d-1$ moments exactly, even if the static sensor is redesigned. In the five-mode witness, a coherent excursion into the auxiliary and back supplies a second spatial weighting at the third moment. Recording the amplitude setting preserves this independent weighting and lowers the optimal exposure exponent from eight to six at fixed fractional resolution for four sites. The gain is a redistribution of information towards weakly observed directions, not simply an increase in collected intensity.

This mechanism differs from superresolution by an optical-mode measurement. Time-frequency sorting \cite{Mazelanik2022} can recover information encoded in optical coherence, and cascaded spectral measurements can use higher-order correlations \cite{VivasViana2026}. In the scalar stationary commuting photon state considered here, the frequency record already exhausts the accessible optical information. Retaining the classical setting register changes the statistical experiment itself. Coherent transient controls and adaptive Hamiltonian engineering \cite{Aigner2025Design,Shi2025} can access other resources; our result neither excludes their advantages nor asserts nonclassical enhancement.

The controlled signature is valuable when only one calibrated collection port and matched, equally occupied modes are available. Calibration and pole diversity are distinct resources. An unknown auxiliary displacement can consume the new differential signature and restore the static exposure order in the rational witness (Sec.~\ref{sec:auxiliary_nuisance}). A known frequency or linewidth mismatch instead supplies a distinct spectral line shape, and a narrow calibrated auxiliary can outperform the labelled sensor at finite splitting. Consequently the relevant design objective is precision in the weakest differential direction, rather than the ratio to a poorly chosen static baseline. Independently measured ports and engineered linewidths are alternative routes beyond the matched model, not exceptions to the theorem.

The resource law assumes weak splitting, settled stationary interrogation, one scalar collection port and equal linewidths and occupations. It applies to Poisson photons and extends to the specified independent, bounded-brightness thermal frequency-mode model, not arbitrary correlated or entangled multiphoton states. In the laboratory, the switching cycle must be shorter than the slow drift timescale, while each dwell must be long enough to establish a stationary spectrum; unknown constant shifts indistinguishable from the target require external calibration. Finite resolution, switching and calibration cost affect achievable precision and elapsed time (Supplementary Note~\ref{si-sec:Sbench}). Measuring the predicted weak-splitting slopes with the same optical records, before and after erasing the coupling label, would directly test the proposed encoding mechanism.

\section{Methods}
\subsection{Passive stationary model and photon exposure}
The bosonic Langevin equation is $\dot{\mathbf b}=-(\Gamma/2+iH)\mathbf b+B\mathbf b_{\rm in}$, with $BB^\dagger=\Gamma>0$ and input noise of equal occupation for all bath ports. In spontaneous Stokes transduction the optical covariance of the added field is proportional to $(n_{\rm th}+1) C R\Gamma R^\dagger C^\dagger$; for independent broadband injection the same passive spectral shape follows when diffusion is proportional to damping and the collection does not contain the drive leakage. The identity $R\Gamma R^\dagger=R+R^\dagger$ at real frequency gives \cref{eq:state}. The integrated identity $\int R\Gamma R^\dagger\,d\omega/(2\pi)=I$ follows by Parseval and integrating $-\partial_t(e^{-At}e^{-A^\dagger t})$. Hence the ideal single-port rate $S_s$ integrates to one when $\|c_s\|=1$. The dimensionless frequency is $x=(\omega-\omega_0)/\gamma$, with $S_s$ now a density per unit $x$. Observations are independent Poisson random measures of means
\begin{equation}
 Np_s\lambda_s(x;\theta)\,dx,\qquad
 \lambda_s=\alpha_s S_s(x;\theta)+\beta_s,
\end{equation}
on a fixed observation band, where $p_s$ is the exposure fraction and $\alpha_s$, $\beta_s$ are calibrated or bounded unknown gain and flat additive background. We use $N$ as the expected ideal full-band count in the reference normalisation, not the observed count after a passband restriction, total input or pump photons, or elapsed time. For theoretical lower bounds one can grant ideal noiseless full-frequency access. The frequency-diagonal one-photon state is a commuting family: arbitrary measurements on it process the frequency distribution, so ideal frequency counting is sufficient in the scalar stationary model. The thermal extension treats independent frequency modes at finite occupation, not arbitrary finite-time Gaussian correlations, unequal occupation, coherent transients or changes of collection normalisation. The Poisson model assumes long stationary dwell segments with independently acquired dilute photons and excludes switching overhead from the exposure.

\subsection{Fisher information and exact spectral moments}
For ideal continuous frequency labels and independent settings the information per unit exposure is
\begin{equation}
 F=\sum_s p_s\int_{\mathcal I}
 \frac{(\nabla\lambda_s)(\nabla\lambda_s)^T}{\lambda_s}\,dx.
\end{equation}
Gain, background and common shift are eliminated by the variational Schur complement in \cref{eq:eff}; the differential target basis is any orthonormal basis of the orthogonal complement of $\mathbf 1$. For general optical matrix states the SLD metric of Braunstein and Caves\cite{BraunsteinCaves1994} gives the stated local identifiability test; it does not imply simultaneous attainment of the matrix SLD bound. Expanding the resolvent around $z=1/2-ix$ yields \cref{eq:moment_score}. Since the derivative shapes have distinct increasing pole orders, the matrix of their continuous weighted inner products is positive on every finite independent prefix. These properties persist when the limiting simple Lorentzian gain and constant background are projected out. The finite-cutoff null test is based on the common rational denominator per setting, or the product denominator after erasure, rather than a cutoff applied to an averaged matrix. Supplementary Notes~\ref{si-sec:Srank}--\ref{si-sec:Smoments} derive these claims.

\subsection{Finite-radius minimax estimators}
For equal damping, write $\theta=\varepsilon\xi$ and
$S_s(x)=\sum_{j\ge0}\varepsilon^j\mu_{sj}(\xi) f_j(x)$ with
$f_j=\pi^{-1}\operatorname{Re}[(-i)^j z^{-j-1}]$. On a fixed open frequency band, the functions $1,f_0,\ldots,f_J$ are independent. Their Gram inverse constructs a bounded dual system $\psi_j$ satisfying $\int\psi_j f_\ell=\delta_{j\ell}$ and $\int\psi_j=0$. Take the empirical dual averages $Y_{sj}=\int\psi_j\,d\mathcal N_s/(Np_s)$. With $\alpha_s$ known, their expectations after scaling $\varepsilon^{-j}$ and subtracting the zero-shift reference converge in $C^1$ to the relevant Hamiltonian moments. With $\alpha_s$ unknown in $[\alpha_-,\alpha_+]$, $\alpha_->0$, use $Y_{sj}/\max(Y_{s0},\alpha_-/2)$ and the corresponding exact model ratios. The zeroth dual statistic estimates the gain and the constant annihilator removes the background. For each necessary moment map, the exact expectation map is uniformly bi-Lipschitz on a sufficiently small $\xi$ ball by the nonzero Jacobian determinant and the uniform resolvent remainder. Estimate $\xi$ by fitting these sample ratios to the exact ratios of their model means, after reference subtraction and rescaling, over the closed shift ball. The ratios themselves need not be unbiased. The Poisson variance identity bounds the scaled residual mean squared error by $C/(N\varepsilon^{2J})$. Multiplication by $\varepsilon^2$ converts this to risk in the dimensionless shift coordinates $\theta$ $O(N^{-1}\varepsilon^{-2(J-1)})$. The largest necessary moment is $J=d$ for the diagonal static witness, $J=3$ for two labelled strengths on the five-mode witness and $J=4$ for its erased mixture. This is an existence estimator for the analytical bound; the finite-bin numerical rate fits described below are distinct algorithms.

For two ideal rates $\lambda_\pm$, define $D_H=\int(\sqrt{\lambda_+}-\sqrt{\lambda_-})^2 dx$. Their Poisson affinity is $\mathcal B=\exp(-ND_H/2)$ and the equal-prior testing error satisfies $(1-\sqrt{1-\mathcal B^2})/2\le p_e\le\mathcal B/2$ \cite{Leskela2024,Tsybakov2009}. With labelled settings, $D_H$ adds with weights $p_s$. The analytical converse uniformly matches moments and bounds the remaining whole-axis tail. Adaptive acquisition is bounded using the conditional relative-entropy identity for the same policy and a trajectory-wise exposure cap (Supplementary Note~\ref{si-sec:universal16}).

 \subsection{Independent thermal frequency modes}
For a thermal mode of mean $m$ the probability of $r=0,1,\ldots$ is $p_m(r)=m^r/(1+m)^{r+1}$. The exact relative entropy against mean $n>0$ is
\begin{equation}
 D(p_m\|p_n)=m\log(m/n)-(1+m)\log[(1+m)/(1+n)].
\end{equation}
Its derivative in $n$ is $(n-m)/[n(1+n)]$. When the means of the two ideal moment-matched spectra have bounded ratio, integration yields $D(p_m\|p_n)\le C(m-n)^2/n$, also as $b\to0$. Discrete frequency sums of the uniform Lorentzian tail bound give $D_{\rm tot}\le CNh^2\varepsilon^{2(d-1)}$ (static) or $CNh^2\varepsilon^4$ (labelled four-site). Tensor-product additivity, and conditional additivity for independent adaptive blocks, give the same testing converse as for Poisson photons. These are quantum relative entropies because the product states are diagonal in a common number basis.

On the fixed passband replace the dual Gram integrals by $\Delta$-weighted sums. The Gram remains uniformly invertible for sufficiently small $\Delta$ and fixed finite $J$. If $R_\ell$ is a mode count, $Y_{sj}=\Delta\sum_\ell\psi_j(x_\ell)R_\ell/b$ estimates the required discrete mean and has variance bounded by $C\Delta/b=C/N_s$ for a block of reference exposure $N_s=b/\Delta$. The exact ratios of those means and clipping of the empirical gain are unchanged. Thus the same nonlinear projection estimator attains the upper rate. Multiple independent blocks may be averaged with exposure weights. Passive Gaussian pooling of independent settings at each frequency gives one thermal mode with the weighted covariance; classical erasure of a random block label is not presumed to have this property. Brightness is a reference occupation scale, not an additional photon resource exempt from the exposure budget.

\subsection{Numerical evaluation and design}
The spectral response is evaluated by diagonalisation for equal damping and by the resolvent for unequal damping. For the real symmetric networks considered numerically, the derivative with respect to a diagonal shift is $\pi^{-1}\operatorname{Im}[(cR)_j^2]$. Weighted score columns are integrated over $[-5,5]$ using 200-point Gauss--Legendre quadrature. Separate gain and background derivatives and the common target shift are projected out before calculating the weakest differential Fisher eigenvalue. For design, real tridiagonal Hamiltonians and normalised auxiliary profiles are varied under the same spectral and coupling caps; each comparator is optimised for its own weakest-direction objective. The numerical model, comparator construction and calibration perturbations are specified in Supplementary Note~\ref{si-sec:Sbench}. The matched-linewidth and thermal exponent results follow from the analytical rank and minimax arguments, not the sampled network searches.

\subsection{Finite binned photon counts}
The four tested protocols are the optimised labelled and rational labelled networks ($k=0,2$), the same optimised network at fixed $k=1$, and the independently refined centred static network at its found $k=1$. On 200 uniform bins $[x_i,x_{i+1}]$ in $[-5,5]$, the ideal equal-width probabilities are
\begin{equation}
 q_{si}(\xi)=\sum_\ell |cU_{s,\ell}|^2
 \frac{\arctan[2(x_{i+1}-E_{s,\ell})]-\arctan[2(x_i-E_{s,\ell})]}{\pi},
\end{equation}
where $E_{s,\ell}$ and $U_{s,\ell}$ are the eigenvalues and eigenvectors of the dimensionless shifted Hamiltonian. Counts are independent Poisson with means $Np_s(\alpha_s q_{si}+\beta_s\Delta x_i)$. At each splitting $0.06,0.08,0.12,0.18$, 100 independent boundary shifts with $\|\xi\|=0.05$ are generated by normalizing four-dimensional standard Gaussian vectors. The nuisance gains and backgrounds are sampled independently and uniformly on $[0.85,1.15]$ and $[0.003,0.007]$, respectively. The first three protocols use seed 1603; the redesigned static protocol uses seed 1703. The shared exposure is chosen from the optimised labelled linear pilot: $N=40\,\operatorname{tr}(P\Sigma_{\xi\xi}P)/0.05^2$, where $\Sigma$ is the inverse local binned Fisher matrix including all nuisances, computed at unit gains and background 0.005.

We fit the exact binned means by bounded least squares with weights $1/\sqrt{\max(Y_i/N,10^{-12})}$, starting from the clipped weighted linear pilot, limits $|\xi_j|\le0.05$, gains $[0.65,1.35]$, backgrounds $[0.001,0.009]$, and maximum 120 function evaluations. Scaled coordinates precondition the shifts, gains and backgrounds. Projecting the fitted shift vector onto the radius-0.05 ball yields the reported estimate. The plotted empirical quantity is $\|P(\widehat\xi-\xi)\|^2/0.05^2$ averaged over draws; the error bars are empirical standard deviations divided by $\sqrt{100}$. All final iterates, including the single nonconverged original-labelled fit at $\varepsilon=0.06$, enter the statistics. Supplementary Fig.~\ref{si-fig:Srisk} displays the empirical error distributions at the endpoints of the splitting grid. They do not certify the worst-case risk or an optimal finite-sample constant.

Exact rational row identities used in the proofs were cross-checked symbolically; the corresponding machine-readable derivations and scoped formal certificates are supplied with the reproducibility archive. The analytical theorems are proved in the text and Supplementary Information. The calculations use NumPy, SciPy, SymPy and Lean \cite{Harris2020Numpy,Virtanen2020Scipy,Meurer2017Sympy,deMoura2021Lean}.

\subsection{Use of artificial intelligence}
AI-based language models assisted literature discovery, code debugging, mathematical cross-checks, and manuscript language editing. The authors take full responsibility for the content of the article.

\section*{Data availability}
All numerical data underlying the figures and tables, including individual normalised squared errors in the finite-count experiments, are included in the accompanying reproducibility archive. The archive will be made publicly accessible before publication.

\section*{Code availability}
Source code, exact algebraic certificates, numerical inputs and figure-generation scripts used in this work are included in the reproducibility archive. The archive will be made publicly accessible before publication.

\section*{Acknowledgments}
Computational resources were provided by the Penavoraserver computing cluster (ThinkStation P720, 128 GB RAM, 48 cores) through Penabei Samafou.

This work received no external funding.

\section*{Author contributions}
C.T.: Conceptualization, Methodology, Software, Validation, Formal analysis, Investigation, Data curation, Writing---original draft, Visualization. J.-P.T.N.: Methodology, Software, Validation, Formal analysis, Writing---review \& editing. S.G.N.E.: Conceptualization, Methodology, Supervision, Project administration, Writing---review \& editing.

\section*{Competing interests}
C.T., J.-P.T.N. and S.G.N.E. declare no competing interests.

\bibliographystyle{naturemag}
\bibliography{04_identifiability_references}

\begin{thebibliography}{10}
\expandafter\ifx\csname url\endcsname\relax
  \def\url#1{\texttt{#1}}\fi
\expandafter\ifx\csname urlprefix\endcsname\relax\def\urlprefix{URL }\fi
\providecommand{\bibinfo}[2]{#2}
\providecommand{\eprint}[2][]{\url{#2}}

\bibitem{Roelli2016}
\bibinfo{author}{Roelli, P.}, \bibinfo{author}{Galland, C.},
  \bibinfo{author}{Piro, N.} \& \bibinfo{author}{Kippenberg, T.~J.}
\newblock \bibinfo{title}{Molecular cavity optomechanics: a theory of
  plasmon-enhanced {R}aman scattering}.
\newblock \emph{\bibinfo{journal}{Nat. Nanotechnol.}}
  \textbf{\bibinfo{volume}{11}}, \bibinfo{pages}{164} (\bibinfo{year}{2016}).
\newblock \eprint{1407.1518}.

\bibitem{Roelli2024Nanocavities}
\bibinfo{author}{Roelli, P.}, \bibinfo{author}{Hu, H.},
  \bibinfo{author}{Verhagen, E.}, \bibinfo{author}{Reich, S.} \&
  \bibinfo{author}{Galland, C.}
\newblock \bibinfo{title}{Nanocavities for molecular optomechanics: Their
  fundamental description and applications}.
\newblock \emph{\bibinfo{journal}{ACS Photonics}}
  \textbf{\bibinfo{volume}{11}}, \bibinfo{pages}{4486--4501}
  (\bibinfo{year}{2024}).

\bibitem{Chen2021}
\bibinfo{author}{Chen, W.} \emph{et~al.}
\newblock \bibinfo{title}{{Continuous-wave} frequency upconversion with a
  molecular optomechanical nanocavity}.
\newblock \emph{\bibinfo{journal}{Science}} \textbf{\bibinfo{volume}{374}},
  \bibinfo{pages}{1264} (\bibinfo{year}{2021}).
\newblock \eprint{2107.03033}.

\bibitem{Xomalis2021}
\bibinfo{author}{Xomalis, A.}, \bibinfo{author}{Zheng, X.},
  \bibinfo{author}{Chikkaraddy, R.} \emph{et~al.}
\newblock \bibinfo{title}{Detecting mid-infrared light by molecular frequency
  upconversion in dual-wavelength nanoantennas}.
\newblock \emph{\bibinfo{journal}{Science}} \textbf{\bibinfo{volume}{374}},
  \bibinfo{pages}{1268} (\bibinfo{year}{2021}).
\newblock \eprint{2107.02507}.

\bibitem{Jakob2025Verified}
\bibinfo{author}{Jakob, L.~A.} \emph{et~al.}
\newblock \bibinfo{title}{Optomechanical pumping of collective molecular
  vibrations in plasmonic nanocavities}.
\newblock \emph{\bibinfo{journal}{ACS Nano}} \textbf{\bibinfo{volume}{19}},
  \bibinfo{pages}{10977--10988} (\bibinfo{year}{2025}).

\bibitem{TsangNairLu2016}
\bibinfo{author}{Tsang, M.}, \bibinfo{author}{Nair, R.} \& \bibinfo{author}{Lu,
  X.-M.}
\newblock \bibinfo{title}{Quantum theory of superresolution for two incoherent
  optical point sources}.
\newblock \emph{\bibinfo{journal}{Phys. Rev. X}} \textbf{\bibinfo{volume}{6}},
  \bibinfo{pages}{031033} (\bibinfo{year}{2016}).

\bibitem{Tsang2017Minimax}
\bibinfo{author}{Tsang, M.}
\newblock \bibinfo{title}{Conservative classical and quantum resolution limits
  for incoherent imaging}.
\newblock \emph{\bibinfo{journal}{Journal of Modern Optics}}
  (\bibinfo{year}{2018}).

\bibitem{Torok2019}
\bibinfo{author}{T{\"o}r{\"o}k, P.} \& \bibinfo{author}{Foreman, M.~R.}
\newblock \bibinfo{title}{Precision and informational limits in inelastic
  optical spectroscopy}.
\newblock \emph{\bibinfo{journal}{Scientific Reports}}
  \textbf{\bibinfo{volume}{9}}, \bibinfo{pages}{6140} (\bibinfo{year}{2019}).

\bibitem{Mazelanik2022}
\bibinfo{author}{Mazelanik, M.}, \bibinfo{author}{Leszczy{\'n}ski, A.} \&
  \bibinfo{author}{Parniak, M.}
\newblock \bibinfo{title}{Optical-domain spectral super-resolution via a
  quantum-memory-based time-frequency processor}.
\newblock \emph{\bibinfo{journal}{Nature Communications}}
  \textbf{\bibinfo{volume}{13}}, \bibinfo{pages}{691} (\bibinfo{year}{2022}).

\bibitem{Gefen2019Resolution}
\bibinfo{author}{Gefen, T.}, \bibinfo{author}{Rotem, A.} \&
  \bibinfo{author}{Retzker, A.}
\newblock \bibinfo{title}{Overcoming resolution limits with quantum sensing}.
\newblock \emph{\bibinfo{journal}{Nature Communications}}
  \textbf{\bibinfo{volume}{10}}, \bibinfo{pages}{4992} (\bibinfo{year}{2019}).

\bibitem{VivasViana2026}
\bibinfo{author}{Vivas-Via{\~n}a, A.} \&
  \bibinfo{author}{S{\'a}nchez~Mu{\~n}oz, C.}
\newblock \bibinfo{title}{Quantum metrology through spectral measurements in
  quantum optics}.
\newblock \emph{\bibinfo{journal}{PRX Quantum}} \textbf{\bibinfo{volume}{7}},
  \bibinfo{pages}{010346} (\bibinfo{year}{2026}).

\bibitem{Ng2016}
\bibinfo{author}{Ng, S.} \emph{et~al.}
\newblock \bibinfo{title}{Spectrum analysis with quantum dynamical systems}.
\newblock \emph{\bibinfo{journal}{Phys. Rev. A}} \textbf{\bibinfo{volume}{93}},
  \bibinfo{pages}{042121} (\bibinfo{year}{2016}).

\bibitem{Tsang2023}
\bibinfo{author}{Tsang, M.}
\newblock \bibinfo{title}{Quantum noise spectroscopy as an incoherent imaging
  problem}.
\newblock \emph{\bibinfo{journal}{Phys. Rev. A}}
  \textbf{\bibinfo{volume}{107}}, \bibinfo{pages}{012611}
  (\bibinfo{year}{2023}).

\bibitem{Shi2025}
\bibinfo{author}{Shi, H.} \emph{et~al.}
\newblock \bibinfo{title}{Quantum-enhanced dark matter detection with in-cavity
  control: mitigating the {R}ayleigh curse}.
\newblock \emph{\bibinfo{journal}{npj Quantum Inf.}}
  \textbf{\bibinfo{volume}{11}}, \bibinfo{pages}{48} (\bibinfo{year}{2025}).

\bibitem{Gardner2025}
\bibinfo{author}{Gardner, J.~W.} \emph{et~al.}
\newblock \bibinfo{title}{Stochastic waveform estimation at the fundamental
  quantum limit}.
\newblock \emph{\bibinfo{journal}{PRX Quantum}} \textbf{\bibinfo{volume}{6}},
  \bibinfo{pages}{030311} (\bibinfo{year}{2025}).

\bibitem{Lau2018}
\bibinfo{author}{Lau, H.-K.} \& \bibinfo{author}{Clerk, A.~A.}
\newblock \bibinfo{title}{Fundamental limits and non-reciprocal approaches in
  non-{H}ermitian quantum sensing}.
\newblock \emph{\bibinfo{journal}{Nat. Commun.}} \textbf{\bibinfo{volume}{9}},
  \bibinfo{pages}{4320} (\bibinfo{year}{2018}).
\newblock \eprint{1805.11760}.

\bibitem{Schomerus2022Passive}
\bibinfo{author}{Schomerus, H.}
\newblock \bibinfo{title}{Fundamental constraints on the observability of
  non-hermitian effects in passive systems}.
\newblock \emph{\bibinfo{journal}{Phys. Rev. A}}
  \textbf{\bibinfo{volume}{106}}, \bibinfo{pages}{063509}
  (\bibinfo{year}{2022}).

\bibitem{Loughlin2024}
\bibinfo{author}{Loughlin, H.~A.} \& \bibinfo{author}{Sudhir, V.}
\newblock \bibinfo{title}{Exceptional-point sensors offer no fundamental
  signal-to-noise ratio enhancement}.
\newblock \emph{\bibinfo{journal}{Phys. Rev. Lett.}}
  \textbf{\bibinfo{volume}{132}}, \bibinfo{pages}{243601}
  (\bibinfo{year}{2024}).
\newblock \eprint{2401.04825}.

\bibitem{BurgarthYuasa2012}
\bibinfo{author}{Burgarth, D.} \& \bibinfo{author}{Yuasa, K.}
\newblock \bibinfo{title}{Quantum system identification}.
\newblock \emph{\bibinfo{journal}{Physical Review Letters}}
  \textbf{\bibinfo{volume}{108}}, \bibinfo{pages}{080502}
  (\bibinfo{year}{2012}).

\bibitem{BurgarthYuasa2014}
\bibinfo{author}{Burgarth, D.} \& \bibinfo{author}{Yuasa, K.}
\newblock \bibinfo{title}{Identifiability of open quantum systems}.
\newblock \emph{\bibinfo{journal}{Phys. Rev. A}} \textbf{\bibinfo{volume}{89}},
  \bibinfo{pages}{030302} (\bibinfo{year}{2014}).

\bibitem{GutaYamamoto2016}
\bibinfo{author}{Gu{\c{t}}{\u{a}}, M.} \& \bibinfo{author}{Yamamoto, N.}
\newblock \bibinfo{title}{System identification for passive linear quantum
  systems}.
\newblock \emph{\bibinfo{journal}{IEEE Trans. Autom. Control}}
  \textbf{\bibinfo{volume}{61}}, \bibinfo{pages}{921--936}
  (\bibinfo{year}{2016}).

\bibitem{Levitt2017Identification}
\bibinfo{author}{Levitt, M.} \& \bibinfo{author}{Gu\c{t}\u{a}, M.}
\newblock \bibinfo{title}{Identification of single-input--single-output quantum
  linear systems}.
\newblock \emph{\bibinfo{journal}{Physical Review A}}
  \textbf{\bibinfo{volume}{95}}, \bibinfo{pages}{033825}
  (\bibinfo{year}{2017}).

\bibitem{LevittGutaNurdin2018}
\bibinfo{author}{Levitt, M.}, \bibinfo{author}{Gu{\c{t}}{\u{a}}, M.} \&
  \bibinfo{author}{Nurdin, H.~I.}
\newblock \bibinfo{title}{Power spectrum identification for quantum linear
  systems}.
\newblock \emph{\bibinfo{journal}{Automatica}} \textbf{\bibinfo{volume}{90}},
  \bibinfo{pages}{255--262} (\bibinfo{year}{2018}).

\bibitem{ZhangSarovar2014}
\bibinfo{author}{Zhang, J.} \& \bibinfo{author}{Sarovar, M.}
\newblock \bibinfo{title}{Quantum hamiltonian identification from measurement
  time traces}.
\newblock \emph{\bibinfo{journal}{Physical Review Letters}}
  \textbf{\bibinfo{volume}{113}}, \bibinfo{pages}{080401}
  (\bibinfo{year}{2014}).

\bibitem{ZhangSarovar2015}
\bibinfo{author}{Zhang, J.} \& \bibinfo{author}{Sarovar, M.}
\newblock \bibinfo{title}{Identification of open quantum systems from
  observable time traces}.
\newblock \emph{\bibinfo{journal}{Physical Review A}}
  \textbf{\bibinfo{volume}{91}}, \bibinfo{pages}{052121}
  (\bibinfo{year}{2015}).

\bibitem{Bairey2020}
\bibinfo{author}{Bairey, E.}, \bibinfo{author}{Guo, C.},
  \bibinfo{author}{Poletti, D.}, \bibinfo{author}{Lindner, N.~H.} \&
  \bibinfo{author}{Arad, I.}
\newblock \bibinfo{title}{Learning the dynamics of open quantum systems from
  their steady states}.
\newblock \emph{\bibinfo{journal}{New J. Phys.}} \textbf{\bibinfo{volume}{22}},
  \bibinfo{pages}{032001} (\bibinfo{year}{2020}).

\bibitem{Batenkov2021}
\bibinfo{author}{Batenkov, D.}, \bibinfo{author}{Diederichs, B.},
  \bibinfo{author}{Goldman, G.} \& \bibinfo{author}{Yomdin, Y.}
\newblock \bibinfo{title}{The spectral properties of vandermonde matrices with
  clustered nodes}.
\newblock \emph{\bibinfo{journal}{Linear Algebra Appl.}}
  \textbf{\bibinfo{volume}{609}}, \bibinfo{pages}{37--72}
  (\bibinfo{year}{2021}).

\bibitem{SuzukiYangHayashi2020}
\bibinfo{author}{Suzuki, J.}, \bibinfo{author}{Yang, Y.} \&
  \bibinfo{author}{Hayashi, M.}
\newblock \bibinfo{title}{Quantum state estimation with nuisance parameters}.
\newblock \emph{\bibinfo{journal}{J. Phys. A: Math. Theor.}}
  \textbf{\bibinfo{volume}{53}}, \bibinfo{pages}{453001}
  (\bibinfo{year}{2020}).

\bibitem{Mihailescu2024Critical}
\bibinfo{author}{Mihailescu, G.}, \bibinfo{author}{Bayat, A.},
  \bibinfo{author}{Campbell, S.} \& \bibinfo{author}{Mitchell, A.~K.}
\newblock \bibinfo{title}{Multiparameter critical quantum metrology with
  impurity probes}.
\newblock \emph{\bibinfo{journal}{Quantum Science and Technology}}
  \textbf{\bibinfo{volume}{9}}, \bibinfo{pages}{035033} (\bibinfo{year}{2024}).

\bibitem{Mihailescu2026Symmetries}
\bibinfo{author}{Mihailescu, G.}, \bibinfo{author}{Sarkar, S.},
  \bibinfo{author}{Bayat, A.}, \bibinfo{author}{Campbell, S.} \&
  \bibinfo{author}{Mitchell, A.~K.}
\newblock \bibinfo{title}{Metrological symmetries in singular quantum
  multi-parameter estimation}.
\newblock \emph{\bibinfo{journal}{Quantum Science and Technology}}
  \textbf{\bibinfo{volume}{11}}, \bibinfo{pages}{015006}
  (\bibinfo{year}{2026}).

\bibitem{Kwon2026Criteria}
\bibinfo{author}{Kwon, H.}, \bibinfo{author}{Tsubouchi, K.},
  \bibinfo{author}{Chu, C.-T.} \& \bibinfo{author}{Jiang, L.}
\newblock \bibinfo{title}{Criteria for unbiased estimation: applications to
  noise-agnostic sensing and quantum channel estimation}.
\newblock \emph{\bibinfo{journal}{npj Quantum Inf.}}
  \textbf{\bibinfo{volume}{12}}, \bibinfo{pages}{211} (\bibinfo{year}{2026}).

\bibitem{Meyer2025Finite}
\bibinfo{author}{Meyer, J.~J.}, \bibinfo{author}{Khatri, S.},
  \bibinfo{author}{Fran\c{c}a, D.~S.}, \bibinfo{author}{Eisert, J.} \&
  \bibinfo{author}{Faist, P.}
\newblock \bibinfo{title}{Quantum metrology in the finite-sample regime}.
\newblock \emph{\bibinfo{journal}{PRX Quantum}} \textbf{\bibinfo{volume}{6}},
  \bibinfo{pages}{030336} (\bibinfo{year}{2025}).

\bibitem{HeinrichKahn2018Minimax}
\bibinfo{author}{Heinrich, P.} \& \bibinfo{author}{Kahn, J.}
\newblock \bibinfo{title}{Strong identifiability and optimal minimax rates for
  finite mixture estimation}.
\newblock \emph{\bibinfo{journal}{Annals of Statistics}}
  \textbf{\bibinfo{volume}{46}}, \bibinfo{pages}{2844--2870}
  (\bibinfo{year}{2018}).

\bibitem{Young2009Design}
\bibinfo{author}{Young, K.~C.}, \bibinfo{author}{Sarovar, M.},
  \bibinfo{author}{Kosut, R.} \& \bibinfo{author}{Whaley, K.~B.}
\newblock \bibinfo{title}{Optimal quantum multi-parameter estimation and
  application to dipole- and exchange-coupled qubits}.
\newblock \emph{\bibinfo{journal}{Physical Review A}}
  \textbf{\bibinfo{volume}{79}}, \bibinfo{pages}{062301}
  (\bibinfo{year}{2009}).

\bibitem{Proctor2018}
\bibinfo{author}{Proctor, T.~J.}, \bibinfo{author}{Knott, P.~A.} \&
  \bibinfo{author}{Dunningham, J.~A.}
\newblock \bibinfo{title}{Multiparameter estimation in networked quantum
  sensors}.
\newblock \emph{\bibinfo{journal}{Phys. Rev. Lett.}}
  \textbf{\bibinfo{volume}{120}}, \bibinfo{pages}{080501}
  (\bibinfo{year}{2018}).

\bibitem{Cimini2024Photonic}
\bibinfo{author}{Cimini, V.} \emph{et~al.}
\newblock \bibinfo{title}{Variational quantum algorithm for experimental
  photonic multiparameter estimation}.
\newblock \emph{\bibinfo{journal}{npj Quantum Inf.}}
  \textbf{\bibinfo{volume}{10}}, \bibinfo{pages}{26} (\bibinfo{year}{2024}).

\bibitem{Bolzonello2024Sampling}
\bibinfo{author}{Bolzonello, L.}, \bibinfo{author}{van Hulst, N.~F.} \&
  \bibinfo{author}{Jakobsson, A.}
\newblock \bibinfo{title}{Fisher information for smart sampling in time-domain
  spectroscopy}.
\newblock \emph{\bibinfo{journal}{The Journal of Chemical Physics}}
  \textbf{\bibinfo{volume}{160}}, \bibinfo{pages}{214110}
  (\bibinfo{year}{2024}).

\bibitem{Aigner2025Design}
\bibinfo{author}{Aigner, P.} \& \bibinfo{author}{D\"ur, W.}
\newblock \bibinfo{title}{Improved quantum sensing by spectral design}.
\newblock \emph{\bibinfo{journal}{New Journal of Physics}}
  \textbf{\bibinfo{volume}{27}}, \bibinfo{pages}{104508}
  (\bibinfo{year}{2025}).

\bibitem{AlipourRezakhani2015}
\bibinfo{author}{Alipour, S.} \& \bibinfo{author}{Rezakhani, A.~T.}
\newblock \bibinfo{title}{Extended convexity of quantum fisher information in
  quantum metrology}.
\newblock \emph{\bibinfo{journal}{Phys. Rev. A}} \textbf{\bibinfo{volume}{91}},
  \bibinfo{pages}{042104} (\bibinfo{year}{2015}).

\bibitem{Albarelli2018Monitoring}
\bibinfo{author}{Albarelli, F.}, \bibinfo{author}{Rossi, M. A.~C.},
  \bibinfo{author}{Tamascelli, D.} \& \bibinfo{author}{Genoni, M.~G.}
\newblock \bibinfo{title}{Restoring {Heisenberg} scaling in noisy quantum
  metrology by monitoring the environment}.
\newblock \emph{\bibinfo{journal}{Quantum}} \textbf{\bibinfo{volume}{2}},
  \bibinfo{pages}{110} (\bibinfo{year}{2018}).

\bibitem{Tchodimou2026Prior}
\bibinfo{author}{Tchodimou, C.}, \bibinfo{author}{Tchapet~Njafa, J.-P.} \&
  \bibinfo{author}{Nana~Engo, S.~G.}
\newblock \bibinfo{title}{Photon counting sets the visible-port quantum limit
  of spontaneous cavity {R}aman sensing} (\bibinfo{year}{2026}).
\newblock \urlprefix\url{https://arxiv.org/abs/2612.09060v1}.
\newblock \eprint{arXiv:2612.09060v1}.

\bibitem{Gardiner1985}
\bibinfo{author}{Gardiner, C.~W.} \& \bibinfo{author}{Collett, M.~J.}
\newblock \bibinfo{title}{Input and output in damped quantum systems: Quantum
  stochastic differential equations and the master equation}.
\newblock \emph{\bibinfo{journal}{Phys. Rev. A}} \textbf{\bibinfo{volume}{31}},
  \bibinfo{pages}{3761--3774} (\bibinfo{year}{1985}).

\bibitem{Pinel2013}
\bibinfo{author}{Pinel, O.}, \bibinfo{author}{Jian, P.},
  \bibinfo{author}{Treps, N.}, \bibinfo{author}{Fabre, C.} \&
  \bibinfo{author}{Braun, D.}
\newblock \bibinfo{title}{Quantum parameter estimation using general
  single-mode {G}aussian states}.
\newblock \emph{\bibinfo{journal}{Phys. Rev. A}} \textbf{\bibinfo{volume}{88}},
  \bibinfo{pages}{040102} (\bibinfo{year}{2013}).
\newblock \eprint{1307.5318}.

\bibitem{Safranek2019}
\bibinfo{author}{{\v S}afr{\'a}nek, D.}
\newblock \bibinfo{title}{Estimation of {G}aussian quantum states}.
\newblock \emph{\bibinfo{journal}{J. Phys. A}} \textbf{\bibinfo{volume}{52}},
  \bibinfo{pages}{035304} (\bibinfo{year}{2019}).
\newblock \eprint{1801.00299}.

\bibitem{BraunsteinCaves1994}
\bibinfo{author}{Braunstein, S.~L.} \& \bibinfo{author}{Caves, C.~M.}
\newblock \bibinfo{title}{Statistical distance and the geometry of quantum
  states}.
\newblock \emph{\bibinfo{journal}{Phys. Rev. Lett.}}
  \textbf{\bibinfo{volume}{72}}, \bibinfo{pages}{3439--3443}
  (\bibinfo{year}{1994}).

\bibitem{Borsuk1933}
\bibinfo{author}{Borsuk, K.}
\newblock \bibinfo{title}{Drei s{\"a}tze {\"u}ber die n-dimensionale
  euklidische sph{\"a}re}.
\newblock \emph{\bibinfo{journal}{Fundam. Math.}}
  \textbf{\bibinfo{volume}{20}}, \bibinfo{pages}{177--190}
  (\bibinfo{year}{1933}).

\bibitem{Leskela2024}
\bibinfo{author}{Leskel{\"a}, L.}
\newblock \bibinfo{title}{Information divergences and likelihood ratios of
  poisson processes and point patterns}.
\newblock \emph{\bibinfo{journal}{IEEE Trans. Inf. Theory}}
  \textbf{\bibinfo{volume}{70}}, \bibinfo{pages}{9084--9101}
  (\bibinfo{year}{2024}).

\bibitem{Tsybakov2009}
\bibinfo{author}{Tsybakov, A.~B.}
\newblock \emph{\bibinfo{title}{Introduction to Nonparametric Estimation}}
  (\bibinfo{publisher}{Springer}, \bibinfo{address}{New York},
  \bibinfo{year}{2009}).

\bibitem{Saxena2023}
\bibinfo{author}{Saxena, A.}, \bibinfo{author}{Manna, A.},
  \bibinfo{author}{Trivedi, R.} \& \bibinfo{author}{Majumdar, A.}
\newblock \bibinfo{title}{Realizing tight-binding hamiltonians using
  site-controlled coupled cavity arrays}.
\newblock \emph{\bibinfo{journal}{Nature Communications}}
  \textbf{\bibinfo{volume}{14}}, \bibinfo{pages}{5260} (\bibinfo{year}{2023}).

\bibitem{Wei2025}
\bibinfo{author}{Wei, C.} \emph{et~al.}
\newblock \bibinfo{title}{Programmable multifunctional integrated microwave
  photonic circuit on thin-film lithium niobate}.
\newblock \emph{\bibinfo{journal}{Nature Communications}}
  \textbf{\bibinfo{volume}{16}}, \bibinfo{pages}{2281} (\bibinfo{year}{2025}).

\bibitem{Wang2023PZT}
\bibinfo{author}{Wang, J.}, \bibinfo{author}{Liu, K.},
  \bibinfo{author}{Isichenko, A.}, \bibinfo{author}{Rudy, R.~Q.} \&
  \bibinfo{author}{Blumenthal, D.~J.}
\newblock \bibinfo{title}{Integrated programmable strongly coupled three-ring
  resonator photonic molecule with ultralow-power piezoelectric control}.
\newblock \emph{\bibinfo{journal}{Opt. Lett.}} \textbf{\bibinfo{volume}{48}},
  \bibinfo{pages}{2373--2376} (\bibinfo{year}{2023}).

\bibitem{Edinger2023MEMS}
\bibinfo{author}{Edinger, P.} \emph{et~al.}
\newblock \bibinfo{title}{Vacuum-sealed silicon photonic mems tunable ring
  resonator with an independent control over coupling and phase}.
\newblock \emph{\bibinfo{journal}{Opt. Express}} \textbf{\bibinfo{volume}{31}},
  \bibinfo{pages}{6540--6551} (\bibinfo{year}{2023}).

\bibitem{Lim2024MEMS}
\bibinfo{author}{Lim, M.~G.} \emph{et~al.}
\newblock \bibinfo{title}{Controlling four-wave mixing through full tunability
  of mems-based photonic molecules}.
\newblock \emph{\bibinfo{journal}{ACS Photonics}}
  \textbf{\bibinfo{volume}{11}}, \bibinfo{pages}{3502--3510}
  (\bibinfo{year}{2024}).

\bibitem{Skehan2023Servo}
\bibinfo{author}{Skehan, J.~C.} \emph{et~al.}
\newblock \bibinfo{title}{Thermorefractive noise reduction of photonic molecule
  frequency combs using an all-optical servo loop}.
\newblock \emph{\bibinfo{journal}{Opt. Express}} \textbf{\bibinfo{volume}{31}},
  \bibinfo{pages}{35208--35217} (\bibinfo{year}{2023}).

\bibitem{Tao2024Switch}
\bibinfo{author}{Tao, Z.} \emph{et~al.}
\newblock \bibinfo{title}{Versatile photonic molecule switch in multimode
  microresonators}.
\newblock \emph{\bibinfo{journal}{Light Sci. Appl.}}
  \textbf{\bibinfo{volume}{13}}, \bibinfo{pages}{51} (\bibinfo{year}{2024}).

\bibitem{Harris2020Numpy}
\bibinfo{author}{Harris, C.~R.} \emph{et~al.}
\newblock \bibinfo{title}{Array programming with {NumPy}}.
\newblock \emph{\bibinfo{journal}{Nature}} \textbf{\bibinfo{volume}{585}},
  \bibinfo{pages}{357--362} (\bibinfo{year}{2020}).

\bibitem{Virtanen2020Scipy}
\bibinfo{author}{Virtanen, P.} \emph{et~al.}
\newblock \bibinfo{title}{{SciPy} 1.0: fundamental algorithms for scientific
  computing in python}.
\newblock \emph{\bibinfo{journal}{Nat. Methods}} \textbf{\bibinfo{volume}{17}},
  \bibinfo{pages}{261--272} (\bibinfo{year}{2020}).

\bibitem{Meurer2017Sympy}
\bibinfo{author}{Meurer, A.} \emph{et~al.}
\newblock \bibinfo{title}{{SymPy}: symbolic computing in python}.
\newblock \emph{\bibinfo{journal}{PeerJ Comput. Sci.}}
  \textbf{\bibinfo{volume}{3}}, \bibinfo{pages}{e103} (\bibinfo{year}{2017}).

\bibitem{deMoura2021Lean}
\bibinfo{author}{de~Moura, L.} \& \bibinfo{author}{Ullrich, S.}
\newblock \bibinfo{title}{The {Lean} 4 theorem prover and programming
  language}.
\newblock In \emph{\bibinfo{booktitle}{Automated Deduction -- CADE 28}},
  \bibinfo{pages}{625--635} (\bibinfo{publisher}{Springer},
  \bibinfo{year}{2021}).

\end{thebibliography}


\begin{thebibliography}{10}
\expandafter\ifx\csname url\endcsname\relax
  \def\url#1{\texttt{#1}}\fi
\expandafter\ifx\csname urlprefix\endcsname\relax\def\urlprefix{URL }\fi
\providecommand{\bibinfo}[2]{#2}
\providecommand{\eprint}[2][]{\url{#2}}

\bibitem{Gardiner1985}
\bibinfo{author}{Gardiner, C.~W.} \& \bibinfo{author}{Collett, M.~J.}
\newblock \bibinfo{title}{Input and output in damped quantum systems: Quantum
  stochastic differential equations and the master equation}.
\newblock \emph{\bibinfo{journal}{Phys. Rev. A}} \textbf{\bibinfo{volume}{31}},
  \bibinfo{pages}{3761--3774} (\bibinfo{year}{1985}).

\bibitem{GutaYamamoto2016}
\bibinfo{author}{Gu{\c{t}}{\u{a}}, M.} \& \bibinfo{author}{Yamamoto, N.}
\newblock \bibinfo{title}{System identification for passive linear quantum
  systems}.
\newblock \emph{\bibinfo{journal}{IEEE Trans. Autom. Control}}
  \textbf{\bibinfo{volume}{61}}, \bibinfo{pages}{921--936}
  (\bibinfo{year}{2016}).

\bibitem{LevittGutaNurdin2018}
\bibinfo{author}{Levitt, M.}, \bibinfo{author}{Gu{\c{t}}{\u{a}}, M.} \&
  \bibinfo{author}{Nurdin, H.~I.}
\newblock \bibinfo{title}{Power spectrum identification for quantum linear
  systems}.
\newblock \emph{\bibinfo{journal}{Automatica}} \textbf{\bibinfo{volume}{90}},
  \bibinfo{pages}{255--262} (\bibinfo{year}{2018}).

\bibitem{Levitt2017Identification}
\bibinfo{author}{Levitt, M.} \& \bibinfo{author}{Gu\c{t}\u{a}, M.}
\newblock \bibinfo{title}{Identification of single-input--single-output quantum
  linear systems}.
\newblock \emph{\bibinfo{journal}{Physical Review A}}
  \textbf{\bibinfo{volume}{95}}, \bibinfo{pages}{033825}
  (\bibinfo{year}{2017}).

\bibitem{Batenkov2021}
\bibinfo{author}{Batenkov, D.}, \bibinfo{author}{Diederichs, B.},
  \bibinfo{author}{Goldman, G.} \& \bibinfo{author}{Yomdin, Y.}
\newblock \bibinfo{title}{The spectral properties of vandermonde matrices with
  clustered nodes}.
\newblock \emph{\bibinfo{journal}{Linear Algebra Appl.}}
  \textbf{\bibinfo{volume}{609}}, \bibinfo{pages}{37--72}
  (\bibinfo{year}{2021}).

\bibitem{HeinrichKahn2018Minimax}
\bibinfo{author}{Heinrich, P.} \& \bibinfo{author}{Kahn, J.}
\newblock \bibinfo{title}{Strong identifiability and optimal minimax rates for
  finite mixture estimation}.
\newblock \emph{\bibinfo{journal}{Annals of Statistics}}
  \textbf{\bibinfo{volume}{46}}, \bibinfo{pages}{2844--2870}
  (\bibinfo{year}{2018}).

\bibitem{AlipourRezakhani2015}
\bibinfo{author}{Alipour, S.} \& \bibinfo{author}{Rezakhani, A.~T.}
\newblock \bibinfo{title}{Extended convexity of quantum fisher information in
  quantum metrology}.
\newblock \emph{\bibinfo{journal}{Phys. Rev. A}} \textbf{\bibinfo{volume}{91}},
  \bibinfo{pages}{042104} (\bibinfo{year}{2015}).

\bibitem{Borsuk1933}
\bibinfo{author}{Borsuk, K.}
\newblock \bibinfo{title}{Drei s{\"a}tze {\"u}ber die n-dimensionale
  euklidische sph{\"a}re}.
\newblock \emph{\bibinfo{journal}{Fundam. Math.}}
  \textbf{\bibinfo{volume}{20}}, \bibinfo{pages}{177--190}
  (\bibinfo{year}{1933}).

\bibitem{Leskela2024}
\bibinfo{author}{Leskel{\"a}, L.}
\newblock \bibinfo{title}{Information divergences and likelihood ratios of
  poisson processes and point patterns}.
\newblock \emph{\bibinfo{journal}{IEEE Trans. Inf. Theory}}
  \textbf{\bibinfo{volume}{70}}, \bibinfo{pages}{9084--9101}
  (\bibinfo{year}{2024}).

\bibitem{Tsybakov2009}
\bibinfo{author}{Tsybakov, A.~B.}
\newblock \emph{\bibinfo{title}{Introduction to Nonparametric Estimation}}
  (\bibinfo{publisher}{Springer}, \bibinfo{address}{New York},
  \bibinfo{year}{2009}).

\bibitem{Pinel2013}
\bibinfo{author}{Pinel, O.}, \bibinfo{author}{Jian, P.},
  \bibinfo{author}{Treps, N.}, \bibinfo{author}{Fabre, C.} \&
  \bibinfo{author}{Braun, D.}
\newblock \bibinfo{title}{Quantum parameter estimation using general
  single-mode {G}aussian states}.
\newblock \emph{\bibinfo{journal}{Phys. Rev. A}} \textbf{\bibinfo{volume}{88}},
  \bibinfo{pages}{040102} (\bibinfo{year}{2013}).
\newblock \eprint{1307.5318}.

\bibitem{Safranek2019}
\bibinfo{author}{{\v S}afr{\'a}nek, D.}
\newblock \bibinfo{title}{Estimation of {G}aussian quantum states}.
\newblock \emph{\bibinfo{journal}{J. Phys. A}} \textbf{\bibinfo{volume}{52}},
  \bibinfo{pages}{035304} (\bibinfo{year}{2019}).
\newblock \eprint{1801.00299}.

\bibitem{BraunsteinCaves1994}
\bibinfo{author}{Braunstein, S.~L.} \& \bibinfo{author}{Caves, C.~M.}
\newblock \bibinfo{title}{Statistical distance and the geometry of quantum
  states}.
\newblock \emph{\bibinfo{journal}{Phys. Rev. Lett.}}
  \textbf{\bibinfo{volume}{72}}, \bibinfo{pages}{3439--3443}
  (\bibinfo{year}{1994}).

\end{thebibliography}
\end{document}


\maketitle

\begin{figure}[htb]
\centering
\includegraphics[width=\linewidth]{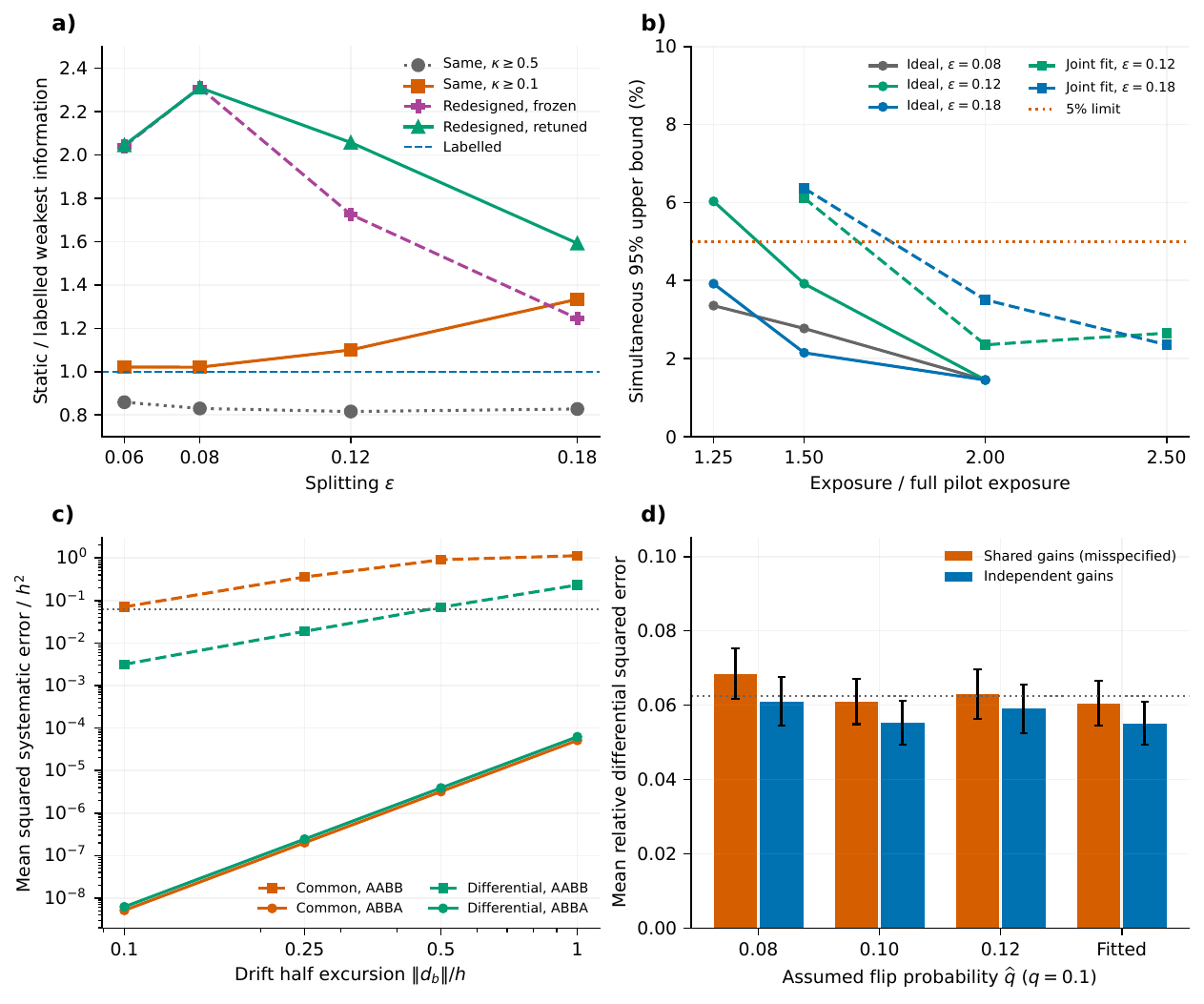}
\caption{\textbf{Adversarial comparison and calibration requirements.} a, Weakest differential information ratios for calibrated static alternatives, relative to the optimised matched labelled network. For the redesigned network either fix all parameters at $\varepsilon=0.08$ or retune only the setting. Static narrow-pole designs leave the matched-linewidth class. b, Exact simultaneous \qty{95}{\percent} upper bounds on exceedance of relative squared error $1/16$, each cell based on 500 independent simulated records; ideal labels (nine-cell family) and jointly estimated constant $q$ with gain imbalance (six-cell family). Dotted horizontal reference: \qty{5}{\percent}. The probabilities refer to the specified trial distribution, not worst-case risk. c, Mean systematic squared error for common and differential time-linear target drift, $\varepsilon=0.18$, compared for contiguous AABB and symmetric ABBA settled dwells; noiseless mean counts, 32 sampled shifts. d, Mean squared error at half pilot exposure, $\varepsilon=0.18$, 100 paired synthetic counts, true $q=0.1$, independent gain imbalance $\pm\qty{2}{\percent}$; error bars indicate Monte Carlo standard errors; forcing shared gain is deliberately misspecified.}
\label{fig:Sadversarial}
\end{figure}

\noindent
This supplement establishes the model, the exact finite rank criterion, the moment-rank precision hierarchy, the finite-radius risk law, the uniform adversarial converse, and the mismatch crossover and auxiliary-calibration limit in the main text, including the exposure laws in Eqs.~\eqref{main-eq:static_minimax} and~\eqref{main-eq:controlled_minimax} and the local mismatch law in Eq.~\eqref{main-eq:crossover}. Supplementary Figs.~\ref{fig:Srank}--\ref{fig:Sadversarial} visualise the exact rank certificate, random-network ambiguity construction, thermal extension, finite-count error distributions, fabrication stress test and full Fisher eigenvalue spectra without replacing the analytical proofs. The word moment refers to the bounded Hamiltonian's spectral measure, not to raw frequency moments of a Lorentzian, which need not exist.
\section{Stationary spontaneous Raman state}
\label{sec:Sstate}
\subsection{Passive molecular dynamics and normalisation}
In a frame at the reference vibrational frequency, consider bosonic annihilation operators collected in $\mathbf b$. The passive Langevin model \cite{Gardiner1985} is
\begin{align}
\dot{\mathbf b}&=-A\mathbf b+B\mathbf b_{\rm in},&
A&=\Gamma/2+iH,&BB^\dagger&=\Gamma>0 ,
\end{align}
with $H=H^\dagger$ and all bath ports at the same occupation $n_{\rm th}$. The resolvent is $R(s)=(sI+A)^{-1}$, and on the imaginary axis
\begin{align}
R(-i\omega)\Gamma R(-i\omega)^\dagger
&=R(-i\omega)[R(-i\omega)^{-1}+R(-i\omega)^{-\dagger}]R(-i\omega)^\dagger\\
&=R(-i\omega)+R(-i\omega)^\dagger .
\end{align}
In the weak, spontaneous Stokes limit, the optical field covariance added by the vibration is proportional to $(n_{\rm th}+1)C R\Gamma R^\dagger C^\dagger$, with a fixed calibrated collection map $C$. We take the leading frequency-resolved one-photon optical density matrix
\begin{equation}
S(\omega)=\frac{1}{\pi}\He[C R(-i\omega)C^\dagger].
\label{eq:Sdensity}
\end{equation}
The convention for $C$ absorbs the calibrated pump and optical response amplitudes. The overall Stokes flux is separate from the normalised spectral shape.

The identity
\begin{equation}
\int_{-\infty}^\infty \frac{d\omega}{2\pi}R\Gamma R^\dagger
=\int_0^\infty e^{-At}\Gamma e^{-A^\dagger t}dt=I
\end{equation}
follows by Parseval and integrating the derivative of $e^{-At}e^{-A^\dagger t}$. Strict accretivity of $A$ guarantees decay at long times. Thus $Z=\int\tr S\,d\omega=\tr CC^\dagger$, independent of $H$ and $\Gamma$ within this equal-occupation, flat-envelope model. The state $\rho(\omega)=S(\omega)/Z$ is a classical--quantum spectral density (the continuum limit of a long stationary frequency binning). The support at each finite frequency is the fixed subspace $\operatorname{ran} C$. This model does not reconstruct nonstationary time-frequency coherences or higher photon-number correlations.

\subsection{Effective information and rate accounting}
Let $D_i(\omega)=\partial_i S(\omega)$ and let $\lambda_a(\omega)$ and $|a\rangle$ denote eigenvalues and eigenvectors of $S$. For a normalised matrix density the SLD bilinear form is
\begin{equation}
F_{ij}=\frac{2}{Z}\int d\omega\sum_{a,b:\lambda_a+\lambda_b>0}
\frac{\operatorname{Re}[(D_i)_{ab}(D_j)_{ba}]}{\lambda_a+\lambda_b}
\label{eq:Ssld}
\end{equation}
when $Z$ is parameter independent. If a filtered spectrum $\widetilde S$ has a parameter-dependent trace integral $\Phi$, the conditional state is $\widetilde S/\Phi$; for dilute Poisson arrival statistics the information per unit time is
\begin{equation}
\mathcal F_{ij}=\Phi F_{ij}^{\rm conditional}
+\frac{\partial_i\Phi\,\partial_j\Phi}{\Phi}.
\label{eq:Srate}
\end{equation}
For scalar spectra this is precisely $\int (\partial_i\lambda)(\partial_j\lambda)/\lambda\,dx$, where $\lambda$ is the spectral rate. When the overall amplitude is an unknown nuisance, its score must be included before Schur elimination. Comparisons at fixed nominal flux $N_{\rm nom}/T$ and time $T$ retain the filter-induced reduction of the observed signal. They differ from dividing each setting by its individual detected flux.

For a target derivative $D$ and real nuisance directions $D_j$, the effective metric is $\min_\alpha\|D-\sum_j\alpha_j D_j\|^2_F$. It is positive precisely when $D$ is not in the real nuisance span. This follows from the orthogonal projection theorem, and yields the generalized Schur complement with the Moore--Penrose inverse. The finite-dimensional span is closed. Under \cref{eq:Sdensity}, $S$ is positive definite on $\operatorname{ran}C$ for each finite $\omega$ because $\Gamma>0$ and $R$ is invertible. A nonzero analytic derivative has positive metric norm; tails are integrable for this finite passive model. A nonzero effective SLD metric is an identifiability statement; simultaneous multiparameter saturation is a separate measurement question.

\section{Algebraic identifiability}
The finite rational rank test is related to passive-system identification and spectral-factorization methods \cite{GutaYamamoto2016,LevittGutaNurdin2018,Levitt2017Identification}.
\label{sec:Srank}
For a Hamiltonian perturbation $V$, $\partial_V R=-iRVR$ and
\begin{equation}
\partial_V S(\omega)=\pi^{-1}\He[-i C R(-i\omega)V R(-i\omega)C^\dagger].
\end{equation}

\begin{theorem}[Finite signature]
\label{thm:Ssignature}
For Hermitian target $V$ and nuisance directions $W_j$, under the assumptions of \cref{sec:Sstate}, $\Fe>0$ if and only if $m(V)$ is outside the real span of $m(W_j)$, where $m(V)$ consists of real and imaginary entries of
\begin{equation}
M_k(V)=C\sum_{j=0}^{k} A^j V A^{k-j}C^\dagger,\qquad 0\le k\le2n-2.
\end{equation}
\end{theorem}
\begin{proof}
For a real combination $D=V-\sum_j\alpha_jW_j$, define $T_D(s)=-iC R(s)D R(s)C^\dagger$. All poles lie in the open left half-plane because $\Gamma>0$, as is seen by taking the real part of an eigenvector expectation of $A$. If $\He T_D(-i\omega)=0$ for all real $\omega$, then for any complex vector $z$ the analytic scalar $f_z(s)=z^\dagger T_D(s)z$ has zero real part on the imaginary axis. On a large semicircle in the right half-plane it decays as $O(|s|^{-2})$, uniformly in angle. Applying the maximum and minimum principles to the real part on the bounded half-disc and taking its radius to infinity gives $\operatorname{Re}f_z=0$ throughout the right half-plane. The open mapping theorem, or Cauchy--Riemann equations, implies $f_z$ is an imaginary constant and decay implies zero. Complex polarization gives $T_D=0$. The converse is immediate. If the spectral derivative vanishes only almost everywhere, analyticity along the frequency axis gives the same result.

The adjugate formula shows that the matrix rational function $T_D$ has common denominator $\det(sI+A)^2$, of degree $2n$, and entrywise numerator degree at most $2n-2$. No minimal-realisation assumption is necessary. At infinity,
\begin{equation}
C R(s)D R(s)C^\dagger=\sum_{k\ge0}(-1)^k s^{-k-2}M_k(D).
\end{equation}
If all $2n-1$ displayed coefficients vanish, the rational function decays as $O(s^{-2n-1})$; its numerator must be identically zero. The converse also holds. Hence the null combinations of spectral derivatives are exactly the null combinations of finite signatures. \Cref{eq:Ssld} and the effective projection complete the proof.
\end{proof}

For a known nonzero scalar optical filter on an open frequency interval, the same analytic null test applies to the unnormalized spectrum. If only a filtered conditional spectrum is used, a proportional amplitude direction must also be eliminated. In the flat model the integrated variation is zero, so a direction proportional to $S$ is identically zero unless its scalar coefficient is zero. For changes of $A$ or $C$ rather than only $H$, the rational derivative of $C R(s)C^\dagger$ has denominator degree at most $2n$ and numerator degree at most $2n-1$; use the first $2n$ Laurent coefficients of $\partial(CA^kC^\dagger)$. If $C$ changes, its normalisation and support may also change; the rank statement then concerns the unnormalized observable derivative, and the use of a regular SLD metric requires a fixed or properly handled support.

An exchange symmetry $[A,U]=0$, $CU=C$, $UVU^\dagger=-V$ forces every term in $M_k(V)$ to vanish. This is a geometric obstruction, rather than a bound evaluated from non-Hermitian eigenfrequencies.

\section{Moment-rank exponents and nonasymptotic local risk}
\label{sec:Smoments}
The near-collision statistical setting is related to clustered spectral recovery and finite-mixture theory \cite{Batenkov2021,HeinrichKahn2018Minimax}.
\subsection{General matched-linewidth rank rule}
In linewidth units let $z=1/2-ix$, $R_s=(zI+i\varepsilon K_s)^{-1}$. All $K_s$ and $V_\nu$ are Hermitian, and any auxiliary is included with the same linewidth and occupation. The Neumann expansion converges uniformly for $\varepsilon\max_s\|K_s\|<1/2$. Inserting it twice into $-i c_{sa}R_sV_\nu R_s c_{sa}^\dagger$ and taking the real part yields the series in the main text. Each sum of matrix products is Hermitian, so the coefficient row is real. The rational frequency shapes $f_j=\operatorname{Im}[(-i)^jz^{-j-2}]/\pi$ are linearly independent: in an analytic continuation each successive $f_j$ has a nonzero pole of strictly increasing order at $x=-i/2$ (and its conjugate). Simple-pole gain tangents and constant background tangents cannot cancel them. Stacking the labels makes the individual analyser/setting blocks independent before taking the weighted Gram.

For any finite prefix $J$, let $B_\varepsilon$ stack all rows $\varepsilon^j b_{saj}$ for $0\le j\le J$. Their score columns map into the independent limiting spectral functions on the finite band. Count weights converge to bounded positive analytic functions, with known nonzero collection and positive background, and the gain/background projection converges to the projection along the Lorentzian and constant per channel. The Gram of this map, restricted to its finite independent columns, has positive bounded extremal eigenvalues. If the first full rank is at $J$, the neglected tail is $O(\varepsilon^{J+1})$ in score norm and the weighted row matrix has minimum singular value at least of order $\varepsilon^J$. For a rank increase at $j$, the independent prefix rows through $j$ give a lower singular bound of order $\varepsilon^j$, while the orthogonal complement of the prefix through $j-1$ gives the matching upper. These bounds and the min--max theorem yield the stated powers of the Fisher eigenvalues. If no full rank is reached, apply this argument on the span of all rows: for each retained setting the rational transfer has denominator of degree $2n$ and numerator of degree at most $2n-2$, so the first $2n-1$ coefficients per setting test all exact null directions. Null directions are identically zero for every $\varepsilon$ in the convergence domain. A finite frequency grid requires separate numerical conditioning checks. An injective Gaussian convolution on continuous analytic spectra likewise preserves independence, but the explicit numerical witness here uses direct unbroadened spectra.

If settings are untagged and have identical collection analyser and normalisation, the state derivative is the weighted mean of the row coefficients at every order, in a single block. The same exponent proof then uses the averaged rows, but the finite exact-null cutoff must use the order of the \emph{combined} rational realisation. For a finite erased pool of $m$ networks of dimensions $n_s$, $2\sum_s n_s-1$ coefficients suffice (possibly fewer if poles cancel). The bound $2n-1$ for a single setting does not generally suffice after erasure. For example, take $n=2$, $c=(1,0)$, $\{V_\nu\}=(I,\sigma_x,\sigma_y,\sigma_z)$, and equal exposures of $K_0=\sigma_x$ and $K_1=\left(\begin{smallmatrix}1&i\\-i&0\end{smallmatrix}\right)$. The first four averaged rows are
\[
 \begin{pmatrix}1&0&0&1\\1&1&-1&1\\9/2&0&-2&5/2\\6&2&-5&4\end{pmatrix},
\]
of determinant $-2$. The first three rows have rank three, so truncating at $2n-2=2$ after erasure would miss a real direction. For an infinite mixture no common finite-dimensional rational cutoff is implied, although finite rank increments still yield their exponents. Erasure cannot increase information relative to retaining the label. For any static strength over a compact interval, a direction annihilating the first $J$ rows has derivative bounded by $C\varepsilon^{J+1}|z|^{-J-3}$, uniformly when $\sup_k\|K_k\|<\infty$. For full optical matrix measurements the corresponding matrix row condition supplies a quantum upper bound: on the fixed collected support the state density is bounded below by a constant times $CC^\dagger/(1+x^2)$, and hence the SLD quadratic form is bounded by a constant times the squared matrix derivative divided by that rate. In the scalar witness, arbitrary quantum measurements simply process a commuting spectrum.

\subsection{Spatial signatures and the isolated static rank defect}
In the single-port example the coefficient rows are
\begin{align}
 A&=(1/4,1/4,1/4,1/4),\\
 L&=(1/8,1/2,1/4,3/8),\\
 B+kG&=(9/64+5k/18,17/32+5k/9,11/32+5k/9,25/64),\\
 D(k)&=(13/128+7k/18,67/128+101k/72,35/128+7k/9,49/128+5k/36).
\end{align}
Independent SymPy and Wolfram Language exact arithmetic yields
\begin{equation}
 \det[A,L,B+kG,D(k)]=\frac{81-13068k-36800k^2}{2654208},
 \quad \det[A,L,B,G]=-55/18432.
\end{equation}
Both symbolic engines validate all 16 Taylor coefficients against direct resolvent polynomial multiplication. The twelve online Lean certificates cover six rational moment-row identities, five rank determinants and a bounded-brightness scalar weight inequality, not the entire analytic proof or the isolated rank-defect identities. The source and output of the Wolfram kernel are in the archive, alongside the executable SymPy certificate. The proof, not the software, establishes rank and the continuum bound. Positivity of the passive response follows directly from equal damping. There is no pair symmetry in this real tridiagonal molecular Hamiltonian; all targets are diagonal shifts. At any static strength, $A\propto\mathbf1$ and any null direction of $A,L,B+kG$ lies in the differential subspace. There is a unit such vector for every $k$. The upper bound is uniform over $0\le k\le1$ (and even $0\le k\le2$), while $k=0$ gives a full-rank fourth row. Thus profiling the common shift cannot remove the claimed lower bound, nor increase the upper bound. The ideal untagged mixture has the first three rows $A,L,B+\bar k G$ and no better than sixth-power minimum; at $\bar k=1$ its fourth row is nondegenerate. The numerical off, best fixed, switched and untagged exponents are 5.9994, 5.9991, 4.0304 and 5.9980. The static determinant also has one positive zero,
\[
 k_*=\frac{-3267+9\sqrt{140969}}{18400}\simeq0.006093776.
\]
At this calibrated strength the first four rows do not span $\mathbb R^4$. Denote the order-four score row (corresponding to the fifth moment) by $E(k)$. Exact multiplication gives
\begin{align}
 E(k)&=\left(\frac{115k^2}{324}+\frac{k}{2}+\frac{3}{32},
 \frac{70k^2}{81}+\frac{95k}{48}+\frac{477}{1024},\right.\nonumber\\
 &\qquad\left.\frac{70k^2}{81}+\frac{169k}{144}+\frac{289}{1024},
 \frac{43k}{144}+\frac{87}{256}\right),\\
 \det[A,L,B+kG,E(k)]&=\frac{512000k^3-3286080k^2-989496k+9477}{191102976}.
\end{align}
The determinant of the first three columns of the first three rows is $(160k+63)/9216>0$ for $k\ge0$. Writing $p(k)=81-13068k-36800k^2$ and $q(k)$ for the numerator of the last determinant, the remainder of $q$ on division by $p$ is $(128605644k+975402)/529$, strictly positive at $k_*$. The fifth moment therefore restores rank four, so the information exponent there is eight, not six. This is a local score-rank defect, not global indistinguishability or a non-Hermitian exceptional point. Since the drift is normal at matched damping, it cannot be defective. More strongly, the characteristic polynomial of the dimensionless Hermitian $K_k$ multiplied by 2304 is $\chi(t)=2304t^5-1152t^4-(1008+2304k)t^3+(432-128k)t^2+(27+672k)t+36k$. The polynomial gcd of $\operatorname{disc}_t(\chi)$ and $p(k)$ is 1, verified independently in SymPy and Wolfram Language; thus $K_{k_*}$ has five simple eigenvalues. The computed minimum gap is 0.048159. These fifth-row and discriminant identities are not among the twelve Lean-checked declarations.

\begin{figure}[htb]
\centering
\includegraphics[width=\linewidth]{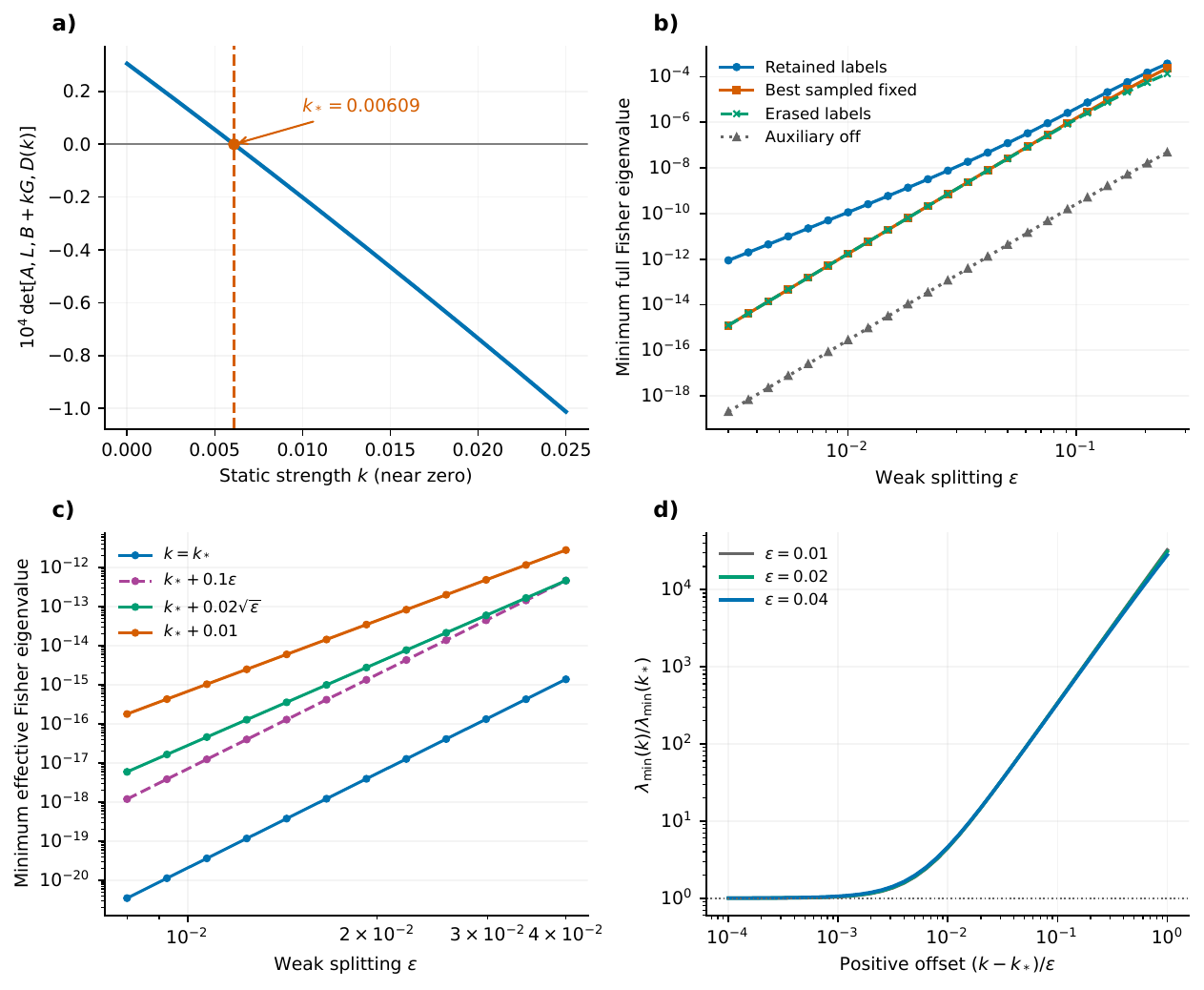}
\caption{\textbf{Exact rank certificate and direct spectral Fisher calculation.} a) Analytic fourth-row determinant for a fixed strength, with its positive root in the displayed near-zero interval. The determinant vanishes at an isolated strength but is nonzero at $k=0$; the retained-label determinant is independent of this root. b) Smallest eigenvalue of the full four-parameter Fisher matrix at $\theta=0$, on $[-20,20]$ with 1601 frequency samples and known flat background $0.05/40$. The best fixed strength is sampled at 31 values in $[0,1]$; the two strengths of the retained or erased experiment are $k=0,2$ at equal exposures. The fit to the eight smallest splittings gives the sixth- or fourth-order exponents quoted in Note~\ref{sec:Smoments}. These are local, known-nuisance checks of the rational witness. c) Independently computed minimum differential information at and near the static rank defect, with gain, flat background and common shift profiled on $[-5,5]$; the fitted small-$\varepsilon$ exponents are 8.0025 at $k_*$, 7.9955 on the linear path, 6.9971 on the square-root path and 5.9995 at fixed offset. d) Information normalised to its value at $k_*$ against positive rescaled strength offset; the approximate collapse illustrates the two-term scaling in Eq.~\eqref{eq:Snotch}. The curves are sampled numerical diagnostics, rather than the proof of the crossover.}
\label{fig:Srank}
\end{figure}

More generally, in a sufficiently small fixed neighbourhood of $k_*$ the local differential Fisher information for the matched rational witness satisfies
\begin{equation}
 \lambda_{\min}(F_{\mathrm{eff}})=\Theta\!\left(\varepsilon^6\left[(k-k_*)^2+\varepsilon^2\right]\right).
 \label{eq:Snotch}
\end{equation}
Indeed, the first three rows span a smoothly varying three-dimensional space with uniformly independent prefix. Projection onto its unit normal makes the fourth-row coefficient vanish linearly at the simple determinant root, while the fifth-row coefficient is bounded away from zero. Apply bounded triangular row elimination to the first five rows weighted by $1,\varepsilon,\ldots,\varepsilon^4$. Its smallest squared singular value is comparable to $\varepsilon^6(k-k_*)^2+\varepsilon^8$: the independent prefix has least squared singular value at least of order $\varepsilon^4$, and the remaining normal column has exactly the stated two weighted contributions. The independent spectral shapes after gain/background projection preserve the two-sided comparison. The remaining score tail is $O(\varepsilon^5)$, smaller than the uniform $\Omega(\varepsilon^4)$ least singular value. Since the normal is orthogonal to $A\propto\mathbf1$, the common-shift profile has the same smallest-eigenvalue order: the full Fisher lower bound survives the Schur complement and the normal provides the upper bound. The resulting local precision notch changes the minimum-information exponent continuously from six to eight along approaches $|k-k_*|\asymp\varepsilon^\alpha$, namely $6+2\min(\alpha,1)$. At the isolated strength the local rank is restored by a higher moment. Neither static achievability at $k=0$ nor the uniform static minimax comparison relies on this degeneracy; no additional global minimax claim is made. Supplementary Fig.~\ref{fig:Srank} illustrates the exact and numerical checks, including the \emph{local} rank-defect law.

\subsection{Exact loss of QFI and calibrated label errors}
In the ideal stationary one-photon model the control register is orthogonal, its weights $p_k$ are fixed, and all conditional photon states share the frequency basis. The retained and erased states therefore have QFI equal to the classical Fisher matrices of $p_k S_k(x)$ and $\bar S(x)=\sum_k p_k S_k(x)$. Writing $q_k=\nabla_\theta\log S_k$, the erased score is $\bar q=\sum_k\pi(k|x)q_k$ with $\pi(k|x)=p_kS_k/\bar S$. Expanding the centred second moment yields
\begin{equation}
 F_{\rm retained}-F_{\rm erased}
 =\int \bar S \sum_k\pi(k|x)(q_k-\bar q)(q_k-\bar q)^T\,dx\succeq0 .
 \label{eq:Slabelcov}
\end{equation}
This is a commuting-state specialisation of QFI data processing under discarding a register, consistent with extended convexity \cite{AlipourRezakhani2015}; the classical scores are not inferred from an inaccessible quantum measurement. The formula applies to a common parameter vector before profiling nuisances. Variational Schur elimination preserves the information ordering when the same nuisance vector is used, but the difference of profiled matrices need not equal the raw covariance.

Write $P_\perp$ for the projection onto $\ker A\cap\ker L$ and $\phi_2(x)=-\operatorname{Im}(z^{-4})/\pi$. On this plane the first two terms in every directional score numerator vanish, so
$P_\perp q_k=\varepsilon^2(\phi_2/S_0)P_\perp(B+k G)+O(\varepsilon^3)$ at fixed $x$, where $S_0=\operatorname{Re}(z^{-1})/\pi$. The common leading density and posterior tend to $S_0$ and $p_k$. The uniformly convergent resolvent expansion and $S_k\ge C/(1+x^2)$ give integrable domination of the squared scaled projected score. Consequently
\begin{equation}
 \varepsilon^{-4}P_\perp(F_{\rm retained}-F_{\rm erased})P_\perp
 \longrightarrow \operatorname{Var}(k)P_\perp G G^T P_\perp
 \int_{\mathbb R}\frac{\phi_2^2}{S_0}\,dx.
\end{equation}
The integral equals 12: with $a=1/2$ its integrand is $16a x^2(a^2-x^2)^2/[\pi(a^2+x^2)^7]$ and termwise beta-function integration gives the value. For the rational witness $P_\perp G=(-1,6,8,-13)^T/36$, hence the squared norm is $5/24$. The rank-one limit has eigenvalue $(5/2)\operatorname{Var}(k)$. Since $k^2\le2k$ on $[0,2]$, $\operatorname{Var}(k)\le \mathbb E k(2-\mathbb E k)\le1$; equality requires the equally weighted endpoints. This optimizes the leading missing information on the residual plane under the peak and mean budget, not the full profiled Fisher spectrum at finite splitting.

For equal endpoint exposures, set $m=(S_{k=0}+S_{k=2})/2$ and $d=(S_{k=2}-S_{k=0})/2$. A calibrated symmetric label flip produces rates $(m\pm cd)/2$, $c=1-2q$. Let $F_c$ denote the joint information, with $F_0$ for erased labels and $F_1$ for perfect retention. Conditioning on frequency gives the exact contrast dependence
\begin{equation}
 F_c-F_0=\int m\,\frac{c^2\,\nabla(d/m)\nabla(d/m)^T}
 {1-c^2(d/m)^2}\,dx .
 \label{eq:Slabelcontrast}
\end{equation}
The difference of ideal spectra is $O(\varepsilon^2|z|^{-3})$ uniformly on the frequency axis, while $m\ge C/(1+x^2)$; therefore $\sup|d/m|=O(\varepsilon^2)$. For sufficiently small $\varepsilon$, equation~\eqref{eq:Slabelcontrast} implies
$F_c-F_0\succeq (c^2/2)(F_1-F_0)$ and $F_c-F_0\preceq c^2(F_1-F_0)$. The erased rational design has full minimum eigenvalue of order $\varepsilon^6$ (its first four averaged rows have nonzero determinant at $\bar k=1$), and the perfect label has minimum of order $\varepsilon^4$. The positive-semidefinite combination thus lower-bounds $\lambda_{\min}(F_c)$ by a constant times $\varepsilon^6+c^2\varepsilon^4$. The same lower bound holds after Schur elimination of the common shift since the trial vectors have unit differential component. For the upper bound choose a unit vector orthogonal to $A,L,B+G$: its erased score begins at order $\varepsilon^3$ and the label difference at order $\varepsilon^2$. Evaluating the information quadratic form on this vector with zero common-shift correction gives $O(\varepsilon^6+c^2\varepsilon^4)$. Both bounds are uniform in $0\le c\le1$ and establish the crossover in the main text. A known flip probability near $1/2$ can thus erase the order advantage even when the hardware remains matched. This is a local result in the ideal full-band calibrated one-photon model; it does not imply a uniform crossover for unknown probability, correlated label errors or hidden thermal-block mixtures.

\paragraph{Unknown constant label error.}
The same witness permits local self-calibration of a fixed $q\in(0,1/2)$. Write $f_j=\pi^{-1}\operatorname{Re}[(-i)^jz^{-j-1}]$ with parity $(-1)^j$, and let $s=\pm1$ denote the recorded label ($+$ for setting 2). At $\theta=0$ and equal true gains $\alpha>0$ and backgrounds $\beta\ge0$, the observed rate per unit total reference exposure is
\[
 R_s=\frac{\alpha}{2}(m+s c d)+\frac{\beta}{2}.
\]
The leading baseline control difference is $d=\varepsilon^2(u^Tg)^2 f_2+O(\varepsilon^3)$, because the first Hamiltonian moment is independent of $k$. Thus
\begin{align}
 \partial_q R_s&=-s\alpha\varepsilon^2(u^Tg)^2 f_2+O(\varepsilon^3),\\
 \nabla_\theta R_s&=\frac{\alpha}{2}\{A f_1+\varepsilon L f_2+
 \varepsilon^2(B+G+s c G)f_3\}+O(\varepsilon^3).
\end{align}
Choose one direction not annihilated by $A$, a second in $\ker A$ not annihilated by $L$, and two independent directions in $\ker A\cap\ker L$. Divide their respective score columns by $1,\varepsilon,\varepsilon^2,\varepsilon^2$, and that of $q$ by $\varepsilon^2$. The limiting score columns span, up to nonzero factors, common-label $f_1,f_2$, two independent combinations of common and antisymmetric $f_3$ (by $\det[A,L,B,G]\ne0$, $c>0$), and antisymmetric $f_2$ (by $u^Tg\ne0$). Independent true-setting gain and background nuisance columns tend to $f_0$ and the constant separately in each label; the binary confusion matrix is invertible at fixed $c>0$. These line shapes are independent by pole order, so the augmented weighted Gram of the rescaled columns is positive definite on any symmetric open finite band. With equal true rates at the reference limit the weight is even and identical for both labels. After profiling gain and background, the antisymmetric even $q$ column is orthogonal to the limiting odd weak spatial columns and to the common-label $f_2$. Schur elimination of $q$ and the common shift therefore preserves the fourth order of the weakest differential information (the leading weak coefficient at fixed $c$ is unchanged by profiling $q$). This argument holds also for known or shared gains/backgrounds, a subset of the nuisance columns, with nonzero limiting rate. It establishes local joint identifiability at fixed contrast, not a bound uniform as $q\uparrow1/2$, and not a claim for unequal true gains or time-correlated label fluctuations.

\subsection{Linear score benchmark on a smaller local ball}
We give the proof for the one-port witness with known gain and background. Let $\lambda_{s,\theta}$ be a positive count-rate density on a fixed band (a known additive background is allowed), let $D_s=\nabla_\theta\lambda_{s,0}$, and let $N$ denote the total bright-reference exposure with fractions $p_s$. Observations are independent Poisson random measures with means $Np_s\lambda_{s,\theta}(x)dx$. The Fisher matrix $F=\sum_s p_s\int D_sD_s^T/\lambda_{s,0}$ is evaluated at zero shifts. Define the finite-exposure score estimator
\begin{equation}
 \widehat\theta=F^{-1}\sum_s\int \frac{D_s}{\lambda_{s,0}}
 \left(\frac{d\mathcal N_s}{N}-p_s\lambda_{s,0}dx\right).
\label{eq:Sscore14}
\end{equation}
Uniform accretivity gives a bounded second derivative over the compact band and $\|\theta\|\le h$. Hence the rate Taylor remainder, in the $L^2(\lambda_{s,0}^{-1})$ norm summed with $p_s$, is at most $C h^2$. The linear least-squares map taking that remainder to bias has norm at most $\lambda_{\min}(F)^{-1/2}$ (use the SVD of the weighted score map), so $\|\mathbb E_\theta\widehat\theta-\theta\|\le Ch^2/\sqrt{\lambda_{\min}(F)}$. Also $\lambda_{s,\theta}/\lambda_{s,0}$ is uniformly bounded above, giving $\operatorname{Cov}(\widehat\theta)\preceq C F^{-1}/N$ using the exact Poisson covariance. Projection $P$ reduces both full-dimensional squared bias and variance. When $\lambda_{\min}=\Theta(\varepsilon^{2r})$ with $r=2$ or $3$, the risk obeys
\begin{equation}
 \sup_{\|\theta\|\le h}\mathbb E_\theta\|P\widehat\theta-P\theta\|^2
 \le C(h^4\varepsilon^{-2r}+N^{-1}\varepsilon^{-2r}).
\end{equation}
Choose $h\le a\varepsilon^3$ with $a$ sufficiently small. The squared bias is at most $h^2/32$ for both $r=2,3$ and $N$ a sufficiently large constant times $h^{-2}\varepsilon^{-2r}$ controls the variance to $h^2/32$. This establishes an achievable relative risk with an actual estimator, not a local unbiasedness assumption. The static achievability uses $k=0$, which is permitted by the mean budget.

For a lower bound, at any fixed $k$ choose a differential unit vector $w_k$ annihilating $A,L,B+kG$. Its ideal scalar intensity derivative at zero is uniformly $O(\varepsilon^3|z|^{-5})$ by the rank rule. At the two opposite shifts $\theta_\pm=\pm h w_k$, the difference of their ideal rates is bounded by $C(h\varepsilon^3|z|^{-5}+h^3|z|^{-4})$ using the odd Taylor expansion in $h$ and uniform resolvent bounds. The ideal rates are bounded below by $c/(1+x^2)$ over the whole axis, by uniform positive damping and collection norm. Thus the squared Hellinger separation of the intensity measures,
\begin{equation}
 D_H=\int_{\mathbb R}(\sqrt{\lambda_{+,k}}-\sqrt{\lambda_{-,k}})^2 dx,
\end{equation}
is at most $C(h^2\varepsilon^6+h^6)\le C' h^2\varepsilon^6$ for the declared local radius. For the fixed tagged experiment a unit differential direction annihilating $A,L$ gives the same argument with $\varepsilon^2$ and $D_H\le C' h^2\varepsilon^4$, with exposure-weighted Hellinger separations. For independent Poisson random measures with intensity $N\lambda_\pm$, their probability-distribution affinity is $\mathcal B=\exp(-ND_H/2)$; this follows by multiplying the affinities $\exp[-(\sqrt{\mu_+}-\sqrt{\mu_-})^2/2]$ of Poisson bins and taking the continuous limit. Equal-prior decision error satisfies $(1-\sqrt{1-\mathcal B^2})/2\le p_e\le\mathcal B/2$. The states commute for one stationary collected mode, so ideal counting gives the sufficient frequency record even for arbitrary joint photon measurements. The Poisson total rate is fixed. Detector noise cannot improve it. If $N$ is below a small constant times $h^{-2}\varepsilon^{-2r}$, the bound gives $p_e>1/16$. Any estimator of the projected shift induces a sign test by its projection on $w$, and an incorrect sign has squared error at least $h^2$; its worst-case risk is at least the equal-prior risk $h^2p_e$. This proves the two exposure lower bounds on the smaller ball; the nonlinear theorem below establishes the larger domain claimed in the main text. The result is local, with an explicitly shrinking radius, and does not apply to an independently redesigned static Hamiltonian, nonstationary photons, or correlated sequences.

\subsection{Nonlinear moment fibers and minimax risk on the splitting scale}
Let $\theta=\varepsilon\xi$, $0<\varepsilon\le\varepsilon_0$, and $\rho=h/\varepsilon\le a$. The Hamiltonian is $\varepsilon M_k(\xi)$ with $M_k(\xi)=K_k+\operatorname{diag}(\xi,0)$. On the full frequency axis
\begin{equation}
 S_{k,\varepsilon\xi}(x)=\sum_{j\ge0}\varepsilon^j f_j(x)\mu_j(k,\xi),
 \quad f_j(x)=\pi^{-1}\Re[(-i)^jz^{-j-1}],
 \quad\mu_j=cM_k(\xi)^jc^\dagger .
\end{equation}
Here $\mu_0=1$; the matrices have bounded norm on the compact ball and $0\le k\le2$. The Neumann expansion converges uniformly for sufficiently small $\varepsilon$ since $|z|\ge1/2$. The finite moment formulas follow by multiplying $M_k$ into $c^\dagger$: writing $T=K+\operatorname{diag}\xi$, $v=Tu$, $b=u^Tg$,
\begin{align}
 \mu_1&=u^Tv,& \mu_2&=v^Tv+kb^2,\\
 \mu_3&=v^TTv+2kb\,g^Tv,&
 \mu_4&=\|Tv+kbg\|^2+k(g^Tv)^2 .
\end{align}
Consequently $\mu_1$ is independent of $k$, $\mu_2(k)-\mu_2(0)=25k/36$, and
\begin{equation}
 \mu_3(k)-\mu_3(0)=k(65/72+5\xi_1/18+5\xi_2/9+5\xi_3/9).
\end{equation}
The equal mixture over $k=0,2$ has the same first three moments as $k=1$ for every $\xi$; its fourth moment differs from $\mu_4(1)$ by the known constant $25/36$. Exact rational multiplication, independently checked with SymPy and Wolfram Language, gives the four-row tagged Jacobian determinant $-55/9216$ at zero. For the static fourth-moment map at $k=0$ the determinant is $1/32768$; for $k=1$ it is $(81-13068-36800)/2654208\ne0$. In particular, both the static and erased fourth-moment maps are locally invertible. The determinant identities for the stated matrices, including $\det[A,L,B+kG,G]=-55/18432$ for all real $k$, have also been checked by Lean 4.37.1 with Mathlib. The formal certificate verifies the matrix algebra, not the complete statistical theorem.

\paragraph{Uniform nonlinear achievability.}
Consider the selected moment maps $\mathcal M(\xi)$: the four tagged moments above, or $\mu_1,\ldots,\mu_4$ at $k=0$ (or their erased analogues). Let $J=3$ or $4$ denote the highest moment. The functions $f_0,\ldots,f_J$ restricted to any fixed nonempty bounded spectral interval $I$ are linearly independent by their distinct pole orders. Their Gram inverse defines bounded duals $\psi_j\in\operatorname{span}\{f_0,\ldots,f_J\}$ satisfying $\int_I\psi_j f_l\,dx=\delta_{jl}$.

For each selected moment, define the \emph{exact} nonlinear map component, calibrated to its known count gain and background,
\begin{equation}
 Q_{\varepsilon,sj}(\xi)
 =\varepsilon^{-j}\int_I\psi_j(x)
 [\lambda_{s,\varepsilon\xi}(x)-\lambda_{s,0}(x)]\,dx .
\end{equation}
For a constant known non-unit gain divide by that gain. Erasure uses the averaged intensity. Subtracting the reference removes known background and constants. Uniformly over the ball, differentiating the convergent expansion gives
$Q_{\varepsilon}(\xi)=\mathcal M(\xi)-\mathcal M(0)+O_{C^1}(\varepsilon)$, because every omitted term has order at least $J+1$ and $j\le J$. The derivative of the moment map at zero is nonsingular. Choose $a$ and then $\varepsilon_0$ sufficiently small that
$\sup_{\|\xi\|\le a}\|DQ_\varepsilon(\xi)-D\mathcal M(0)\|\le\sigma_{\min}(D\mathcal M(0))/2$.
Integrating along line segments in the convex ball proves the uniform inequality
\begin{equation}
 \|Q_\varepsilon(\xi)-Q_\varepsilon(\xi')\|\ge c\|\xi-\xi'\|.
\label{eq:Sbilipschitz15}
\end{equation}
An unbiased observation of $Q_{\varepsilon,sj}$ is obtained by replacing $\lambda_{s,\varepsilon\xi}dx$ with $d\mathcal N_s/(Np_s)$, with $p_s>0$ fixed. Its variance is at most $C/(N\varepsilon^{2j})$ by the Poisson variance identity and boundedness on $I$. Thus the observation vector $Y$ has $\mathbb E\|Y-Q_\varepsilon(\xi)\|^2\le C/(N\varepsilon^{2J})$. Minimize $\|Y-Q_\varepsilon(\widehat\xi)\|$ over the closed ball of radius $\rho$ (a measurable minimizing selection exists for a continuous objective on a compact finite-dimensional set; alternatively a countable dense grid with an arbitrarily small tolerance suffices). Then the triangle inequality and \cref{eq:Sbilipschitz15} yield
\begin{equation}
 \sup_{\|\theta\|\le h}\mathbb E\|P\varepsilon\widehat\xi-P\theta\|^2
 \le C/(N\varepsilon^{2J-2}).
\end{equation}
The exact forward map, rather than a Taylor-truncated fit, is essential: this eliminates the linear score estimator's bias restriction.

\paragraph{Curved moment fibers and uniform converse.}
For a static strength $k\in[0,1]$ let $m_k(\xi)=(\mu_1,\mu_2,\mu_3)$ and let $R_k=Dm_k(0)$, whose rows are $A,L,B+kG$. The determinant $\det[A,L,B,G]\ne0$ implies $R_k$ has full row rank for every $k$; compactness implies a uniformly bounded right inverse $U_k=R_k^T(R_kR_k^T)^{-1}$. Choose any unit $w_k\in\ker R_k$, so $Pw_k=w_k$. The implicit-function theorem, uniformly in $k$ by bounded derivatives and the right inverse, supplies
\begin{equation}
 \xi_k(t)=tw_k+U_k y_k(t),\qquad
 m_k(\xi_k(t))=m_k(0),\qquad \|y_k(t)\|\le C t^2.
\end{equation}
For clarity, this follows by solving $y=-[m_k(tw_k+U_ky)-m_k(0)-y]$ by contraction on a ball of radius $C t^2$: the bracket is quadratic at $(t,y)=0$, and its derivative in $y$ is uniformly $O(|t|+\|y\|)$. This gives uniform radii and constants without assuming a globally chosen continuous null vector. For $t=\pm0.8\rho$ and sufficiently small $a$, both points are in the radius-$\rho$ ball. Their projected separation in $\theta$ units is at least $1.5h$ (the correction is orthogonal to $w_k$; the first moment ensures common displacement zero).
The same construction for $m=(\mu_1(0),\mu_2(0))$ has rank two, and its fibers match both settings' first two moments exactly. For the erased control use $m_1$ because its first three moments coincide identically with the static $k=1$ map.

For a pair matching moments through order $J_0$, with $J_0=3$ static/erased or $2$ tagged, the telescoping matrix-power identity bounds
$|\mu_j(\xi)-\mu_j(\xi')|\le jM^{j-1}\|\xi-\xi'\|$ for a uniform $M$. Summing the Neumann tail therefore bounds the ideal rate difference on the whole axis by
\begin{equation}
 |S_+-S_-|\le C\varepsilon^{J_0+1}\|\xi_+-\xi_-\|\,|z|^{-J_0-2}
 \le Ch\varepsilon^{J_0}|z|^{-J_0-2}.
\end{equation}
Equal damping implies $S_\pm\ge c/(1+x^2)$, because each Lorentzian is centred at a uniformly bounded real eigenfrequency and its optical weight is nonnegative with sum one. The weighted squared Hellinger separation is consequently $D_H\le C h^2\varepsilon^{2J_0}$, uniformly in static strength, including the erased mixture. The Poisson affinity argument in the preceding subsection now yields error $p_e$ arbitrarily close to $1/2$ if $N\le c'h^{-2}\varepsilon^{-2J_0}$ with sufficiently small $c'$. Nearest-projected-parameter classification from any estimator gives squared error at least $(1.5h/2)^2$ on a wrong decision; the worst-case risk therefore exceeds $h^2/16$ for such exposure. The observed scalar frequency record is sufficient in the stipulated independent stationary commuting photon model, so ideal quantum measurements cannot lower these converse orders. Together the upper and lower bounds prove the splitting-scale minimax theorem. The ball is still local, $h=O(\varepsilon)$, with sufficiently small constant; this part alone neither assumes nor proves global invertibility, robustness to uncalibrated gain, or an advantage against independently redesigned static networks. Note~\ref{sec:universal16} treats the latter two questions in the stated classes.

\section{Uniform comparison over redesigned static networks}
\label{sec:universal16}
The previous construction uses one explicit calibrated witness. Here we remove all rank assumptions on the static adversary. Let the four unknowns be diagonal shifts on four orthonormal target sites in any finite-dimensional single-port passive network, with $\theta=\varepsilon\xi$, uniform positive linewidth (set to one), equal occupations, fixed normalised collection $c$ and a calibrated Hamiltonian $\varepsilon M$ with $\|M\|\le M_0$. Any number of extra uncollected or collected-in-the-same-port auxiliary components is permitted, provided the norm cap and normalisation hold. The designer may choose $M,c$ as functions of $\varepsilon,h$ before observing data. Let $D(w)$ insert the four real components $w_j$ on the target diagonal and zeros elsewhere. In particular $\|D(w)\|\le\|w\|$. The full ideal stationary spectral density has unit integral. For each fixed target dimension, the converse constants below are uniform in total network dimension, $M,c$, and in $0<h\le a\varepsilon$ for fixed bounded $a$; the explicit attaining witness needs $a$ sufficiently small.

\subsection{Arbitrary target dimension}
Take $d\ge2$, replace the four shifts above by $d$ and set $e=\mathbf1/\sqrt d$, $P_d=I-ee^T$. On the unit sphere of $\ker A$ (or $e^\perp$ if $A=0$), the differences of moments $2,\ldots,d-1$ define a continuous odd map from $S^{d-2}$ to $\mathbb R^{d-2}$. The Borsuk--Ulam theorem \cite{Borsuk1933} supplies a zero; for $d=2$, any point on $S^0$ suffices. The first moment is already matched. For erased mixtures, averaging preserves continuity and oddness by domination by the fixed norm cap. Since $A\ge0$, $e^TA/\|A\|\ge d^{-1/2}$ whenever $A\ne0$. Consequently $\|P_dw\|\ge d^{-1/2}$ and the antipodal targets are separated by at least $2h/\sqrt d$.

Let $U_\pm=\varepsilon M\pm hD(w)$ and $L=\varepsilon(M_0+a)$. Telescoping powers gives $\|U_+^j-U_-^j\|\le2hjL^{j-1}$, uniformly in dimension. With $z=1/2-ix$, the equality of moments through $d-1$ and the resolvent expansion imply
\begin{align}
 |S_+-S_-|&\le\frac{2h}{\pi}\sum_{j=d}^\infty j L^{j-1}|z|^{-j-1}\\
 &\le C_d h\varepsilon^{d-1}|z|^{-d-1},
\end{align}
for $L/|z|\le1/2$. Each spectral probability measure is supported in $[-L,L]$, and the convolution with the fixed-width Lorentzian gives $S_-\ge c/(1+x^2)$. These bounds also hold after averaging. Thus
$\int(\sqrt{S_+}-\sqrt{S_-})^2dx\le C h^2\varepsilon^{2(d-1)}$.
At reference exposure $N\le c_1h^{-2}\varepsilon^{-2(d-1)}$, choose $c_1$ small so the Poisson affinity \cite{Leskela2024} forces optimal equal-prior testing error strictly greater than $1/4$ \cite{Tsybakov2009}. Nearest projected-target classification then forces mean (and hence worst-case) risk strictly greater than $h^2/(4d)$.

For achievability use $n=d$, $M=\operatorname{diag}(a_1,\ldots,a_d)$ with distinct fixed $a_i$ within the bound and $c_i=1/\sqrt d$. The Jacobian of moments $1,\ldots,d$ has entries $j a_i^{j-1}/d$, whose determinant is $(d!/d^d)\prod_{i<j}(a_j-a_i)$ up to ordering. The uniform local inverse and dual-feature estimator of Note~\ref{sec:Smoments} therefore give risk $C N^{-1}\varepsilon^{-2(d-1)}$. The gain/background construction below applies for arbitrary fixed $J=d$. The same static witness is allowed in the erased class. All constants may depend on fixed $d$ and the norm bound, not the number of auxiliary modes or the redesign. The dimension dependence of the antipodal construction is illustrated numerically in Supplementary Fig.~\ref{fig:Stopology}, independently of the optimised four-site example in the main text.

\begin{figure}[htb]
\centering
\includegraphics[width=\linewidth]{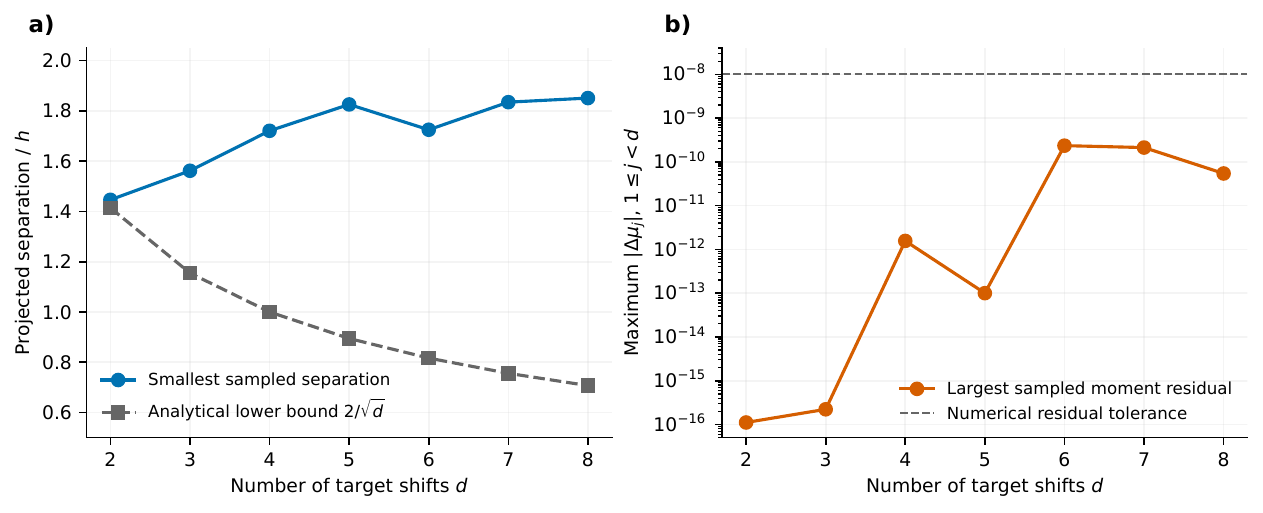}
\caption{\textbf{Finite numerical illustrations of the arbitrary-dimension antipodal construction.} For each $d=2,\ldots,8$, 24 seeded random complex Hermitian networks of dimension $n=d+2$ were examined at radius ratio $h/\varepsilon=0.07$, including zero reference Hamiltonians and zero direct target collection. a) Minimum sampled projected separation divided by $h$, compared with the analytic bound $2/\sqrt d$. b) Largest absolute residual in the first $d-1$ moments across the 24 solved pairs, compared with the numerical criterion \num{1e-8}. All 168 sampled cases meet the criterion; the maximum residual is $\num{2.35e-10}$. These finite root searches illustrate, but do not certify, the topological theorem.}
\label{fig:Stopology}
\end{figure}

\subsection{Four-site converse and adaptive controls}
\paragraph{Rank-free antipodal ambiguity.}
Write $\rho=h/\varepsilon$, $A_j=|c_j|^2$ on the four target sites, and $L_j=c(ME_j+E_jM)c^\dagger$, where $E_j$ projects onto target site $j$. The first and second moments of $M+\rho D(w)$ differ from those of $M-\rho D(w)$ by $2\rho A\cdot w$ and $2\rho L\cdot w$ respectively. These vanish on a subspace of dimension at least two. If $A\ne0$, use any two-dimensional subspace in $\ker A\cap\ker L$; if $A=0$, choose it additionally orthogonal to the common displacement (then $L=0$ because $E_j c^\dagger=0$). For orthonormal $a,b$ in that subspace take $w(t)=a\cos t+b\sin t$. The real function
\[
 t\mapsto c\{[M+\rho D(w(t))]^3-[M-\rho D(w(t))]^3\}c^\dagger
\]
is continuous and changes sign under $t\mapsto t+\pi$. Thus it has a zero, even if it vanishes identically. This elementary intermediate-value argument produces antipodal shifts $\theta_\pm=\pm h w$ with all first three moments exactly equal, for \emph{every} static design, even when any moment Jacobian loses rank. It avoids the nonuniform inverse-function constants of a curved-fiber argument across redesigned hardware.

The target separation is also uniform. Let $e=\mathbf 1/2$. For $A\ne0$, $w\perp A$ implies $|e^Tw|^2\le1-(e^TA)^2/\|A\|^2$, hence $\|Pw\|\ge e^TA/\|A\|\ge1/2$ because the entries of $A$ are nonnegative. When $A=0$, $Pw=w$ by construction. Thus $\|P(\theta_+-\theta_-)\|\ge h$. The same proof applies to any erased mixture of static spectra with a normalised common bright-reference convention: average the real moment polynomials, with nonnegative mixture weights independent of the shift, and replace $A,L$ by their averages. If the averaged $A$ vanishes, the averaged $L$ also vanishes. No assumption on the number of mixture settings is required.

\paragraph{Uniform minimax lower bounds.}
Matching moments through three gives
\[
 |S_+(x)-S_-(x)|\le Ch\varepsilon^3|z|^{-5},\qquad
 S_\pm(x)\ge c_0/(1+x^2),
\]
by the dimension-independent matrix-power telescoping bound and the convex mixture of equal-width Lorentzians. Therefore $D_H\le C h^2\varepsilon^6$. The Poisson affinity and nearest-target test imply that for $N\le c h^{-2}\varepsilon^{-6}$ with sufficiently small uniform $c$, the optimal decision error exceeds $1/4$. Misclassification incurs squared loss at least $h^2/4$, ruling out the target risk $h^2/16$. This holds for every static redesign in the declared class, and all independent untagged mixtures in it. No local rank or locally unbiased-estimator premise is needed. The rational example's fourth-moment map and the erased equal mixture provide matching upper bounds, so the minimax orders are sharp even with the more permissive static comparator.

For amplitude control $M_k=\left(\begin{smallmatrix}K&\sqrt{k}g\\ \sqrt{k}g^\dagger&0\end{smallmatrix}\right)$, $c=(u^\dagger,0)$ and $0\le k\le2$, the shift-dependent parts of $\mu_1,\mu_2$ are independent of $k$, since $\mu_2=\|(K+\operatorname{diag}\xi)u\|^2+k|g^\dagger u|^2$. Choose a unit $w$ in the same subspace $\ker A\cap\ker L$; now $\theta_\pm$ match both moments at every $k$, with projected separation at least $h$. The tail has order $h\varepsilon^2$ uniformly. The Poisson relative entropy is bounded by $N\int(S_+-S_-)^2/S_-\,dx\le C N h^2\varepsilon^4$. This pointwise-in-setting bound extends to adaptive \emph{stationary independent} acquisitions: for each previous outcome history the conditional policy chooses the same next strength and exposure under the two hypotheses. The relative-entropy chain rule bounds total divergence by $C h^2\varepsilon^4$ times total exposure, provided that exposure is capped by $N$ on every trajectory. Pinsker's inequality gives error exceeding $1/4$ for sufficiently small $N h^2\varepsilon^4$. A fixed two-setting experiment meets the mean budget and attains the order. This includes adaptivity in the restricted strength-control family, not coherent transient controls, arbitrary time-varying collection or general unitary quantum metrology.

\paragraph{Fixed-confidence counterpart.}
Let $L_\theta=\|P_d(\widehat\theta-\theta)\|^2$. The constructive mean-square upper bound gives $\sup_\theta\Pr(L_\theta>h^2/(4d))\le 4d C/(N h^2\varepsilon^{2r})$ by Markov's inequality, with $r=d-1$ for static/erased designs and $r=2$ for the four-site labelled class. For any fixed $0<\eta<1/2$, choosing $N\ge 4d C/(\eta h^2\varepsilon^{2r})$ suffices; the bounded nuisance constants are absorbed in $C$. For the converse, the antipodal projected separation is at least $2h/\sqrt d$ (at least $h$ for four sites). A nearest-alternative test based on a proposed estimate errs only if its squared error is at least $h^2/d$, strictly above $h^2/(4d)$. Therefore a uniform exceedance probability at most $\eta$ implies an equal-prior testing error at most $\eta$. The Hellinger/relative entropy bounds already established make that testing error arbitrarily close to $1/2$ for small enough $Nh^2\varepsilon^{2r}$, yielding the same lower exposure order. The independent thermal-frequency proof uses the same risk and relative entropy estimates. This fixes the exponents, not the finite $\eta$-dependent constants. Empirical exceedance frequencies at randomly sampled shifts must not be substituted for a supremum over shifts.

\paragraph{Unknown independent gains and flat backgrounds.}
The nonlinear upper bound also extends uniformly to counts $\lambda_s=a_s S_{s,\theta}+b_s$ on a fixed bounded open band, with unknown $a_s\in[a_-,a_+]$, $a_->0$, and $b_s\in[0,b_+]$. Include the constant function together with $f_0,\ldots,f_J$ in the dual construction. These functions are independent by pole order and the constant's nondecaying continuation. The duals $\psi_j$ annihilate the constant. Put $d_{sj}=\int_I\psi_j\lambda_s$, so $d_{s0}=a_s[1+O(\varepsilon^{J+1})]$ and $d_{sj}=a_s[\varepsilon^j\mu_j+O(\varepsilon^{J+1})]$, uniformly in $C^1$ on the small $\xi$ ball. Define the exact nuisance-free ratios
\[
 Q_{sj}(\xi)=\varepsilon^{-j}\left[\frac{d_{sj}}{d_{s0}}-
       \left.\frac{d_{sj}}{d_{s0}}\right|_{\xi=0}\right],\quad 1\le j\le J .
\]
The ratios cancel the unknown gain exactly; the known zero-shift ratio is computed from the model, not measured with an unknown gain. They converge in $C^1$ to the same nonsingular moment maps as before. Use the unbiased Poisson sample averages $Y_{sj}$ of $d_{sj}$ and form $Y_{sj}/\max(Y_{s0},a_-/2)$. For sufficiently small $\varepsilon$, $d_{s0}\ge a_-/2$. Projection of the denominator onto this half-line is 1-Lipschitz and the ratio error satisfies
\[
 \left|\frac{Y_{sj}}{\max(Y_{s0},a_-/2)}-\frac{d_{sj}}{d_{s0}}\right|
 \le C\big(|Y_{sj}-d_{sj}|+|d_{sj}|\,|Y_{s0}-d_{s0}|\big).
\]
Uniform Poisson variances are $O(N^{-1})$. Scaling by $\varepsilon^{-j}$ and minimizing the exact nonlinear residual over the ball as in the preceding section yields $O(N^{-1}\varepsilon^{-2J+2})$ uniformly; no claim of an unbiased ratio is required. For an erased experiment, one gain and background after pooling is assumed; independently unknown pre-erasure weights are not covered. For lower bounds fix the nuisance parameters at allowed values, or use the strictly more informative ideal spectrum. This proves the minimax comparison even with positive unknown gains and flat additive backgrounds. Unknown shifts of the calibrated Hamiltonian that are themselves indistinguishable from $\theta$ cannot be eliminated by this argument.

\subsection{Non-dilute independent thermal modes}
For the finite-brightness extension, let the state in each Fourier mode be diagonal with geometric probabilities $p_m(r)=m^r/(1+m)^{r+1}$. Direct differentiation gives $\partial_m\log p_m(r)=(r-m)/(m(1+m))$ and $\operatorname{Var}(R)=m(1+m)$. Hence the full quantum Fisher matrix (all photon numbers) is the classical number-count matrix; there is no residual coherence to measure \cite{Pinel2013,Safranek2019,BraunsteinCaves1994}. The calculation in Methods yields the occupation-weighted Gram. Variational nuisance profiling preserves the two-sided quadratic-form bounds, because each residual norm is bounded above and below before minimization.

The divergence against $p_n$ satisfies $D(p_m\|p_n)=\int_m^n(t-m)/[t(1+t)]dt$. For $m/n$ in a fixed compact subinterval of $(0,\infty)$ this is at most $C(m-n)^2/n$. Uniform Lorentzian upper and lower bounds give the ratio condition for all ideal matched spectra. For spacing $\Delta\le\Delta_0$, $\Delta\sum_{\ell\in\mathbb Z}(1+x_\ell^2)^{-d}$ is uniformly bounded; using the power-tail estimate above (or the two-moment bound for labelled controls) and $m=bS_+$, $n=bS_-$ yields $D_{\mathrm{tot}}\le C(b/\Delta)h^2\varepsilon^{2(d-1)}$ or $C(b/\Delta)h^2\varepsilon^4$. Additivity holds for independent product modes, and the adaptive conditional chain rule applies exactly when each block is freshly prepared. Pinsker's inequality and the same target separation establish the lower bounds, even for arbitrary collective measurements on the commuting product states.

\begin{figure}[htb]
\centering
\includegraphics[width=\linewidth]{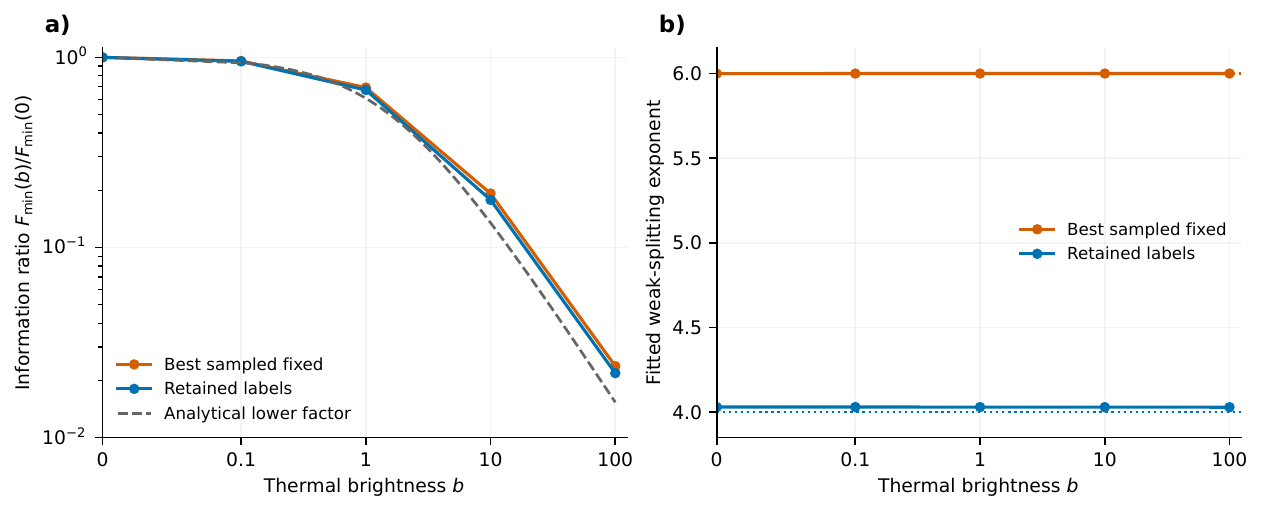}
\caption{\textbf{Finite-brightness thermal counting preserves the weak-splitting exponents.} a) Ratio of the minimum effective differential Fisher eigenvalue at brightness $b$ to its Poisson-limit value for $\varepsilon=0.003$; shaded bands delimit the smallest and largest ratios over 12 sampled splittings from $0.003$ to $0.04$. The dashed bound is $[1+b(2/\pi+0.005)]^{-1}$, following from the uniform maximum count density of the matched-linewidth model with background $0.005$. b) Exponents fitted to the seven smallest splittings at the five sampled brightnesses; dotted lines denote the analytical orders six and four. Gains, flat background and common shift are profiled. The best sampled fixed strength uses 101 values in $[0,1]$; retained labels use $k=0,2$ at equal exposures.}
\label{fig:Sthermal}
\end{figure}

On the fixed passband, replace each Gram product by its Riemann sum with prefactor $\Delta$, and choose the resulting exact discrete dual basis. Its coefficients are uniformly bounded for sufficiently small spacing since the limiting Gram is positive. The dual empirical mean has variance
\begin{equation}
 \frac{\Delta^2}{b^2}\sum_{\ell\in\mathcal I}|\psi_j(x_\ell)|^2\,b\lambda(x_\ell)[1+b\lambda(x_\ell)]
 \le C\Delta/b.
\end{equation}
Thus both the gain-denominator clipping and the exact nonlinear inverse proofs remain valid, with variance $C/N$ and unchanged exponents. No independent-photon approximation has entered this proof. In contrast, a hidden label of an entire thermal block can change higher photon-number probabilities without changing its average spectrum; the theorem for erased Gaussian covariance pooling (physical mixing of independent thermal modes, whose retained scalar covariance is the weighted sum) does not settle that hidden-mixture experiment. General correlated finite-window states need not diagonalize in a common Fourier basis and are not included. Supplementary Fig.~\ref{fig:Sthermal} separates the brightness-dependent reduction in information from the asymptotic power law.

\section{One-port detuning and absolute precision}
\label{sec:Smismatch}
Let the calibrated one-port rational witness have auxiliary denominator $d=z+r$, $r=(\kappa-1)/2+i\delta$, with positive $\kappa$ bounded away from zero. At $\theta=0$ the molecular resolvent after eliminating the auxiliary is
\[
 R_m=[zI+i\varepsilon K+k\varepsilon^2gg^T/d]^{-1}.
\]
For real profiles the score is the imaginary part of the componentwise square of $u^TR_m$, divided by $\pi$. Expanding gives the score before taking the imaginary part,
\[
 z^{-2}A-i\varepsilon z^{-3}L-\varepsilon^2z^{-4}B
 -k\varepsilon^2 z^{-3}G/d+O(\varepsilon^3|z|^{-5}).
\]
The tail bound is uniform for bounded $k$ and bounded detuning and strictly positive linewidth. For $r\to0$, this becomes
\[
 z^{-2}A-i\varepsilon z^{-3}L-\varepsilon^2z^{-4}(B+kG)
 +k\varepsilon^2 r z^{-5}G
 +O(\varepsilon^3|z|^{-5}+\varepsilon^2|r|^2|z|^{-6}).
\]
Choosing a weak direction annihilating the first three rows proves the static upper bound $O(\varepsilon^4(\varepsilon^2+|r|^2))$ uniformly over strengths. The same all-frequency ideal QFI bound follows from uniform accretivity. For $|r|\ge M\varepsilon$ use a positive fixed $k$, the independent rows $A,L,B+kG,G$, and factor the weights $1,\varepsilon,\varepsilon^2,\varepsilon^2|r|$. Limiting shapes with pole orders 2,3,4,5 are independent in the gain/background-profiled finite-band Gram, uniformly over $\arg r$. The factored tail is $O(M^{-1}+|r|)$; choose $M$ large and then $r$ small. For $|r|<M\varepsilon$, take $k=0$, with full fourth-moment rank. Thus the static continuum optimum is $\Theta(\varepsilon^4(\varepsilon^2+|r|^2))$, and two labelled strengths retain $\Theta(\varepsilon^4)$ by continuity of the leading weighted functions. For fixed nonzero $r$, the distinct auxiliary pole in $z^{-3}/d$ supplies an independent shape for $G$, yielding $\Theta(\varepsilon^4)$ already with fixed nonzero coupling. This is a known-mismatch result for the local Fisher information; the finite-radius minimax theorem is restricted to the matched model. It shows why matching linewidths and centring, not arbitrary detuned static hardware, define the weak-spectral-budget comparison.

\subsection{Unknown auxiliary displacement: loss of the controlled minimax order}
\label{sec:Sauxnuisance}
Retain the rational real-symmetric $K,g,u$, the peak $0\le k\le2$, and equal damping and occupation. Allow the fifth diagonal shift $\theta_a$ to be unknown. Write $(\theta,\theta_a)=\varepsilon(\xi,\xi_a)$ and let $T=K+\operatorname{diag}\xi$, $v=Tu$, $b=u^Tg$. Direct multiplication of the five-mode Hamiltonian with auxiliary diagonal $\xi_a$ gives
\begin{align}
 \mu_1&=u^Tv,\qquad \mu_2=v^Tv+kb^2,\\
 \mu_3&=v^TTv+2kb\,g^Tv+kb^2\xi_a.
\end{align}
Therefore at the matched reference the first four independent candidate score rows are $(A,0)$, $(L,0)$, $(B,0)$ and $(B+2G,2b^2)$. Their rank is four, and their null space is spanned by $w_*=(-15,-25,5,35,22)^T$. This vector has zero common target component and nonzero auxiliary and differential components. Appending $(D(0),0)$ yields the determinant $-25/589824$ in this row order, obtained by exact rational multiplication. The full five-parameter score thus has weakest eigenvalue of order $\varepsilon^6$. The variational profile over the common target shift and auxiliary shift is bounded below by this order, since trial vectors have unit differential target component. For the matching upper bound use $w_*$ rescaled to unit differential component; the first surviving score is of order three. Independent gain and background profiling preserves these comparisons by the finite-band rank rule. On the band $[-5,5]$ with background $0.005$ and 400-point quadrature, slopes fitted to the seven smallest of twelve logarithmic splittings $0.002$--$0.04$ are 4.0186 (auxiliary known) and 5.9986 (auxiliary jointly profiled). The fitted slopes illustrate the two analytically distinct orders.

For the converse on the joint shift ball, choose a unit vector $w=(v_w,w_a)$ on the subspace defined by
\[
 A v_w=L v_w=0,\qquad G v_w+b^2w_a=0.
\]
It has dimension two. For the directions of this rational witness $P v_w=v_w$. The first two moments coincide at $(\xi,\xi_a)=\pm(h/\varepsilon)w$ for every $k$, and the $k$-dependent part of the third-moment difference vanishes identically by the third linear constraint. The remaining third-moment difference at $k=0$ is a continuous odd function on the unit circle of this subspace. It has a zero, producing a single pair that matches the first three moments for every $k$. Since $\|P_\perp G\|^2=5/24$ and $b=5/6$, the constraint gives
\[
 |w_a|^2\le \frac{54}{125}\|v_w\|^2,\qquad
 \|P v_w\|^2=\|v_w\|^2\ge\frac{125}{179}.
\]
Thus the projected differential separation is at least $2h\sqrt{125/179}$. The resolvent tail and Poisson relative entropy estimates in Note~\ref{sec:universal16} now give $D_{\rm tot}\le C N h^2\varepsilon^6$ for every independent stationary adaptive policy with pathwise exposure cap $N$. The nearest-alternative test gives a loss of at least $(125/179)h^2$ on error, and its optimal equal-prior error exceeds $1/4$ at sufficiently small $N h^2\varepsilon^6$. This rules out risk $h^2/16$ at a smaller order. The same two-point argument covers the independent thermal blocks at bounded brightness. For achievability, the $k=0$ data alone suffice, because the auxiliary is decoupled and the four moments of the target supply a locally invertible map; even allocating half the exposure to $k=0$ costs only a constant factor. The bounded gain and background construction is unchanged. This proves Eq.~\eqref{main-eq:unknown_aux_minimax} and establishes a precise calibration boundary for the specified witness, not a general bound for all possible coherent controls. A constant unknown frequency-axis offset is equivalent to adding a common frequency shift to all five modes; reparametrising the four target shifts and the auxiliary shift leaves the projected target unchanged. The joint shift-ball hypothesis concerns these reparametrised variables.

\section{Design trade-offs and experimental observables}
\label{sec:Sbench}
The principal finite-splitting observables are the distribution of information among differential directions, the attainable error at a common exposure, and the effect of independent auxiliary damping. This note supplies the numerical procedures and the exposure/calibration benchmarks supporting Fig.~\ref{main-fig:absolute_precision}. The physical limits are established in the preceding notes.

\subsection{Numerical implementation}
For equal damping we use spectral decomposition; for unequal damping we evaluate the resolvent directly. Fisher information is integrated on $[-5,5]$ by 200-point Gauss--Legendre quadrature with nominal integrated background 0.05. Projection of independent gains, backgrounds and the common shift yields the weakest differential eigenvalue. The designs use real tridiagonal target Hamiltonians of operator norm at most one, unit auxiliary profiles, and the same mean squared-strength cap. The labelled and centred-static objectives are optimised independently by multistart local searches. The detuned and narrow-linewidth static searches add calibrated detunings in $[-0.5,0.5]$ and auxiliary linewidths in $[0.5,1.5]$ or $[0.1,1.5]$, respectively. Exact rounded matrices and profiles are in Tables~\ref{tab:Sdesign} and~\ref{tab:Sstrongstatic}; the executable search protocol and complete inputs are archived. The four sampled splittings are evaluated on fixed hardware except where the setting alone is retuned. These are attained device comparisons, not global optima.

For Fig.~\ref{fig:Sfabrication}, 100 realisations combine operator-norm 0.025 perturbations of the target Hamiltonian, auxiliary-profile noise (standard deviation 0.025, followed by normalisation), calibrated detuning in $[-0.02,0.02]$ and linewidth in $[0.96,1.04]$. The finite-brightness comparison uses the thermal weight in Eq.~\eqref{main-eq:thermal_fisher} on the rational witness at brightness $b=0,0.1,1,10,100$. The moment-matched pairs in Fig.~\ref{main-fig:moment_ambiguity} use a radius $h=0.05\varepsilon$; their whole-axis Hellinger distances are integrated with a tangent-mapped quadrature. In Fig.~\ref{fig:Stopology}, 168 Hermitian networks spanning $d=2,\ldots,8$ illustrate the topological ambiguity, including degenerate inputs. The numerical moment solutions illustrate the constructive geometry; the existence and exposure laws follow from the analytical proof.

\subsection{Absolute precision at common exposure}
\begin{table}[htbp]
\centering\small
\caption{Mean normalised squared differential error (Monte Carlo standard error) from 100 independent draws per cell. Exposure is common across all four protocols.}
\label{tab:Sfinite}
\begin{tabular}{rrrrrr}
\toprule
$\varepsilon$ & Exposure & Opt.\ label & Rat.\ label & Same static & Refined static\\
\midrule
\num{0.06} & $\num{2.547e11}$ & \num{0.0201} (\num{0.0021}) & \num{0.4474} (\num{0.0588}) & \num{0.9736} (\num{0.1037}) & \num{0.1906} (\num{0.0254}) \\
\num{0.08} & $\num{4.680e10}$ & \num{0.0235} (\num{0.0024}) & \num{0.3808} (\num{0.0534}) & \num{0.7639} (\num{0.0862}) & \num{0.0793} (\num{0.0133}) \\
\num{0.12} & $\num{4.498e9}$ & \num{0.0177} (\num{0.0020}) & \num{0.2409} (\num{0.0379}) & \num{0.7318} (\num{0.0874}) & \num{0.0548} (\num{0.0079}) \\
\num{0.18} & $\num{4.810e8}$ & \num{0.0187} (\num{0.0024}) & \num{0.1686} (\num{0.0277}) & \num{0.6965} (\num{0.0815}) & \num{0.0222} (\num{0.0030}) \\
\bottomrule
\end{tabular}
\end{table}

\begin{table}[htbp]
\centering\small
\caption{Design inputs rounded for display. Exact input matrices and normalised profiles are in the archive. Off-diagonal entries are the three adjacent couplings; omitted entries vanish.}
\label{tab:Sdesign}
\begin{tabular}{lrr}
\toprule
 & Labelled-optimised & Independently refined static\\
\midrule
$K_{11}$ & \num{0.095} & \num{-1.000000}\\
$K_{22}$ & \num{-0.848} & \num{0.999931}\\
$K_{33}$ & \num{0.907} & \num{0.653471}\\
$K_{44}$ & \num{-0.154} & \num{-0.653401}\\
$K_{12}$ & \num{-0.276} & \num{-0.000420}\\
$K_{23}$ & \num{0.026} & \num{0.004896}\\
$K_{34}$ & \num{0.317} & \num{0.002161}\\
$g_1$ & \num{0.949} & \num{-0.706343}\\
$g_2$ & \num{0.071} & \num{-0.707868}\\
$g_3$ & \num{0.204} & \num{-0.001155}\\
$g_4$ & \num{0.229} & \num{-0.001153}\\
\bottomrule
\end{tabular}
\end{table}

\begin{table}[htbp]
\centering
\caption{Fitted local information exponents under independent geometric photon statistics, from the rational witness. The fit uses the seven smallest sampled splittings. The $b=0$ row is the Poisson limit.}
\label{tab:Sthermal}
\begin{tabular}{rrr}
\toprule
Brightness $b$ & Static & Labelled\\
\midrule
\num{0} & \num{5.99911} & \num{4.03069}\\
\num{0.1} & \num{5.99912} & \num{4.03066}\\
\num{1} & \num{5.99919} & \num{4.03049}\\
\num{10} & \num{5.99930} & \num{4.03014}\\
\num{100} & \num{5.99934} & \num{4.02978}\\
\bottomrule
\end{tabular}
\end{table}
All 400 optimised-labelled fits converged, and 1599 of 1600 fits converged overall. The nonconverged rational-labelled fit at 0.06 remains in the statistics. In addition to 160 earlier checks of the elementary four-site antipodal construction, the topological construction for $d=2,\ldots,8$ was illustrated on 168 random complex Hermitian designs, including zero reference Hamiltonian and zero target collection. The maximum moment mismatch was $\num{2.35e-10}$. The finite root-search experiment does not prove a universal existence result. The exact proof is in Note~\ref{sec:universal16}. The empirical cumulative distribution in Supplementary Fig.~\ref{fig:Srisk} additionally shows dispersion and tail behaviour of the simulated squared errors rather than only their mean. For example, at $\varepsilon=0.06$ the distribution of the independently redesigned static comparator is shifted toward larger errors than that of the optimised labelled design. At $\varepsilon=0.18$ their distributions are much closer. The vertical reference line at $1/16$ is the minimax \emph{expected-risk} target used in the theory, not a prescribed per-trial success-probability condition.

\begin{figure}[htb]
\centering
\includegraphics[width=\linewidth]{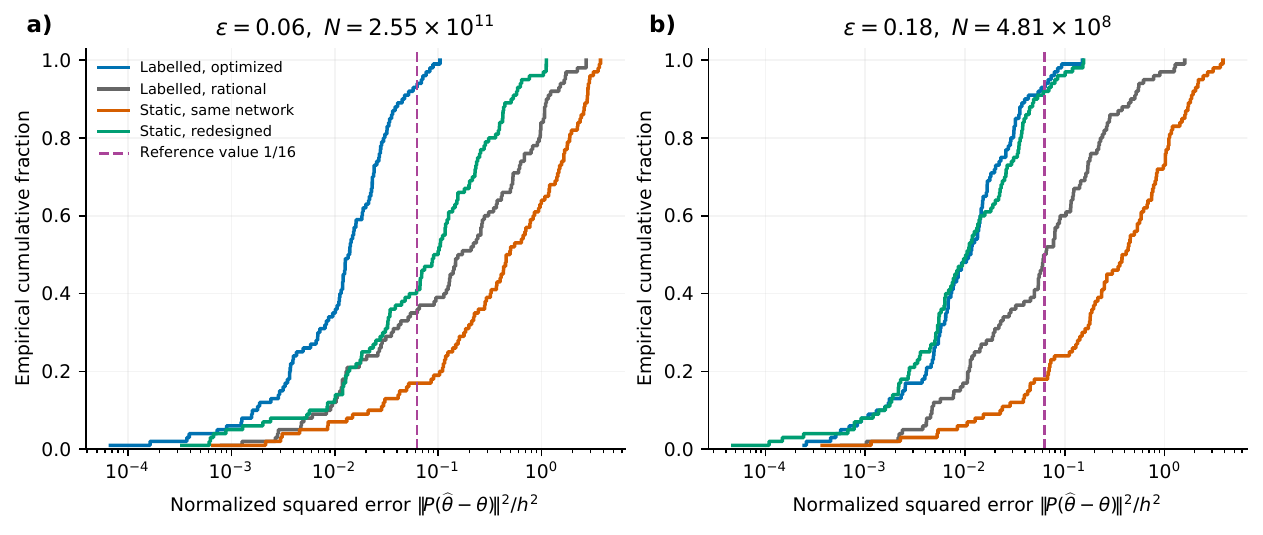}
\caption{\textbf{Distributions of normalised squared differential errors under matched exposure.} Empirical cumulative fractions across 100 simulated data sets for each of the four protocols. a) $\varepsilon=0.06$ and b) $\varepsilon=0.18$; both use the common exposure specified above each panel, radius $h=0.05\varepsilon$ and unknown independent gain and flat background. The dashed line marks $1/16$ as a reference for the theoretical relative expected risk. These are empirical distributions over the sampled shifts and nuisance values, not worst-case risk confidence bounds or a demonstration of uniform minimax attainment at the indicated finite exposure.}
\label{fig:Srisk}
\end{figure}

\begin{figure}[htb]
\centering
\includegraphics[width=\linewidth]{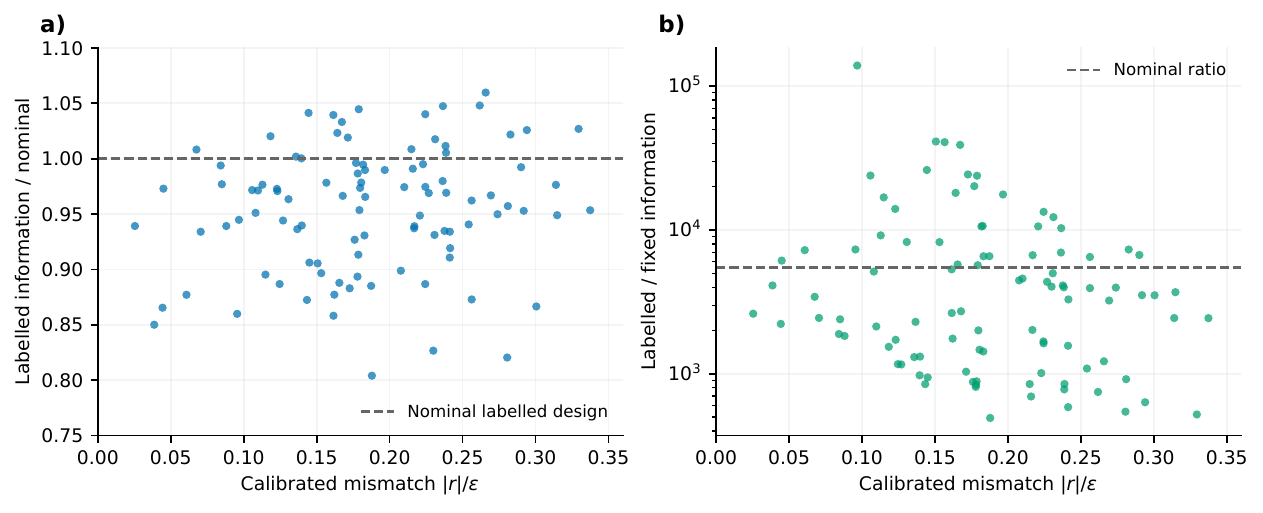}
\caption{\textbf{Sampled robustness of the optimised labelled design under simultaneous calibrated perturbations.} At $\varepsilon=0.08$, 100 perturbed realisations use an operator-norm $0.025$ tridiagonal Hamiltonian perturbation, auxiliary profile noise of standard deviation $0.025$ followed by normalisation, auxiliary detuning in $[-0.02,0.02]$ and linewidth in $[0.96,1.04]$. a) Labelled weakest differential information normalised to its unperturbed value. b) Ratio of labelled information to the best of 31 sampled fixed strengths on the same perturbed network. Dashed lines indicate respective unperturbed benchmarks. Each point uses the same specific hardware for both protocols and nuisance profiling. These samples do not establish a uniform fabrication tolerance or a bound relative to independently redesigned hardware.}
\label{fig:Sfabrication}
\end{figure}

At $\varepsilon=0.08$, the minimum and median sampled labelled information under simultaneous calibrated perturbations are $\num{8.59e-5}$ and $\num{1.03e-4}$. Figure~\ref{fig:Sfabrication} illustrates robustness on the same perturbed hardware, not a uniform fabrication tolerance. Because multiple physical perturbations are present, the scatter cannot be attributed to the pole mismatch alone.

\subsection{Information redistribution across differential directions}
\begin{figure}[htb]
\centering
\includegraphics[width=\linewidth]{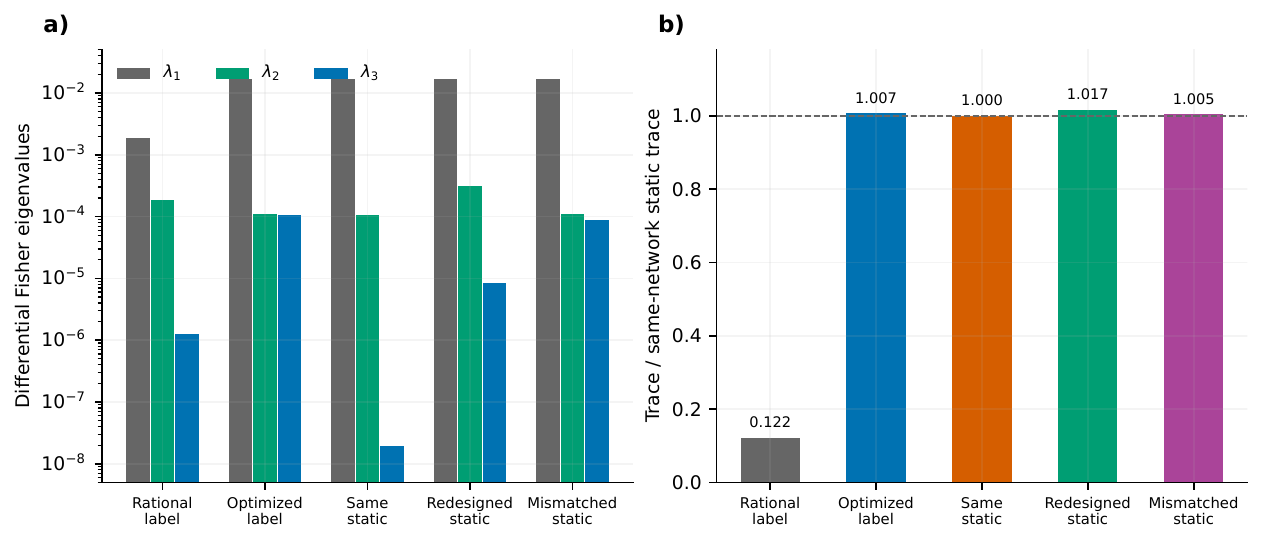}
\caption{\textbf{Full differential Fisher spectra and summed information at the design point.} All five protocols use $\varepsilon=0.08$, the same passband and count-rate normalisation, flat-background and gain profiling, and elimination of the common shift. a) Three effective differential eigenvalues in decreasing order. b) Trace relative to the centred, same-hardware static comparator. The rational labelled witness, optimised labelled witness, same-network centred static strength, independently redesigned centred static network, and mismatched static search are the benchmarks reported in the main text. The best numerical designs are attained examples rather than globally certified finite-resource optimisers.}
\label{fig:Sbalance}
\end{figure}

Figure~\ref{fig:Sbalance} shows how the control redistributes information among differential directions. The independently redesigned centred static network has a slightly larger trace (0.0169425) than the labelled design (0.0167777), yet its weakest eigenvalue is more than an order of magnitude smaller. This is a design-dependent redistribution, not a universal relation between the trace and the weakest eigenvalue.

\subsection{A stronger static comparator with a narrow auxiliary}
We allow the auxiliary linewidth to fall to $\kappa=0.1$ while holding target linewidth, output, reference exposure, strength and Hamiltonian caps fixed. The independently refined static design has $k\simeq1$, $\delta_a=-0.24445$, $\kappa\simeq0.1000012$; Table~\ref{tab:Sstrongstatic} compares fixed hardware and fixed or retuned settings. For target quality factor $Q=\num{7.1e4}$, an auxiliary with $\kappa=0.1$ requires $Q\simeq7.1\times10^5$ near the same frequency. This calibrated narrow resonance supplies a different line shape and is outside the matched-linewidth theorem. The comparison concerns local information, not a demonstration of finite-radius risk.

\begin{table}[htbp]
\centering\small
\caption{Weakest differential information per common reference exposure, with calibrated linewidth engineering. The static device redesigned at $\varepsilon=0.08$ is assessed either entirely frozen or with its setting retuned; $K,g$ are fixed in both columns. Entries are attained numerical values.}
\label{tab:Sstrongstatic}
\begin{tabular}{rrrrr}
\toprule
$\varepsilon$ & Labelled & Same HW, $\kappa\ge0.1$ & Redesigned frozen & Redesigned retuned\\
\midrule
\num{0.06} & $\num{3.419e-5}$ & $\num{3.492e-5}$ & $\num{6.974e-5}$ & $\num{6.990e-5}$\\
\num{0.08} & $\num{1.068e-4}$ & $\num{1.090e-4}$ & $\num{2.467e-4}$ & $\num{2.467e-4}$\\
\num{0.12} & $\num{4.830e-4}$ & $\num{5.314e-4}$ & $\num{8.331e-4}$ & $\num{9.936e-4}$\\
\num{0.18} & $\num{1.841e-3}$ & $\num{2.456e-3}$ & $\num{2.292e-3}$ & $\num{2.931e-3}$\\
\bottomrule
\end{tabular}
\end{table}

\subsection{Paired label erasure at finite exposure}
\begin{figure}[htb]
\centering
\includegraphics[width=\linewidth]{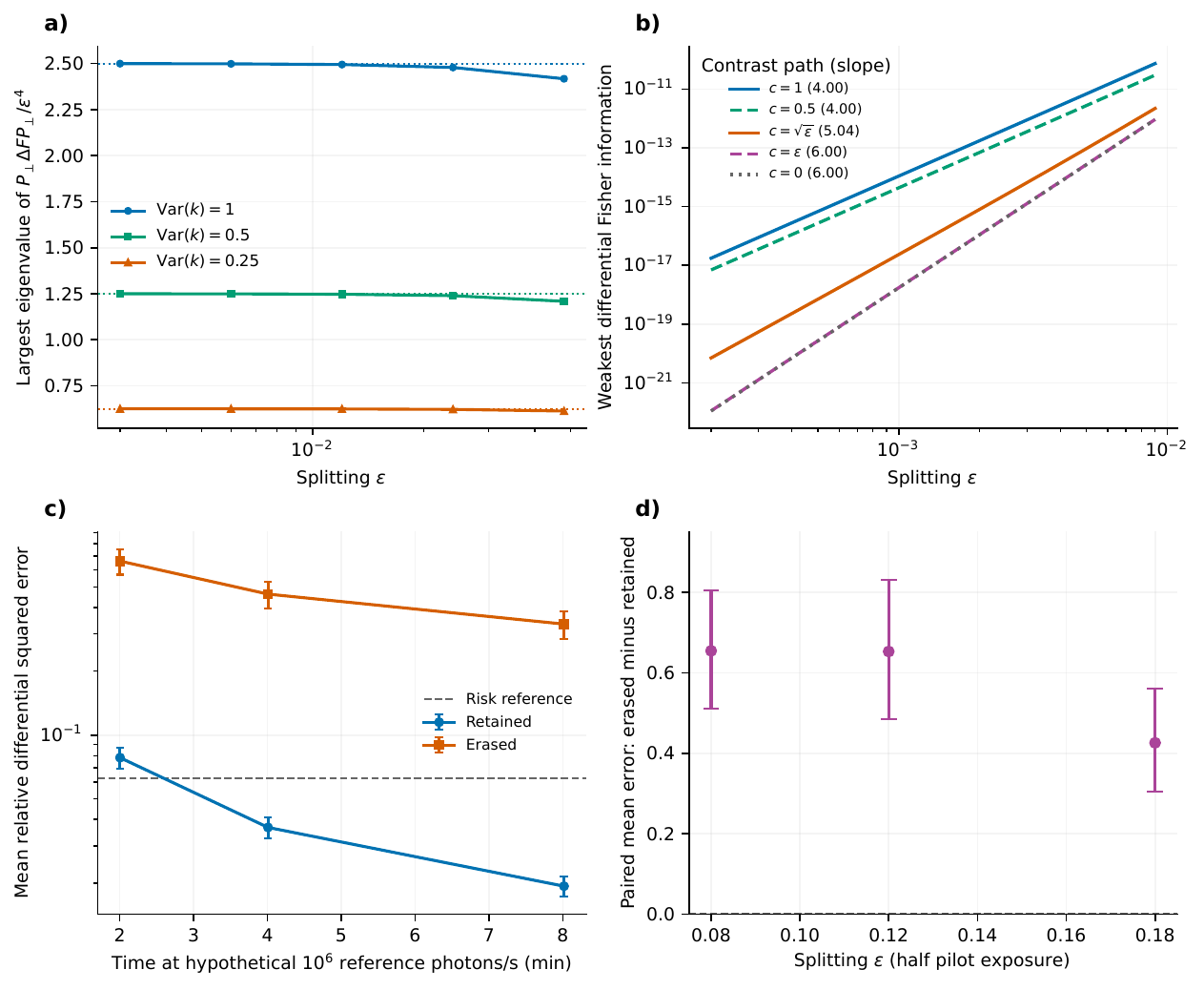}
\caption{\textbf{Operational loss of information on discarding or corrupting a control record.} a, Leading scaled QFI-loss eigenvalue on the two-dimensional residual plane for three control distributions in the rational witness, with limiting heights $2.5\operatorname{Var}(k)$; ideal full-band access and known gain. b, Smallest differential Fisher eigenvalue after elimination of common shift for five calibrated binary contrast paths, with expected exponents 4, 4, 5, 6 and 6. c, Paired mean normalised squared errors at $\varepsilon=0.18$ versus conditional reference exposure time at a hypothetical \qty{1e6}{\photon\per\second}. Each pair uses the same raw counts; error bars are Monte Carlo standard errors, and dashed line is the theoretical reference expected risk. d, Mean erased-minus-retained error difference at half the pilot exposure across three splittings, with descriptive \qty{95}{\percent} paired bootstrap intervals. The finite simulations do not demonstrate a device or certify worst-case risk.}
\label{fig:Slabel}
\end{figure}

For $\varepsilon=0.08,0.12,0.18$ and $1/4,1/2,1$ of the pilot photon budget, each of 100 paired arrays is fitted with the original labels or with bins summed. Both fits estimate the same four shifts, common gain and background. This isolates the record from count fluctuations or gain-model changes. At $\varepsilon=0.18$ and half pilot exposure, the mean erased-minus-labelled error is 0.4257 (descriptive \qty{95}{\percent} paired bootstrap interval [0.3050,0.5602]); see Fig.~\ref{fig:Slabel}.

\subsection{Temporal interleaving and label calibration}
The assumptions of a stationary rate during acquisition have a direct experimental consequence. Let $R_k(x;b)$ denote a smooth settled rate at control $k$, where $b$ contains slowly changing physical calibration parameters. Four equal dwell centres are at times $t/T=-1,-1/3,1/3,1$, and consider a locally affine trajectory $b(t)=b_0+(t/T)d_b$. For AABB ($A:k=0$, $B:k=2$), the two time centres of each setting have mean $\mp2/3$, respectively, producing a setting-correlated first-order difference $\mp(2/3)D_bR_k[d_b]$. For ABBA each setting has symmetric centres $\pm a_k$, $a_A=1,a_B=1/3$, so
\begin{equation}
 \frac{R_k(x;b_0+a_k d_b)+R_k(x;b_0-a_k d_b)}{2}-R_k(x;b_0)
 =\frac{a_k^2}{2}D_b^2R_k[d_b,d_b]+O(\|d_b\|^4).
\end{equation}
The same cancellation of the linear term holds for symmetric finite settled intervals. BAAB exchanges the sampling variances, and alternating ABBA/BAAB balances the leading time-curvature weighting across settings. For a smooth but not affine trajectory there are also terms proportional to the parameter acceleration and the square of the cycle duration. This is rejection only of time-odd within-cycle drift in the rates, not removal of a bias in the mean of the cycle, drift across cycles, or estimation of an unknown constant differential shift identical to the target. The dynamics during a switch must be excluded, with live dwell time long relative to the cavity relaxation time and any spectrometer integration time, and cycle duration short relative to the relevant drift time. Any optical injection or feedback used for stabilisation must be characterized so that it does not change the assumed stationary diffusion, occupation or collection model. A known input shift and controller reference signal measured before/after acquisition can check the calibrated response, the two gains, and the empirical confusion matrix; its photon/time cost is not counted in $N$.

The common and differential drift directions $\mathbf1/2$ and $(1,-1,1,-1)^T/2$ illustrate this cancellation with exact mean counts. At $\varepsilon=0.18$ and a drift half excursion of $0.25h$, AABB gives mean normalised squared errors 0.3570 and 0.01879; ABBA reduces them to $\num{2.01e-7}$ and $\num{2.43e-7}$. Doubling the excursion increases the mean squared bias by about sixteen, consistent with the quadratic rate remainder. This calculation excludes shot noise and switch transients.

We separately analyse symmetric independent label flips with actual rates
\[
 \begin{pmatrix}R_-\\R_+\end{pmatrix}
 =\frac12
 \begin{pmatrix}1-q&q\\q&1-q\end{pmatrix}
 \begin{pmatrix}\alpha_0S_0+\beta_0\\\alpha_2S_2+\beta_2\end{pmatrix}.
\]
The even-parity confusion score is nearly orthogonal to the weak, odd-parity differential score: at equal true gains and backgrounds, the ratio of the joint-$q$ to known-$q$ weakest information is 0.99957 at $\varepsilon=0.18$. With true relative gains 0.98 and 1.02 and $q=0.1$, finite-count fitting with independent gains recovers a mean $\widehat q=0.099923$ and mean relative error 0.05511; forcing a shared gain biases the mean $\widehat q$ to 0.103521 and raises the error to 0.06047. Thus gain imbalance can masquerade as label confusion if the physical transmission changes are not included in the fit. These calculations concern constant, not time-varying, confusion.

\subsection{Exposure and confidence under specified calibration errors}
The expected-risk exposure is not automatically a high-confidence exposure: the paired labelled data at $\varepsilon=0.18$ have a half-pilot 95th percentile 0.11305, above $1/16$. A separate grid of 500 independent sampled records per cell examines pilot fractions $1.25,1.5,2$ at $\varepsilon=0.08,0.12,0.18$. For $j$ exceedances, the one-sided upper confidence bound is the $1-0.05/9$ quantile of $\operatorname{Beta}(j+1,500-j)$, with simultaneous coverage at least \qty{95}{\percent} over nine cells. Table~\ref{tab:Stails} gives the smallest tested passing exposure. These probabilities refer to the sampled shift and nuisance distribution, not a worst-case ball.

\begin{table}[htbp]
\centering\small
\caption{Smallest tested passing exposure for a \qty{5}{\percent} exceedance criterion under the prescribed sampling and estimator. The upper bounds have simultaneous \qty{95}{\percent} confidence over the nine tested cells. The hypothetical times use \qty{1e6}{\photon\per\second} (ideal reference) and exclude optical losses not already included in this flux, switching and calibration.}
\label{tab:Stails}
\begin{tabular}{rrrrrrr}
\toprule
$\varepsilon$ & Pilot multiple & $N$ & $p_{90}$ & $p_{95}$ & Exceedances & Upper bound\\
\midrule
\num{0.08} & \num{1.25} & $\num{5.851e10}$ & \num{0.03544} & \num{0.04731} & 7/500 & \num{0.03359}\\
\num{0.12} & \num{1.50} & $\num{6.747e9}$ & \num{0.03459} & \num{0.04867} & 9/500 & \num{0.03921}\\
\num{0.18} & \num{1.25} & $\num{6.013e8}$ & \num{0.03705} & \num{0.04482} & 9/500 & \num{0.03921}\\
\bottomrule
\end{tabular}
\end{table}

For constant unknown $q=0.1$ and true relative gains $0.98,1.02$, we test pilot multiples 1.5, 2 and 2.5 at $\varepsilon=0.12,0.18$, jointly fitting the shifts, $q$, gains and backgrounds in 500 independent draws per cell. The simultaneous binomial confidence bound uses per-cell tail probability $0.05/6$. Twice the full pilot is the smallest tested passing exposure for both splittings (Table~\ref{tab:Scaltail}); no unmodelled temporal drift is included.

\begin{table}[htbp]
\centering\small
\caption{Tail validation with constant unknown symmetric flip probability $q=0.1$ and true relative gain factors $0.98,1.02$. All nuisance parameters are estimated. The rows are the smallest tested passing exposures, with simultaneous one-sided \qty{95}{\percent} confidence over six cells.}
\label{tab:Scaltail}
\begin{tabular}{rrrrrr}
\toprule
$\varepsilon$ & Pilot multiple & $N$ & $p_{95}$ & Exceedances & Upper bound\\
\midrule
\num{0.12} & \num{2.0} & $\num{8.996e9}$ & \num{0.03877} & 4/500 & \num{0.02355}\\
\num{0.18} & \num{2.0} & $\num{9.620e8}$ & \num{0.03864} & 8/500 & \num{0.03509}\\
\bottomrule
\end{tabular}
\end{table}

\bibliographystyle{naturemag}
\bibliography{04_identifiability_references}